%% file: main.tex
\PassOptionsToPackage{notheorems}{jmlrutils}
\PassOptionsToClass{12pt}{jmlr}
\documentclass{colt2026}
\input{preamble}

\title[Matching with unknown geometry]{Matching Gaussian databases with unknown geometry:\\ from database alignment to graph alignment}
\author[Wang Hu]{%
 \Name{Ruiqi Wang} \Email{riw010@ucsd.edu}\\
 \addr Department of Physics, University of California San Diego, La Jolla, CA 92093, USA
 \AND
 \Name{Jingtong Hu} \Email{jhu130@ucr.edu}\\
 \addr Department of Mathematics, University of California, Riverside, Riverside, California 92521, USA}

\begin{document}
\maketitle
\thispagestyle{plain}
\input{body}

\end{document}

%% file: preamble.tex
\usepackage{times}
\usepackage{amsthm,mathtools}
\usepackage{booktabs}
\usepackage{enumitem}
\usepackage{graphicx}

\makeatletter
\patchcmd{\@jmlr@check@packages}
  {\@ifpackageloaded{amsthm}{%
     \ClassError{jmlr}{Package `amsthm' detected.\MessageBreak
      This package conflicts with the jmlr class}{}}{}}
  {}{}{\PackageError{x6paper}{Could not adapt the JMLR amsthm check}{}}
\makeatother

\newtheorem{theorem}{Theorem}
\newtheorem{proposition}[theorem]{Proposition}
\newtheorem{corollary}[theorem]{Corollary}
\newtheorem{lemma}[theorem]{Lemma}
\newtheorem{conjecture}[theorem]{Conjecture}
\theoremstyle{definition}

\newcommand{\cP}{\mathcal{P}}
\newcommand{\cL}{\mathcal{L}}
\newcommand{\E}{\mathbb{E}}
\newcommand{\Prob}{\mathbb{P}}
\newcommand{\R}{\mathbb{R}}
\newcommand{\SC}{\mathrm{SC}}
\newcommand{\Ber}{\mathrm{Ber}}
\newcommand{\boxp}{\boxplus}
\newcommand{\one}{\mathbf{1}}
\newcommand{\lsuf}{\lambda_{\mathrm{suf}}}
\newcommand{\lnec}{\lambda_{\mathrm{nec}}}
\DeclareMathOperator{\tr}{tr}

%% file: body.tex
\begin{abstract}
\input{abstract}
\end{abstract}
\input{sec_intro}
\input{sec_model}
\input{sec_universal}
\input{sec_transition}
\input{sec_curve}
\input{sec_multi}
\input{sec_discussion}

\input{ai_statement}
\bibliography{refs}

\appendix
\setlength{\emergencystretch}{3em}
\input{app_main}
\input{app_exact}
\input{app_general}

%% file: abstract.tex
We study the recovery of the hidden correspondence among $K$ shuffled Gaussian
databases with $n$ rows when the geometry relating the views is unknown.
First, let the joint Gaussian law be entirely unknown. If the total dimension is
$p=o(\sqrt{n\log n})$, universal estimators attain the thresholds of the
known-law problem. These are almost-exact recovery when the shared information exceeds
$\log n$, the same hierarchy of matchable pairs, and, under weak correlation,
an exact-recovery threshold of $I_*=2\log n$, where $I_*$ is the weakest
bipartite mutual information.
Second, let $d$-dimensional views with cross-covariance $\rho I_d$ be observed up
to unknown rotations, with $d/\sqrt{n\log n}\to c$ and $n\rho^4/\log n\to\lambda$.
We show that almost-exact recovery is decided by the relative entropy of an
auxiliary experiment in which Haar rotations are observed in Gaussian noise. For
two views this quantity has a closed form in terms of a free convolution, which
gives the threshold $\lambda^*(c)$. The curve joins the database-alignment
threshold as $c\to0$ to the Gaussian graph-alignment constant $4$ as
$c\to\infty$. The formula extends to two views with an arbitrary unknown
covariance whose scaled canonical correlations are uniformly bounded and have a
limiting empirical law. For exact recovery of two rotated views we prove a
converse at a second curve, $c^2t\,g_2'(t)=2$ with $t=\sqrt\lambda/c$. Above it,
with high probability the true matching beats each of its transpositions in the
Haar-marginal likelihood at the true $\rho$.
For $K\ge3$ we prove upper and lower bounds on the threshold that agree to
leading order as $c\to0$, and we show that its iterated limit as $c\to\infty$
is the multi-graph constant $8/K$. Recoverability is not monotone in the
dimension: for every $K\ge4$ we show by an elementary argument that some
signal strengths below $8/K$ permit recovery at intermediate $c$ and at
neither end. For fixed $K$, polynomials of degree $o((n/\log n)^{1/10})$ cannot
weakly separate the planted law from independent views anywhere in the window.

%% file: sec_intro.tex
\section{Introduction}
\label{sec:intro}

In database alignment, two or more tables describe the same $n$ objects and the
rows of each table have been shuffled. The task is to recover which rows belong
together from the statistical dependence between the tables alone
\citep{cullina2018fundamental,dai2019database}. With $K$ Gaussian tables, or
\emph{views}, and a known joint law, \citet{wanghu2026shared} show that almost-exact
recovery is governed by a single quantity, the shared information $J$ of one
object. Recovery is possible when $J>\log n$ and impossible when $J<\log n$.

The known-law assumption hides a second statistical problem. In many
applications the views are embeddings produced by separate pipelines, and their
coordinates are related by a map that nobody recorded. With two views related
by an unknown orthogonal matrix this is the Procrustes matching problem
\citep{wang2022random,even2024aligning,niu2026procrustes}. The statistician
must then learn the geometry and the correspondence from the same shuffled data.
This paper asks what that costs.

The answer depends on the dimension, and the relevant scale is
$\sqrt{n\log n}$. A joint Gaussian law in total dimension $p$ has order $p^2$
parameters, while the correspondence carries about $n\log n$ nats per additional view.
We prove four results.

\paragraph{Moderate dimension: the law is free.}
Let the mean and covariance of the joint Gaussian law be arbitrary and unknown.
If $p=o(\sqrt{n\log n})$, a single estimator that uses only the shuffled data
achieves almost-exact recovery whenever $\liminf J/\log n>1$
(Theorem~\ref{thm:universal}). The same holds for the hierarchy of matchable
pairs (Theorem~\ref{thm:pairs}) and, under weak correlation, for the
exact-recovery threshold $I_*=2\log n$, where $I_*$ is the weakest bipartite mutual information
(Theorem~\ref{thm:exact}). Hence the thresholds of \citet{wanghu2026shared}
hold without knowledge of the law, including under arbitrary invertible affine
maps of each view.

\paragraph{The transition: a two-sided information criterion.}
Above $\sqrt{n\log n}$ the conclusion fails: there are laws with $J>\log n$ under
which no pair of views can be matched once the views are rotated
(Proposition~\ref{prop:above}). We study the window in between for the rotated
equicorrelated family, in which each object has $K$ standard Gaussian views in
$\R^d$ with pairwise cross-covariance $\rho I_d$ and each view is rotated by an
unknown orthogonal matrix. Let $d/\sqrt{n\log n}\to c$ and
$n\rho^4/\log n\to\lambda$. Theorem~\ref{thm:criterion} reduces almost-exact
recovery to one function, the normalised relative entropy $g_{K,d}$ between
$\binom K2$ noisy observations of relative Haar rotations and pure noise.
Recovery is possible if $c^2g_{K,d}(\sqrt\lambda/c)$ stays above $K-1$ and
impossible if it stays below. The achievability holds for every sequence of
rotations and the converse for Haar rotations.

\begin{figure}[t]
\centering
\includegraphics[width=\textwidth]{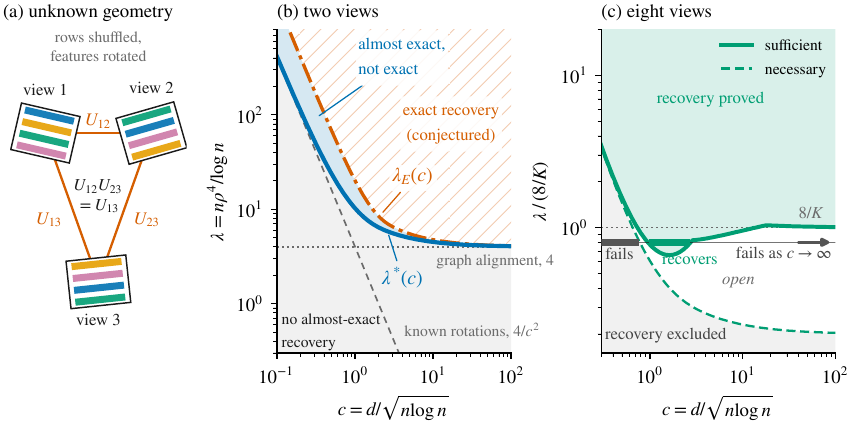}
\caption{Matching shuffled Gaussian views with unknown geometry in the window
$d\asymp\sqrt{n\log n}$. (a) Each view has its rows shuffled and its features
rotated; the relative rotations satisfy $U_{12}U_{23}=U_{13}$. (b) Two views:
almost-exact recovery is impossible below $\lambda^*(c)$ and possible above
(Theorem~\ref{thm:curve}); exact recovery is impossible below $\lambda_E(c)$
(Theorem~\ref{thm:exact-window}) and conjectured above (hatched).
(c) $K=8$: recovery holds above the sufficient threshold $\lsuf$ and is excluded
below the necessary threshold $\lnec$ of Theorem~\ref{thm:multi}, both divided by
$8/K$; the band between them is open. Below $8/K$ recovery also fails for all
large $c$ (Corollary~\ref{cor:endpoints}). Curves are evaluated in double
precision.}
\label{fig:curve}
\end{figure}

\paragraph{Two views: the exact curve.}
For $K=2$ the limit of $g_{2,d}$ exists and equals
\begin{equation}
\label{eq:g2-intro}
g_2(v)=\frac v2-\Sigma\bigl(\Ber_{\sqrt v}\boxp\SC_1\bigr)-\frac14 ,
\end{equation}
where $\Sigma$ is the logarithmic energy, $\Ber_a=\frac12(\delta_a+\delta_{-a})$
and $\boxp$ denotes free additive convolution with the semicircle law. The
almost-exact threshold is therefore $\lambda^*(c)=c^2[g_2^{-1}(1/c^2)]^2$
(Theorem~\ref{thm:curve}; Figure~\ref{fig:curve}(b)). As $c\to0$ it is asymptotic to
the known-rotation threshold $4/c^2$, which is the database-alignment condition
$J=\log n$, with a correction of order $\log(1/c)$ that is the price of the
rotation. As $c\to\infty$ it converges to $4$, and it exceeds $4$ at every
$c$. Under Haar rotations the Gram
matrices of the two databases are sufficient, so the problem is the alignment of
two complete graphs with Wishart-type weights, and $4$ is the sharp constant of
\citet{wu2022settling} for Gaussian graph alignment at edge correlation $\rho^2$.
The curve thus interpolates between the two classical problems. For exact
recovery \citet{niu2026procrustes} give a sufficient condition of the same
order with an unspecified constant. We prove a converse at a second curve
$\lambda_E(c)=c^2t_E^2\ge16/c^2$, where $t_E$ is the root of
$c^2t\,g_2'(t)=2$ (Theorem~\ref{thm:exact-window}). Above this curve, with high
probability the true matching beats every transposition in the Haar-marginal
likelihood evaluated at the true $\rho$ (Proposition~\ref{prop:local}); we
conjecture that the curve is sharp. The formula for $\lambda^*$ extends to two
views with an arbitrary unknown covariance whose scaled canonical correlations
are uniformly bounded with a limiting empirical law
(Theorem~\ref{thm:general-spectrum}).

\paragraph{More views: bounds and non-monotonicity.}
For $K\ge3$ we bound $g_{K,d}$ between explicit functions of $g_2$
(Theorem~\ref{thm:multi}); its limit is open. The resulting thresholds
agree to leading order as $c\to0$, and as $c\to\infty$ the iterated limit of
the threshold is $8/K$, the multi-graph alignment constant of
\citet{vassaux2025feasibility}
(Corollary~\ref{cor:endpoints}). In between, the threshold dips: there are
$\lambda<8/K$ at which recovery is possible at some intermediate $c$ and
impossible for all sufficiently small and all sufficiently large $c$
(Corollary~\ref{cor:window}; Figure~\ref{fig:curve}(c)). At a fixed signal
strength, a larger dimension can therefore make matching harder. For every
$K\ge4$ the proof is elementary, by a third-order lower bound on the
information that holds in every dimension.

\paragraph{Related work.}
Thresholds for two Gaussian databases with a known law are due to
\citet{cullina2018fundamental} and \citet{dai2019database}; the multi-view
theory with a known law, and three special cases of unknown covariance, are in
\citet{wanghu2026shared}, who leave open the critical constant for an unknown
orthogonal cross-covariance; Theorem~\ref{thm:curve} determines it for
almost-exact recovery in the window $d\asymp\sqrt{n\log n}$. \citet{raman2017universal} study universal
registration over transformation families of polynomial size.
\citet{lufkin2024sharp} give sharp thresholds for shuffled regression with a
scalar response in dimension $d=o(n)$. For two rotated Gaussian databases,
\citet{wang2022random} treat $d=o(\log n)$, \citet{even2024aligning} give
information-theoretic and computational results in low and high dimension, and
\citet{niu2026procrustes} give a polynomial-time algorithm at constant
correlation and show that exact recovery is information-theoretically possible
when $\rho^2\ge C\max\{\log n/d,\sqrt{\log n/n}\}$. Our two-view result
determines the sharp constant for almost-exact recovery when both terms are of
the same order. For graphs with independent Gaussian edge weights the sharp
thresholds are due to \citet{ganassali2022sharp} and \citet{wu2022settling} for
two graphs and to \citet{vassaux2025feasibility} for $K$ graphs; see also
\citet{ameen2026converse}. The formula \eqref{eq:g2-intro} coincides with the
expressions obtained for rotationally invariant rectangular denoising by
\citet{troiani2022optimal} and \citet{pourkamali2025rectangular};
Section~\ref{sec:curve} explains why the spherical-integral and
mutual-information theorems stated under finite logarithmic energy do not
cover a Haar signal, and how the limit is obtained.

%% file: sec_model.tex
\section{Model and notation}
\label{sec:model}

\paragraph{Shuffled Gaussian databases.}
Fix $K\ge2$. For each $n$, draw $n$ independent copies of
$X=(X^1,\dots,X^K)\sim N_p(\mu,\Sigma)$, where $X^a\in\R^{d_a}$,
$p=\sum_ad_a$ and $\Sigma\succ0$. View $a$ is the $n\times d_a$ matrix of the
$a$-th components, with rows permuted by a uniform permutation; the $K$
permutations are independent of each other and of the data. The dimensions are
known, and $\mu$ and $\Sigma$ may vary with $n$. A \emph{universal} estimator
is a function of the shuffled databases and the dimensions alone.

Write $\sigma_{ab}$ for the bijection sending rows of view $a$ to their partners
in view $b$. \emph{Simultaneous almost-exact recovery} means that the largest
fraction of errors among the estimates of all $\sigma_{ab}$ tends to zero in
probability. \emph{Exact recovery} means that all $\sigma_{ab}$ are correct with
probability tending to one. Logarithms are natural and $L=\log n$.

\paragraph{Information quantities.}
For $B\subseteq[K]$ with $|B|\ge2$ and a partition $\cP$ of $B$ into $q\ge2$
blocks, let
\[
D_B(\cP)=\frac12\log\frac{\prod_{A\in\cP}\det\Sigma_{AA}}{\det\Sigma_{BB}},\qquad
J_B=\min_{\cP}\frac{D_B(\cP)}{q-1},\qquad J=J_{[K]},
\]
where the subscripts select whole views. The \emph{shared information} $J$ is
the multivariate mutual information of one object in the sense of
\citet{chan2015multivariate}. Let
\[
I_*=\min_{\emptyset\ne A\subsetneq[K]}D_{[K]}(\{A,A^c\}),\qquad
J^*_{ab}=\max_{B\supseteq\{a,b\}}J_B,\qquad
R=\Delta^{-1/2}\,\Sigma\,\Delta^{-1/2},
\]
where $\Delta=\operatorname{diag}(\Sigma_{11},\dots,\Sigma_{KK})$. Thus $I_*$
is the weakest bipartite mutual information and $R$ is the covariance after
whitening each view.

\paragraph{The rotated equicorrelated family.}
In Sections~\ref{sec:transition}--\ref{sec:multi} every view has dimension $d$,
each $X^a$ is standard Gaussian, and the cross-covariance of any two views is
$\rho I_d$ with $0<\rho<1$. View $a$ is then multiplied on the right by an
orthogonal matrix $O_a$ before its rows are shuffled. Lower bounds are stated
for independent Haar matrices $O_a$; upper bounds hold uniformly over
deterministic $O_a$, for an estimator that knows neither the rotations nor
$\rho$. As $\rho\to0$ one has $J\sim Kd\rho^2/4$. The transition window is
\begin{equation}
\label{eq:window}
\frac{d}{\sqrt{nL}}\to c\in(0,\infty),\qquad \frac{n\rho^4}{L}\to\lambda\in(0,\infty),
\qquad t_n=\frac{n\rho^2}{d}\to t=\frac{\sqrt\lambda}{c},
\end{equation}
and $\bar e_n$ denotes the expected fraction of errors, averaged over the
matchings from the first view to the other $K-1$ views.

\paragraph{The auxiliary experiment.}
Let $O_1,\dots,O_K$ be independent Haar matrices in $O(d)$ and
$U_{ab}=O_a^\top O_b$ for $a<b$. Let $G_{ab}$ be independent $d\times d$ matrices
with independent standard Gaussian entries, independent of the rotations. Write
$k=\binom K2$ and, for $v\ge0$,
\begin{equation}
\label{eq:aux}
\begin{gathered}
Y_{ab}=\sqrt{dv}\,U_{ab}+G_{ab},\qquad
g_{K,d}(v)=\frac1{d^2}\,D\bigl(\cL((Y_{ab})_{a<b})\,\big\|\,\cL((G_{ab})_{a<b})\bigr),\\
A_n=\frac{d^2g_{K,d}(t_n)}{nL}.
\end{gathered}
\end{equation}
Equivalently, $d^2g_{K,d}(v)=kd^2v/2-I\bigl((U_{ab});(Y_{ab})\bigr)$: the
divergence is what remains of the signal energy after subtracting the
information spent on the rotations. For a probability
measure $\mu$ on $\R$ let $\Sigma(\mu)=\iint\log|x-y|\,d\mu(x)\,d\mu(y)$. We
write $\SC_s$ for the semicircle law of variance $s$,
$\Ber_a=\frac12(\delta_a+\delta_{-a})$, and $\boxp$ for free additive
convolution.

%% file: sec_universal.tex
\section{An unknown law in moderate dimension}
\label{sec:universal}

\begin{theorem}[Universal almost-exact recovery]
\label{thm:universal}
Suppose $p^2=o(nL)$. There is a universal estimator that achieves simultaneous
almost-exact recovery along every sequence of laws with $\liminf J/L>1$. If
$\limsup J/L<1$, simultaneous almost-exact recovery is impossible even when the
law is given to the estimator; this converse holds in every dimension.
\end{theorem}

\paragraph{The estimator.}
Let $b=\lceil n\sqrt{\max\{p^2/(nL),1/L\}}\,\rceil$ and $h=b-1$. A proposed
complete matching groups the rows into $n$ tuples. For a set of $b$ of its tuples
let $S$ be the centred sample covariance with divisor $h$. The score of the
proposal is the minimum, over all such sets and all partitions $\cP$ of $[K]$
into $q\ge2$ blocks, of
\begin{equation}
\label{eq:score}
\frac{h}{2b(q-1)L}\,\log\frac{\prod_{A\in\cP}\det S_{AA}}{\det S},
\end{equation}
with score $-\infty$ if some $S$ is singular. The estimator returns a proposal
of maximal score. It uses no margin parameter.

\paragraph{Proof idea.}
The statistic \eqref{eq:score} is an empirical version of $D_{[K]}(\cP)/((q-1)L)$.
After centring, a batch has $h$ independent Gaussian contrasts, and the
likelihood gain from fitting a covariance has log moment generating function
$O_\theta(p^2)$ at each fixed $\theta\in(0,1)$. The choice of $b$ gives
$n+p^2=o(bL)$, so the truth scores at least $1+\gamma$ when
$J\ge(1+4\gamma)L$, even after a union bound over all batches. Conversely, a
proposal with more than $Cb$ wrong tuples, $C=C(K)$, contains a batch of wrong
tuples that share one partition pattern and have disjoint source objects. Under
the corresponding block-product law the upper tail of \eqref{eq:score} beats
the number $\binom nb n^{(q-1)b}$ of such batches, with no assumption on the
signal (Appendix~\ref{app:universal}).

\begin{corollary}[Affine maps and finite families]
\label{cor:affine}
Theorem~\ref{thm:universal} is invariant under invertible affine maps applied
to whole views, fixed or independent of the data and the permutations. For a
known finite family $\mathcal F_n$ of centred nonsingular Gaussian laws with
$\log|\mathcal F_n|=o(nL)$ the same threshold holds with no restriction on the
dimension. In particular, a known centred base law with $d$ coordinates per
view tolerates unknown signed coordinate permutations if $d\log(2d)=o(nL)$ and
unknown signs if $d=o(nL)$.
\end{corollary}

The other thresholds of \citet{wanghu2026shared} are attained in the same way:
the hierarchy of matchable pairs (Theorem~\ref{thm:pairs}) and, under weak
correlation, the exact-recovery threshold $I_*=2L$ (Theorem~\ref{thm:exact}). Both are
stated and proved in Appendix~\ref{app:pairs-exact}.

For fixed $p$ and $K$ a universal decoder runs in polynomial time
(Proposition~\ref{prop:fixed-dim} in Appendix~\ref{app:fixed-dim}).

\begin{proposition}[Above the transition]
\label{prop:above}
In the rotated equicorrelated family let $d/\sqrt{nL}\to\infty$ and
$\rho^2=4b_0L/(Kd)$ with $b_0>1$ fixed. Then $J\sim b_0L$, yet under Haar
rotations every fixed pair of views has vanishing expected overlap for every
estimator, even one that knows $\rho$.
\end{proposition}

For $K=2$ this is the converse for an unknown orthogonal cross-covariance in
\citet{wanghu2026shared}; the general case reduces to it by revealing the
rotations and mutual matches of all views but one
(Appendix~\ref{app:transition}). Together with Theorem~\ref{thm:universal} it
shows that $\sqrt{nL}$ is the scale at which an unknown geometry starts to cost
information.

%% file: sec_transition.tex
\section{The transition window}
\label{sec:transition}

Throughout this section and the next two we work in the rotated equicorrelated
family under the scaling \eqref{eq:window}, with the auxiliary quantities of
\eqref{eq:aux}.

\begin{theorem}[Joint rotation information]
\label{thm:criterion}
If $\liminf A_n>K-1$, a single estimator that uses neither $\rho$ nor the
rotations achieves simultaneous almost-exact recovery, uniformly over
deterministic rotations. Under independent Haar rotations every estimator, even
one that knows $\rho$, satisfies
\[
\bar e_n\ \ge\ 1-\frac{A_n}{K-1}-o(1).
\]
In particular simultaneous almost-exact recovery requires $\liminf A_n\ge K-1$.
Since $d^2/(nL)\to c^2$, both conditions concern
$c^2g_{K,d}(\sqrt\lambda/c)$.
\end{theorem}

\paragraph{Proof idea.}
For a candidate matching, align the rows and form the cross-products
$W_{ab}=X_a^\top X_b/\sqrt n$. The decoder maximises over candidates, and over a
grid of values of $v$, the logarithm of the Haar-averaged likelihood of the
auxiliary experiment evaluated at $(W_{ab})$. If a candidate retains a fraction
$z_e$ of the true pairs of type $e=\{a,b\}$, then, with the true
rotations removed, $W_e$ is coupled to a Gaussian matrix with mean
$z_e\sqrt{dt_n}\,I$ and unit entry variance. The error in the score is $o(d^2)$
on the intersection of two events. One has probability tending to one and
depends only on the data. The other has probability at least $1-e^{-Rd^2}$ per
candidate, for every fixed $R$.
A candidate that splits the objects into $n+Q$ groups has retained information
at most $(1-Q/[n(K-1)])\,d^2g_{K,d}(t_n)$, by convexity of the divergence in the
edge parameters and monotonicity of the information increments when views are
added. In the coupled Gaussian experiment the exponential of the score
difference has mean one given the retained matrices, and its tail pays for the
at most $n^Q$ candidates with that pattern. For the converse, a second-order
expansion of the Gaussian log density of the aligned databases and the same
coupling identify their divergence from independent databases as
$d^2g_{K,d}(t_n)+o(d^2)$, and the permutation entropy bound gives the
inequality (Appendix~\ref{app:criterion}).

The function $g_{K,d}$ obeys two elementary bounds, by maximum entropy on each
edge and by conditioning on the rotations:
\begin{equation}
\label{eq:elementary}
\frac k2\bigl[v-\log(1+v)\bigr]\ \le\ g_{K,d}(v)\ \le\ \frac{kv}2 .
\end{equation}
A sharper upper bound comes from revealing the rotations one view at a time.
Let $F(s)=\int_0^1x\log(1+s/x)\,dx$ and
\[
B(c,\lambda)=\sum_{j=1}^{K-1}\min\Bigl\{\frac{j^2\lambda}2,\ \frac{c^2}{2}\bigl[jt-F(jt)\bigr]\Bigr\},
\qquad t=\frac{\sqrt\lambda}{c}.
\]

\begin{theorem}[Explicit bounds]
\label{thm:explicit}
Almost-exact recovery in the sense of Theorem~\ref{thm:criterion} is possible if
\[
\frac{Kc^2}{4}\bigl[t-\log(1+t)\bigr]>1 .
\]
Moreover $\limsup_nA_n\le B(c,\lambda)$, so under Haar rotations
$\liminf\bar e_n\ge[1-B(c,\lambda)/(K-1)]_+$. The root $\lambda_B(c)$ of
$B(c,\lambda)=K-1$ is strictly larger than the known-rotation threshold
$16/(K^2c^2)$.
\end{theorem}

In $B$, the $j$-th term bounds the information in a two-view channel with
squared correlation $j\rho^2/(1+(j-1)\rho)$. The first bound is a second moment
under Haar rotations. The second is the known-rotation information minus the
cost of learning the rotation column by column, which yields $F$.

\begin{corollary}[Endpoints]
\label{cor:endpoints}
Let $\lambda_+(c)$ be the root of the sufficient condition in
Theorem~\ref{thm:explicit}. As $c\to0$, both $\lambda_+$ and $\lambda_B$ are
asymptotic to $16/(K^2c^2)$. Moreover, uniformly for $d\ge2$ and $0\le v\le1$,
\begin{equation}
\label{eq:smallv}
g_{K,d}(v)=\frac{kv^2}4+O_K\bigl(v^{5/2}+v^2/d\bigr).
\end{equation}
Consequently, for each fixed $\lambda>8/K$ almost-exact recovery is possible for
all sufficiently large fixed $c$, and for each fixed $\lambda<8/K$ it is
impossible under Haar rotations for all sufficiently large fixed $c$.
\end{corollary}

The limits are taken with $n\to\infty$ first. The expansion \eqref{eq:smallv}
is proved by integration by parts on $O(d)$ under an exponential tilt
(Appendix~\ref{app:endpoints}).

%% file: sec_curve.tex
\section{Two views: from database alignment to graph alignment}
\label{sec:curve}

\begin{proposition}[Gram sufficiency]
\label{prop:gram}
Under independent Haar rotations the likelihood of the permutations depends on
the shuffled databases only through the Gram matrices $X_aX_a^\top$, and these
matrices together with independent Haar matrices reproduce the law of the
observations. The entries $W_a(i,j)=\langle x^a_i,x^a_j\rangle/\sqrt d$, $i\ne j$,
have unit variance and correlation $\rho^2$ with their matched counterparts in
the other views, and entries indexed by distinct unordered pairs are
uncorrelated. If $nd<\binom n2$, their joint law is singular with respect to
every law with independent Gaussian edge weights.
\end{proposition}

The rotated problem is therefore the alignment of $K$ complete weighted graphs.
Their weights have the first two moments of the correlated Gaussian model with
edge correlation $r=\rho^2$, but they are far from independent across edges at
finite $c$, since a Gram matrix has rank $d$. In terms of $r$ the parameter of the
window is $\lambda=nr^2/L$, the scaling of graph alignment.

Define
\begin{equation}
\label{eq:g2}
g_2(v)=\frac v2-\Sigma\bigl(\Ber_{\sqrt v}\boxp\SC_1\bigr)-\frac14 ,\qquad v\ge0 .
\end{equation}
The function $g_2$ is continuous, convex and strictly increasing, with
$g_2(0)=0$ and $g_2(v)\to\infty$.

\begin{theorem}[The curve for two views]
\label{thm:curve}
For every $v\ge0$, $g_{2,d}(v)\to g_2(v)$ as $d\to\infty$, uniformly on compact
sets. Hence for $K=2$ and each fixed $c\in(0,\infty)$ the almost-exact threshold
is
\begin{equation}
\label{eq:curve}
\lambda^*(c)=c^2\bigl[g_2^{-1}(1/c^2)\bigr]^2 .
\end{equation}
If $\lambda>\lambda^*(c)$ the decoder of Theorem~\ref{thm:criterion} succeeds
uniformly over deterministic rotations. If $\lambda<\lambda^*(c)$ every
estimator under Haar rotations has
$\liminf\bar e_n\ge1-c^2g_2(\sqrt\lambda/c)>0$. Moreover
$\lambda_B\le\lambda^*<\lambda_+$, $\lambda^*(c)>\max\{4,4/c^2\}$ for every $c$, and
\begin{equation}
\label{eq:asymptotics}
\lambda^*(c)=
\begin{cases}
\dfrac4{c^2}+2\log\dfrac4{c^2}+1+o(1), & c\to0,\\[6pt]
4+\dfrac{16}{3c}-\dfrac{16}{3c^2}+O(c^{-3}), & c\to\infty.
\end{cases}
\end{equation}
\end{theorem}

\paragraph{Proof idea.}
For $K=2$ the auxiliary experiment observes $Y=\sqrt{dv}\,U+G$ with one Haar
matrix $U$. Its likelihood ratio against pure noise is invariant under left and
right rotations, so it is a function of the singular values of $Y/\sqrt d$. Its
logarithm divided by $d^2$ is $\sqrt v$-Lipschitz in the Wasserstein distance
$W_1$ between empirical singular-value laws. Under the alternative the
symmetrised empirical law converges to $\Ber_{\sqrt v}\boxp\SC_1$
\citep{dozier2007empirical,benaych2009rectangular}. Under the null the
singular values satisfy a large deviation principle at speed $d^2$ with rate
function
\[
R_0(\nu)=\frac12\int x^2\,d\nu-\frac12\iint\log|x^2-y^2|\,d\nu(x)\,d\nu(y)-\frac34 ,
\]
This is a special case of the principle of \citet{eichelsbacher2008large} for
Coulomb-type densities on the half-line; see also
\citet{benarous1997large,guionnet2004large}. Compare the probabilities, under
the two hypotheses, of a small $W_1$-ball around the limiting law $\nu_v$. On
the ball the normalised log likelihood ratio is constant up to the radius. The
planted ball has probability tending to one, the null large-deviation bounds
are taken before the ball shrinks, and a second-moment bound controls its
complement. Hence $g_{2,d}(v)\to R_0(\nu_v)$. A symmetrisation identity gives
$R_0(\nu_v)=g_2(v)$. The threshold then follows
from Theorem~\ref{thm:criterion}, and $\lambda^*>4$ from the bound
$g_2(v)<v^2/4$ for $v>0$ (Lemma~\ref{lem:quadratic}). The expansions \eqref{eq:asymptotics} use the
cubic equation for the subordination function of $\Ber_{\sqrt v}\boxp\SC_1$ and
the identity $g_2'(v)=\frac12(1-\mathrm{mmse}(v))$, where
$v\,\mathrm{mmse}(v)=1-\frac{4\pi^2}3\int p_v^3$ and $p_v$ is the density of
$\Ber_{\sqrt v}\boxp\SC_1$. The proof is in Appendix~\ref{app:curve}.

\paragraph{Relation to spherical integrals.}
The quantity $d^2[v/2-g_{2,d}(v)]$ is the mutual information between a Haar
matrix and its noisy observation. Its $d^{-2}$-normalised limit
$v/2-g_2(v)$ coincides with the expressions for rotationally invariant rectangular denoising of
\citet{troiani2022optimal} and \citet{pourkamali2025rectangular}. The
spherical-integral theorem of \citet{guionnet2023asymptotics} and the
mutual-information theorem of \citet{pourkamali2025rectangular} assume spectra
of finite logarithmic energy, which excludes a Haar matrix. The spectral limit
and large deviation principle of \citet{guionnet2023asymptotics} for a
deterministic matrix plus Gaussian noise allow atoms. Our argument uses the
planted spectral limit, the Wishart rate $R_0$ at the null and the
$W_1$-Lipschitz bound on the normalised log likelihood ratio; no large
deviation principle under the alternative is needed. The limit \eqref{eq:g2}
thus rests on known results. Our contribution is the threshold
\eqref{eq:curve}, which combines it with Theorem~\ref{thm:criterion}; we found
no earlier determination of this curve.

\paragraph{The two ends.}
As $c\to0$ the leading term $4/c^2$ in \eqref{eq:asymptotics} is the
database-alignment condition $J=L$ with the rotation known, and
$2\log(4/c^2)$ is the leading cost of the rotation. As $c\to\infty$ the threshold
converges to $4$ from above; with $r=\rho^2$ this is $nr^2=4L$, the sharp
threshold for two graphs with Gaussian weights independent across edges and
correlated across matched edges
\citep{ganassali2022sharp,wu2022settling}. For $K$ graphs the threshold is
$nr^2=(8/K)L$ \citep{vassaux2025feasibility}, the iterated limit in
Corollary~\ref{cor:endpoints}; see also \citet{ameen2026converse}. At every
finite $c$ the two models remain mutually singular
(Proposition~\ref{prop:gram}) and $\lambda^*(c)>4$.

\paragraph{General cross-covariance.}
The same argument treats two views with an arbitrary unknown covariance,
provided the canonical correlations divided by $\rho$ are uniformly bounded and
have a limiting empirical law.

\begin{theorem}[Two views with a bounded spectrum]
\label{thm:general-spectrum}
In \eqref{eq:window} with $K=2$, let the symmetrically whitened cross-covariance
be $\rho UD_dV^\top$, with $D_d\ge0$ diagonal, uniformly bounded and of empirical
law converging weakly to $\nu$. Write $\widetilde\nu$ for its sign
symmetrisation, $m_2=\int x^2\,d\nu(x)$ and
$g_\nu(v)=vm_2/2-\Sigma((\sqrt v\,\cdot)_\#\widetilde\nu\boxp\SC_1)-1/4$. If
$c^2g_\nu(t)>1$, a universal decoder achieves almost-exact recovery uniformly
over deterministic directions $U,V$ and unknown nonsingular Gaussian marginals.
Under independent Haar directions every decoder has
$\liminf_n\bar e_n\ge[1-c^2g_\nu(t)]_+$, even with known marginals, $\rho$ and
$D_d$.
\end{theorem}

For $\nu=\delta_1$ this recovers the curve of Theorem~\ref{thm:curve}. With the paired singular
directions known the threshold would be $c^2tm_2/2=1$; unknown marginals cost
nothing at this order. Boundedness cannot be dropped: one canonical correlation
sufficiently close to one allows exact recovery without changing $\nu$
(Appendix~\ref{app:general-spectrum}).

\paragraph{Exact recovery.}
In the window, exact recovery has its own curve. Let
$\lambda_E(c)=c^2t_E^2$, where $t_E$ is the unique root of $c^2t\,g_2'(t)=2$.

\begin{theorem}[A converse for exact recovery]
\label{thm:exact-window}
Let $K=2$ and $\lambda<\lambda_E(c)$. Under a Haar rotation, with probability
tending to one some transposition of the true matching has strictly larger
Haar-marginal likelihood than the true matching, and every estimator, even one
that knows $\rho$, recovers the matching exactly with probability tending to
zero. Moreover $\lambda_E(c)\ge16/c^2$.
\end{theorem}

\begin{proposition}[Local optimality]
\label{prop:local}
Let $K=2$ and $\lambda>\lambda_E(c)$. Under a Haar rotation, with probability
tending to one the true matching has strictly larger Haar-marginal likelihood,
computed with the true $\rho$, than each of its transpositions.
\end{proposition}

The converse condition of Theorem~\ref{thm:exact-window} is equivalent to
$d\rho^2g_2'(t)<(2-\varepsilon)L$ eventually for some fixed $\varepsilon>0$.
With the rotation known it would be $d\rho^2/2<(2-\varepsilon)L$, that is
$\lambda<16/c^2$. Here $1/2$ is replaced by $g_2'(t)$, half the limiting
overlap $\|M\|_F^2/d$ of the posterior mean $M$ of the rotation given the other
rows. The proof of the converse (Appendix~\ref{app:exact}) compares the
likelihood ratio of a transposition with a linear score built from $M$. In
double precision, $t\,g_2'(t)<2g_2(t)$ at $900$ points $t\in[0.02,4000]$, and
$\lambda_E>\lambda^*$ on the grid of $c$ in Figure~\ref{fig:curve}(b); for
instance $\lambda^*(1)\approx10.2$ and $\lambda_E(1)\approx20.1$. We conjecture that $\lambda_E$ is the
exact-recovery threshold. What is missing above it is a comparison with
general permutations beyond single transpositions.

%% file: sec_multi.tex
\section{More than two views}
\label{sec:multi}

For $K\ge3$ the likelihood of the auxiliary experiment depends on the joint
orbit of $(Y_{ab})$ under $O(d)^K$. This orbit includes closed-loop traces such
as $\tr(Y_{12}Y_{23}Y_{31})$, so the likelihood is not a function of singular
values. We bound
$g_{K,d}$ by quantities of the two-view problem. Let
$I_{\mathrm{GOE}}(\mu)=\frac14\int x^2\,d\mu-\frac12\Sigma(\mu)-\frac38$ be the
rate function of the spectrum of the Gaussian orthogonal ensemble.

\begin{theorem}[Bounds for $K\ge3$]
\label{thm:multi}
For every $d$ and $v\ge0$,
\begin{equation}
\label{eq:multi}
\max\Bigl\{k\,g_{2,d}(v),\ (K-1)\,g_{2,d}\bigl((K-1)v\bigr)-\frac{(K-1)(K-2)}4\,v\Bigr\}
\ \le\ g_{K,d}(v)\ \le\ \sum_{j=1}^{K-1}g_{2,d}(jv),
\end{equation}
and $\liminf_dg_{K,d}(v)\ge K^2I_{\mathrm{GOE}}(\mu_v)$, where
$\mu_v=\bigl[\tfrac1K\delta_{\sqrt{vK}(1-1/K)}+(1-\tfrac1K)\delta_{-\sqrt{vK}/K}\bigr]\boxp\SC_1$.
Let $\lsuf(c)=c^2t_+^2$, where $t_+$ is the infimum of the $t>0$ at which the
largest of the three limiting lower bounds exceeds $(K-1)/c^2$, and let
$\lnec(c)$ be the root of
$c^2\sum_{j=1}^{K-1}g_2(j\sqrt\lambda/c)=K-1$. Then almost-exact recovery is
possible if $\lambda>\lsuf(c)$ and impossible under Haar rotations if
$\lambda<\lnec(c)$.
\end{theorem}

The \emph{edge} bound $k\,g_{2,d}$ holds because the divergence from
independent noise is the sum of the edge divergences plus a nonnegative total
correlation. The \emph{star} bound comes from the chain rule over the
rotations: given all other rotations, the $K-1$ edges at one vertex merge into
a two-view experiment at signal-to-noise ratio $(K-1)v$. The \emph{spectral}
bound completes the block matrix $(Y_{ab})$ with independent diagonal blocks
and applies data processing to its spectrum and the large deviation principle
of the Gaussian orthogonal ensemble. The upper bound learns the rotations one
at a time. Proofs are in Appendix~\ref{app:multi}.

\begin{corollary}[Shape of the window]
\label{cor:window}
Fix $K\ge3$.
\begin{enumerate}[label=(\roman*),leftmargin=2em,itemsep=1pt,topsep=3pt]
\item As $c\to0$, $\lambda_B$, $\lnec$ and $\lsuf$ all equal
$16/(K^2c^2)+(16/K^2)\log(1/c)+O_K(1)$. In particular $\lsuf/\lnec\to1$.
\item As $c\to\infty$, $\lsuf\to8/K$ and $\lnec\to24/[K(2K-1)]$. By
Corollary~\ref{cor:endpoints} the iterated limit of the threshold is $8/K$, so
$\lnec$ is not sharp at this end.
\item For every fixed $c$ and every $\lambda\le24/[K(2K-1)]$, almost-exact
recovery is impossible under Haar rotations.
\item Let $a_K=1-\tfrac12\log5+1/(K-1)$. If $c^2a_K>1$, almost-exact recovery
is possible for every $\lambda\ge16c^2/(K-1)^2$.
\item For every $K\ge4$ there are $c_0$ and $\lambda<8/K$ such that
almost-exact recovery is possible at $(c_0,\lambda)$, whereas at the same
$\lambda$ it is impossible under Haar rotations for all sufficiently small and
all sufficiently large fixed $c$.
\item At $c=1.52$, almost-exact recovery is possible for every
$\lambda>46/(K-1)^2$. Explicit instances of \emph{(v)} for $K=5,6,7$ are
$(c_0,\lambda)=(1.72,1.595)$, $(1.66,1.25)$ and $(1.64,1)$.
\end{enumerate}
\end{corollary}

Statement (iii) rests on the bound $g_2(v)<v^2/4$ for all $v>0$
(Lemma~\ref{lem:quadratic}). Statements (iv) and (v) are proved by hand, with
neither the limit $g_2$ nor numerical evaluation: (iv) inserts the entropy
bound \eqref{eq:elementary} into the star bound of \eqref{eq:multi} at
$(K-1)v=4$. Statement (v) uses Proposition~\ref{prop:third}(a) below, which gives
$\liminf A_n>K-1$ at $\lambda=8/K-a/c$ for fixed
$0<a<\frac{2(K-3)}3(8/K)^{3/2}$ and all large $c$. Statement (vi) is
computer-assisted: each case is a strict inequality for \eqref{eq:g2} at one
point, certified with interval arithmetic (Appendix~\ref{app:numerics}). By
(iii) and (vi) the smallest $\lambda$ at which recovery is possible for some
$c$ is of order $K^{-2}$, whereas the large-$c$ value is $8/K$. Heuristically,
for small $c$ the data carry too little information; for large $c$ only the
graph-alignment information $kv^2/4$ remains; in between, the $K-1$ edges at a
vertex pool into one channel at signal-to-noise ratio $(K-1)v$. The
problems at two values of $c$ are not nested: discarding coordinates of
rotated views does not give rotated views of lower dimension.

\begin{proposition}[Third order]
\label{prop:third}
\emph{(a)} For every $K\ge3$, $d\ge1$ and $v\ge0$,
\[
g_{K,d}(v)\ \ge\ \frac k2\,[v-\log(1+v)]
+\binom K3\frac{v^3\,[1-2v-(K-2)v^2]}{2(1+v)} .
\]
\emph{(b)} For fixed $d$ and $K\ge2$, as $v\to0$,
$g_{K,d}(v)=\frac{kv^2}4+\frac{k(K-3)}6\,v^3+O_{K,d}(v^4)$.
\end{proposition}

The right side of (a) is $kv^2/4+k(K-3)v^3/6-O_K(v^4)$ uniformly in $d$,
matching (b) to third order. Only triangles of edges contribute to the cubic
term, and (a) uses a Gaussian surrogate density whose conditional mean on an
edge is built from the two-edge paths closing a triangle. A matching uniform
upper bound is open; with it and the limit $g_K$, the threshold would be
$8/K-\frac{2(K-3)}{3c}(8/K)^{3/2}+o(1/c)$.

\begin{conjecture}
\label{conj:limit}
For every $K\ge3$ and $v\ge0$ the limit $g_K(v)=\lim_{d\to\infty}g_{K,d}(v)$
exists, so that the almost-exact threshold is the root of
$c^2g_K(\sqrt\lambda/c)=K-1$.
\end{conjecture}

%% file: sec_discussion.tex
\section{Discussion}
\label{sec:discussion}

\paragraph{Open questions.}
Open in the window are the limit of $g_{K,d}$ for $K\ge3$
(Conjecture~\ref{conj:limit}), the behaviour at equality $c^2g_{K,d}=K-1$,
and exact recovery above $\lambda_E$ (Proposition~\ref{prop:local}),
where the sufficient condition of \citet{niu2026procrustes} holds up to a
constant.
Unequal dimensions, unequal correlations for $K\ge3$ and non-Gaussian
features are not covered.

\paragraph{Computation.}
The decoders of Theorems~\ref{thm:universal} and~\ref{thm:criterion} search
over matchings. For two views the polynomial-time algorithm of
\citet{niu2026procrustes} requires $\rho^2>\sqrt\alpha$ with $\alpha\approx0.338$, whereas
$\rho\to0$ in the window. Low-degree polynomials
\citep{kunisky2022notes} suggest that the gap is real.
Let $P$ be the law of the $K$ views under uniform permutations and Haar
rotations, $Q_0$ that of independent standard Gaussian views, and
$\mathrm{Adv}_{\le D}=\sup_f\E_Pf/(\E_{Q_0}f^2)^{1/2}$ over nonzero
polynomials of degree at most $D$.

\begin{proposition}[Low-degree tests]
\label{prop:lowdeg}
For all $n,d,K\ge2$, $\rho\in[0,1)$ and $D\ge1$,
$\mathrm{Adv}_{\le D}^2-1\le\sum_{j}(4\rho\sqrt K\,j^{5/2})^j$, the sum being
over even $j$ with $4\le j\le D$.
\end{proposition}

Hence $|\E_Pf-\E_{Q_0}f|=o(\operatorname{Var}_{Q_0}(f)^{1/2})$ uniformly
over such $f$ when $\rho\sqrt KD^{5/2}\to0$, so degree-$D$ polynomials fail to
separate the two laws even weakly. For fixed $K$ this holds throughout the
window, including the dip, for $D=o((n/\log n)^{1/10})$. For $K=2$,
\citet{li2025shuffled} proves it for $D=o(1/\rho)$. A low-degree bound for
recovery \citep{schramm2022computational} is open.

%% file: ai_statement.tex
\section*{Use of AI assistants}
This work used AI assistants (Claude, Anthropic; Codex, OpenAI) for literature search, drafting and independently checking proofs, numerical checks and writing. The authors directed the work, checked every statement and proof, and take full responsibility for the content.

%% file: app_main.tex
\section{Universal recovery: proof of Theorem~\ref{thm:universal} and Corollary~\ref{cor:affine}}
\label{app:universal}

Let $P$ be the object law and $Q_{\cP}$ the product of its block marginals.
Fix $\gamma>0$ such that eventually $J\ge(1+4\gamma)L$. With $b,h$ as in
Section~\ref{sec:universal}, we have $b=o(n)$, $p=o(h)$ and $n+p^2=o(bL)$.
An orthonormal basis of the orthogonal complement of the constant vector
turns a batch of $b$ independent Gaussian tuples into $h$ independent
zero-mean Gaussian contrasts with the same covariance. Multiplying
\eqref{eq:score} by $b(q-1)L$ gives the maximised log likelihood over
full covariances minus that over block-diagonal covariances.

\paragraph{Cost of fitting a covariance.}
For $h$ independent $r$-dimensional contrasts, let $G$ be the gain in log
likelihood from fitting the covariance instead of using the true one.
After whitening, for the standard Gaussian data matrix $Z$,
\[
2G=\|Z\|_F^2-hr-h\log\det(Z^\top Z/h).
\]
In column Gram--Schmidt, the squared lengths in the span of the preceding
columns and its orthogonal complement are independent $\chi^2_{j-1}$ and
$\chi^2_{h-j+1}$ variables for column $j$, with conditional laws independent
of the preceding columns. The determinant is the product of the latter
squared lengths divided by $h^r$. For fixed $0<\theta<1$, integration against
the chi-squared densities gives
\[
\begin{aligned}
\log\E e^{\theta G}&=\sum_{j=1}^r\{f_j((1-\theta)h)-f_j(h)\},\\
f_j(u)&=\log\Gamma((u-j+1)/2)-(u/2)\log(u/2)+u/2.
\end{aligned}
\]
Stirling's formula gives $f_j(u)=-(j/2)\log(u/2)+O(1+j^2/u)$
uniformly for $j\le r=o(h)$ and $u\in\{h,(1-\theta)h\}$. Thus
$\log\E e^{\theta G}=O_\theta(r^2)$ independently of the true covariance.

\paragraph{The true matching.}
For a fixed batch and partition, the log likelihood gain in the score is
at least $\sum_{i=1}^h \iota_i-\sum_{A\in\cP}G_A$, where $\iota_i$ is the
true joint-to-product log density ratio of contrast $i$ and $G_A$ is the
fitting gain on block $A$. Markov's inequality with $\theta=1/2$ and a union
bound over blocks bound the probability of
$\sum_A G_A>\gamma(q-1)bL$ by $K\exp\{O_K(p^2)-\Omega_{K,\gamma}(bL)\}$.
Write $D_{\cP}=D_{[K]}(\cP)$. The covariance of a tuple whitened by
$Q_{\cP}$ has eigenvalues $\xi_j\in(0,q]$ with sum $p$. Under the joint law,
\[
\iota_i-D_{\cP}\ \stackrel{\mathrm{law}}{=}\
\tfrac12\sum_j(\xi_j-1)(Z_j^2-1),
\qquad \sum_j(\xi_j-1)^2\le4K^2D_{\cP}.
\]
The eigenvalue bound follows from Cauchy--Schwarz applied to the sum of the
$q$ block linear forms. The square bound follows from the curvature of
$x-1-\log x$ on $(0,K]$. The Gaussian moment generating function now gives
$\log\E e^{-u(\iota_i-D_{\cP})}\le C_K u^2D_{\cP}$ for sufficiently small $u>0$.
Since $hD_{\cP}\ge(1+3\gamma)(q-1)bL$ eventually, the probability of
$\sum_i\iota_i<(1+2\gamma)(q-1)bL$ is at most
$\exp\{-\Omega_{K,\gamma}(hD_{\cP})\}$. Union bounding over at most $2^n$
batches and a fixed number of partitions gives a true score at least
$1+\gamma$ with probability tending to one.

\paragraph{Excluding incorrect matchings.}
Condition on the true permutations. Consider $b$ incorrect tuples with the
same identity partition $\cP$ (views in the same block come from the same
object) and no object shared by two tuples. Their contrasts have law
$Q_{\cP}$, so the log score numerator is at most the gain from fitting a full
covariance under that law. For a fixed such batch and
$1/(1+\gamma)<\theta<1$, the chance of passing the test is bounded by
$\exp\{O_\theta(p^2)-\theta(1+\gamma)(q-1)bL\}$. There are at most
$\binom nb n^{(q-1)b}$ batches for the partition. The union probability
tends to zero since $n+p^2=o(bL)$. In a complete matching each object occurs
in at most $K$ tuples. Greedily selecting tuples of one identity partition
and discarding those sharing objects with each selected tuple removes at
most $K^2$ tuples per selection. Thus any matching with more than
$C_K b$ incorrect tuples, for $C_K=K^2$ times the number of nontrivial
partitions, contains an excluded batch. The score maximiser therefore makes
$O_K(b)$ tuple errors with probability tending to one. Every induced pair
is correct on the remaining tuples. The converse is the known-law
converse of \citet[Theorem~1(b)]{wanghu2026shared}.

\paragraph{Affine maps and finite families.}
Centring removes translations. Under invertible viewwise linear maps the
numerator and denominator determinants in the score acquire the same
factor, as do those defining $J$. This gives pointwise invariance and also
applies conditional on independent random maps. For a known centred finite
family, replace $p^2$ by $\log|\mathcal F_n|$ in the choice of $b$ and use
the original tuples as samples. For each partition score use the difference
of the maximum joint log likelihood and maximum block-product log
likelihood over the family. Relative to the true law in the respective
family, a maximisation gain exceeding $x$ has probability at most
$|\mathcal F_n|e^{-x}$ by the unit mean of each likelihood ratio. The true
batch uses this bound on the product fit and the same information-density
lower tail. The incorrect batch uses it on the joint fit, with the true
product law available in the denominator. Both union bounds and the batch
extraction apply with $\log|\mathcal F_n|=o(bL)$. The group sizes are bounded
by $(2^dd!)^K$ for signed coordinate permutations and $2^{Kd}$ for signs.

\section{Pairwise and exact recovery: proofs of Theorems~\ref{thm:pairs} and~\ref{thm:exact}}
\label{app:pairs-exact}

\begin{theorem}[Compatible pairwise recovery]
\label{thm:pairs}
Suppose $p^2=o(nL)$. A universal estimator returns mutually compatible
bijections for all pairs of views such that the overlap of the estimate of
$\sigma_{ab}$ with the truth tends to one in probability, simultaneously for
all pairs with $\liminf J^*_{ab}/L>1$. For a pair with $\limsup J^*_{ab}/L<1$ the
expected overlap of every estimator tends to zero, even for randomised
estimators that use all views and the true law.
\end{theorem}

\paragraph{Compatible pairwise recovery.}
For each subset $B$ of at least two views, compute the maximum batch
score $v_B$ and retain a maximiser. Give edge $ab$ weight
$\max_{B\supseteq\{a,b\}}v_B$ and the pair matching induced by a maximising
subset. For any fixed $\gamma>0$, Appendix~\ref{app:universal} shows that
with probability tending to one, simultaneously for all subsets $B$, every
matching of the views in $B$ with score at least $1+\gamma$ has at most
$C_{|B|}b_B$ wrong tuples. Here $b_B=o(n)$ is the batch size of the subproblem
and $C_{|B|}$ depends only on $|B|$. The statement covers maximisers selected by
the data, including ties, and it applies at every signal level. A subset witnessing a strict
margin in $J^*_{ab}/L$ gives $v_B\ge1+\gamma$ with probability tending to
one for some fixed $\gamma>0$. The witnessing subset may vary with $n$.
In a maximum-weight spanning tree the minimum weight on the path from
$a$ to $b$ is at least the weight of edge $ab$, by the edge exchange
property. Compose the tree bijections along paths, inverting them when
needed. Hamming distance is invariant under composition by bijections,
so the error on a path is bounded by the sum of its edge errors. All
outputs are compatible and the required pairs have $o_{\Prob}(n)$ errors.
The lower side follows from \citet[Theorem~2(b)]{wanghu2026shared}.

\begin{theorem}[Exact recovery under weak correlation]
\label{thm:exact}
Fix $\epsilon\in(0,2)$. If $p^2=o(nL)$, $\|R-I\|_{\mathrm{op}}\to0$ and
$I_*\ge(2+\epsilon)L$ eventually, a universal estimator recovers all relative
permutations exactly with probability tending to one. If $I_*\le(2-\epsilon)L$
eventually, the probability of exact recovery tends to zero for every estimator,
in every dimension, without the weak-correlation assumption, and with the law
known.
\end{theorem}

\paragraph{Localisation and estimation for exact recovery.}
Write $\eta=\|R-I\|_{\mathrm{op}}$. For a partition into $q$ blocks the
weak-correlation log determinant expansion gives
$D_{[K]}(\cP)=(1+O_K(\eta))A_{\cP}/2$, with
$A_{\cP}=\sum_{a<b\text{ separated}}\|R_{ab}\|_F^2$. To see this, put
$R_0=\operatorname{diag}_{\cP}R$ and expand
$\log\det(I+R_0^{-1/2}(R-R_0)R_0^{-1/2})$ using the zero trace of the
perturbation. Summing the $q$ block-versus-complement cuts, each
separated pair enters twice, so $A_{\cP}\ge(1-o(1))q I_*$. This gives
$J\ge(1-o(1))I_*/2$ and places the truth within $C_K b$ tuples of the
initial estimate from Appendix~\ref{app:universal} with probability
tending to one. Search this ball. For each pair of candidates fit a
centred covariance on their common tuples and compare the log Gaussian
likelihoods of their remaining tuples using that fit. The marginal row
multisets on the remainder are the same, so the mean terms cancel in the
difference. Use a candidate strictly beating all others if one exists,
and otherwise return the initial estimate. A singular fit is treated as
a tie.

For the analysis reindex truth to the identity and whiten the views.
The comparison is affine invariant. For a fixed competitor let $U$ be
its set of differing anchor tuples, of size $2\le m\le2C_K b$. Each view
permutes $U$ within itself, and the common tuples are exactly the true
tuples on $U^c$. The fitted precision $\widehat R_U^{-1}$ thus depends
only on $\mathcal F_U=\sigma(X_i:i\notin U)$. There are $M_n$ eligible
sets with $\log M_n=o(n)$ since $b=o(n)$. With $H=n-m-1$ and
$S_U=R^{-1/2}\widehat R_UR^{-1/2}$, the matrix $HS_U$ is a sum of $H$
independent standard Gaussian outer products. A $1/4$ net of size
$9^p$ and the chi-squared deviation bound $2e^{-Ht^2/8}$ for $0<t<1$
give $\sup_U\|S_U-I\|_{\mathrm{op}}=o_{\Prob}(1)$ by a union bound, using
$t=((p+\log M_n+\log n)/n)^{1/4}$. The covariance fitting bound with
$\theta=1/2$ also gives, simultaneously, with probability tending to one,
\[
\frac H2(\tr S_U-p-\log\det S_U)=O_K(p^2+\log M_n+\log n).
\]
On the operator-norm event, $x-1-\log x\ge (x-1)^2/8$ on the eigenvalue
range $[1/2,2]$. Inversion gives deterministic bounds of orders $o(1)$
in operator norm and $o(\sqrt L)$ in Frobenius norm for
$\widehat R_U^{-1}-R^{-1}$. Let $G_U\in\mathcal F_U$ be the event that
these bounds hold for this $U$. The probability that any $G_U$ fails
tends to zero.

\paragraph{Conditional comparison.}
A splitting pattern specifies the partition $\cP_i$ of each true
object's views by their destination tuples. Set
$Q=\sum_{i\in U}(|\cP_i|-1)$ and $A=\sum_{i\in U}A_{\cP_i}$, so
$A\ge(1-o(1))(m+Q)I_*$. Conditional on $\mathcal F_U$ on $G_U$, let
$T$ be the sum of lost true pair scores, with weights
$\widehat W_{ab}=-(\widehat R_U^{-1})_{ab}$. It is common to the
pattern. For a competitor $\tau$ let $F_\tau$ be its sum of new false
pair scores. Each pair type has the same number of lost and new scores.
For each $\cP_i$, the inverse identity
$R^{-1}=R_0^{-1}-R_0^{-1}(R-R_0)R^{-1}$ shows that on its off-block
entries $-R^{-1}$ differs from $R$ by $O_K(\eta)\|R-R_0\|_F$ in
Frobenius norm. The fitted precision adds at most
$m\|\widehat R_U^{-1}-R^{-1}\|_F^2=o(mL)$ to the sum of squared weight
errors, up to a constant factor. Consequently the conditional mean of
$T$ is $\mu=(1+o(1))A$ and the sum of squared lost weights is
$V_0=(1+o(1))A$. The conditional mean of $F_\tau$ is zero.

Represent $xF_\tau+yT$ as a symmetric block quadratic form
$X^\top B X/2$ in the rows indexed by $U$. Each block row of $B$ has
at most $2(K-1)$ blocks, each of operator norm $o(1)$ for $|x|,|y|\le2$.
The true and false blocks are disjoint, giving
$\|B\|_F^2=2(x^2+y^2)V_0$. Conjugation by $I_m\otimes R^{1/2}$
preserves the operator bound and changes the squared Frobenius norm by
a factor at most $1+o(1)$. The Gaussian quadratic-form generating
function and $-\log(1-z)-z\le(1+o(1))z^2/2$ then give
\[
\log \E[e^{xF_\tau+y(T-\mu)}\mid\mathcal F_U]
\le V(x^2+y^2)/2,\quad |x|,|y|\le2,\qquad V=(1+o(1))V_0 .
\]
The bounds hold uniformly on $G_U$. In particular, $\mu/V\le2$ and
$D=\mu^2/V\ge2(1+\epsilon_0)(m+Q)L$ for some fixed $\epsilon_0>0$.

\paragraph{Union over patterns.}
Set $w=mL$, $L_0=m\log(n/m)$, $M=Q\log m$, and $q=Q/m\ge1$ for
this paragraph. There are at most $e^M$ competitors per pattern
because each nonanchor block specifies one destination in $U$.
Fix $0<\delta\le\epsilon_0/2$. If $M\le L_0$, then
$L_0+M\le2qw/(1+q)\le(1+q)w/2$. Use $x=-y=\mu/(2V)$ to
bound the probability of any $F_\tau\ge T$ by
$e^{M-D/4}\le e^{-L_0-\delta w}$.
If $M>L_0$, use $L_0+M/q=w$ and weighted Cauchy--Schwarz to obtain
\[
(\sqrt{L_0+\delta w}+\sqrt{M+\delta w})^2
\le(1+q)(1+\delta+\delta/q)w\le D/2.
\]
Let $a=\sqrt{2(L_0+\delta w)/D}$ and $s=1-a$. Then $a<1/2$ and
$Ds^2/2\ge M+\delta w$. The common event $T<s\mu$ has probability at
most $e^{-Da^2/2}=e^{-L_0-\delta w}$. On $F_\tau\ge T\ge s\mu$
we have $sF_\tau-a(T-\mu)\ge(s^2+a^2)\mu$. Applying the moment
bound at $(x,y)=(s,-a)\mu/V$ and summing over the competitors
costs at most $e^{-L_0-2\delta w}$. The pattern probability on
$G_U$ is therefore at most $2e^{-L_0-\delta w}$ after averaging
over its complement data. The number of patterns with $m$ differing
objects is at most $\binom nm B_K^m\le e^{L_0+O_K(m)}$, with $B_K$
the $K$-th Bell number. Summing over $m\ge2$ and adding the probability
of any $G_U^c$ gives $o(1)$. This argument compares the truth with
every competitor within $2C_Kb$, regardless of the initial estimate.
The converse is \citet[Theorem~3(b)]{wanghu2026shared}.

\section{Computation in fixed dimension}
\label{app:fixed-dim}

\begin{proposition}[Computation in fixed dimension]
\label{prop:fixed-dim}
For fixed $p$ and $K$ let $N=n^{(K-1)(p+1)}$. If $\liminf J/L>1$, a universal
decoder achieves simultaneous almost-exact recovery in $O_{p,K}(Nn^K+N^2n)$
arithmetic operations.
\end{proposition}

The decoder enumerates the images of $p+1$ anchor rows in every other view,
fits a Gaussian law to each seed, matches greedily with each fit, and selects
among the resulting matchings by cross-checking each against all fits.

Let $r=p+1$, $u=L^{2/3}$, and $b_q=(q-1)L$. Enumerate the images of
$r$ fixed anchor rows in the other views, fit the Gaussian mean and
covariance on the resulting tuples, and discard singular fits. For each
remaining density $f$, take a maximal disjoint collection of tuples
satisfying $\log(f/f_{\cP})\ge b_q+3u$ for every nontrivial partition,
where $f_{\cP}$ is the product of its block marginals. Complete the
matching arbitrarily. For each fitted $g$ and each $\cP$ count the
rows of this completed matching with $\log(f/g_{\cP})<b_q+2u$.
Choose the matching with the smallest maximum count. The at most $N$
fits each take $O_{p,K}(n^K)$ operations to scan the tuples and form a
maximal collection. The cross-checks take $O_{p,K}(N^2n)$ operations.
Operations are counted with real arithmetic and logarithms at unit cost.

\paragraph{The fit on the true seed.}
Denote it by $f_0$. It is nonsingular almost surely. Consider any
nonempty block $A$ of views, including $A=[K]$, and write $P_A$ for the
true marginal law of the block. Whitening by the true mean and
covariance of the block turns the seed rows and a fresh true row into
standard Gaussian observations in fixed dimension and leaves the
density ratio $f_{0,A}/P_A$ unchanged. Hence the probability that
$|\log(f_{0,A}/P_A)|$ exceeds $u/(2K)$ at a fresh true object does not
depend on the true parameters, and it tends to zero because $u\to\infty$.
No moment of the log ratio is used here: the joint fit rests on $p+1$
seeds, so its whitened scatter matrix is Wishart with $p$ degrees of
freedom and the expectation of its inverse is infinite. The objects
outside the seed are independent of the fit. By Markov's inequality
applied to the number of them at which some block exceeds $u/(2K)$,
this number is $o_{\Prob}(n)$. Exclude these objects and the seed
objects. In \emph{any} disjoint tuple collection each excluded object
affects at most $K$ tuples. Hence, for a tuple with identity partition
$\cP$, the denominator error $|\log(f_{0,\cP}/Q_{\cP})|$ is at most $u$
except on $o_{\Prob}(n)$ tuples of any such collection, and on all but
$o_{\Prob}(n)$ true tuples the numerator error $|\log(f_0/P)|$ is at
most $u/(2K)$.

For true tuples $\log(P/Q_{\cP})$ has mean $D_{\cP}$ and variance
at most $2K^2D_{\cP}$, as above. The margin in $J/L$ implies that
all but $o_{\Prob}(n)$ true tuples exceed $b_q+5u$ for all
$\cP$. Together with the fit-error bounds, they pass the greedy test
for $f_0$. A fixed false tuple of identity partition $\cP$ disjoint
from the seed objects has law $Q_{\cP}$ conditional on the seed.
The chance it has $\log(f_0/Q_{\cP})\ge b_q+2u$ is at most
$e^{-b_q-2u}$. There are at most $n^q$ such tuples, so their number
is $o_{\Prob}(n)$. The denominator-error bound on disjoint
collections handles the rest of the selected tuples. Each selected
false tuple can block at most $K$ true tuples. Maximality and
arbitrary completion thus yield only $o_{\Prob}(n)$ errors for $f_0$.

\paragraph{Cross-checking all fits.}
For a fixed seed assignment, condition on all its at most $Kr$
underlying objects. The resulting $g$ is then fixed. On each
remaining true row, $\log(g_{\cP}/Q_{\cP})>u$ has chance at most
$Ke^{-u/K}$ by a union bound over blocks and the unit-mean marginal
likelihood ratios. For $s=\lceil n/\sqrt u\rceil$, the chance of
$s$ such exceptions is at most $2^n(Ke^{-u/K})^s$. This remains
$o(1)$ after union bounding over seeds and partitions. Thus the
true-seed matching has loss $o_{\Prob}(n)$ uniformly over the checks.

For a fixed fitted $f$ and partition, under the same seed
conditioning the chance of finding $s$ false tuples with disjoint
underlying objects, avoiding the seed, and with
$\log(f/Q_{\cP})\ge b_q+u$ on all $s$ is at most
$\binom ns n^{(q-1)s}\exp\{-s(b_q+u)\}$. The union over seeds and
partitions tends to zero. The selected matching, checked against
$g=f_0$, can fail this last inequality on only $o_{\Prob}(n)$ of its
false tuples after the denominator-error and seed exceptions.
More than $K^2s$ remaining false tuples of one identity partition
would contain a disjoint batch of size $s$ by the greedy extraction
in Appendix~\ref{app:universal}. Thus the winner has
$o_{\Prob}(n)$ incorrect tuples and proves the proposition.

\paragraph{Predetermined relative covariance nets.}
For two whitened views of dimension $\ell=\lfloor\sqrt L\rfloor$,
consider the cross block $\rho uv^\top$, with $v$ fixed unit, $u$
arbitrary unit, and $1-\rho=n^{-4}$. Here
$J=-\frac12\log(1-\rho^2)\sim 2L$. If a net point approximates
both $R(u)$ and $R(u')$ in Loewner order within a factor two,
then $R(u')\preceq4R(u)$. Testing on $(u,-v)$ shows
$1-\rho u^\top u'\le4(1-\rho)$, so $\|u-u'\|=O(n^{-2})$.
Projecting the upper spherical cap onto an $(\ell-1)$-ball of
radius $1/2$ and comparing volumes gives a required net size
$n^{\Omega(\sqrt L)}$.

\section{Above and at the transition: proofs of Proposition~\ref{prop:above} and Theorem~\ref{thm:explicit}}
\label{app:transition}

\paragraph{Reduction to two views and a second-moment bound.}
Reveal the rotations and mutual matches of all views other than the
target view. Undo the disclosed rotations and replace the known groups
of $j$ rows by their standardised sum $X$. The orthogonal contrasts
are independent of the sum and of the target view, conditional on the
target rotation, and their law is independent of it. The two-view
experiment therefore has a standard Gaussian design and target
\[
Y'=\sqrt a\,XO+\sqrt{1-a}\,Z,\qquad
a=\frac{j\rho^2}{1+(j-1)\rho},
\]
with independent standard Gaussian $X,Z$ and independent Haar $O$.
This reduction, with $j=K-1$, is the orthogonal cross-covariance
experiment of \citet[Lemma~47]{wanghu2026shared}.

For clarity, let $\Lambda_a$ be the likelihood ratio of the aligned
two-view experiment against independent views. Its second moment is
bounded by $(1-a^2)^{-n(n+1)/2}$. Indeed the Gaussian conditional
expectation operator with correlation $\sqrt a$ multiplies the Hermite
polynomials of degree $m$ by $a^{m/2}$. Haar averaging projects each
degree onto the subspace invariant under right multiplication by $O(d)$.
The squared Hilbert--Schmidt norm of this operator is
$\E_0\Lambda_a^2=\sum_m a^m\dim\mathcal H_m^{O(d)}$, where
$\mathcal H_m$ is the degree-$m$ Hermite subspace. Taking leading
homogeneous terms identifies its invariant subspace with the invariant
homogeneous polynomials of degree $m$. By the first fundamental theorem
for the orthogonal group \citep{weyl1939classical} these polynomials are generated by the
$n(n+1)/2$ row inner products of degree two. Counting monomials in those
generators gives the bound, including when there are relations among
them.

When $d/\sqrt{nL}\to\infty$ in Proposition~\ref{prop:above}, one has
$na^2=o(L)$. Under independent views the true relative permutation is
uniform and independent of the data. Let the estimator be arbitrary,
possibly randomised and not necessarily a bijection, and condition on
the data and on its randomness. For a fixed set of
$m=\lceil\alpha n\rceil$ positions, the chance that all of them are
correct is zero if the estimate repeats an image on the set and
$(n-m)!/n!$ otherwise. A union over the $\binom nm$ sets bounds the
chance of at least $m$ correct positions by $1/m!$. Applying Cauchy--Schwarz to the likelihood
ratio of the law that also contains the permutation gives the upper
bound $(1-a^2)^{-n(n+1)/4}/\sqrt{m!}=o(1)$ for every fixed $\alpha>0$.
The same bound applies when the estimator uses the independent
contrasts. Boundedness then gives vanishing expected overlap for the
chosen pair. Finally, a block of size $l$ has coordinate covariance
determinant $(1-\rho)^{l-1}(1+(l-1)\rho)$. For a partition of block
sizes $l_1,\ldots,l_q$, expansion gives
$D_{\cP}=(d\rho^2/2)\sum_{i<j}l_i l_j+O_K(d\rho^3)$.
The cross-block pair count is at least $(q-1)(K-q/2)$, minimised
at one block of size $K-q+1$ and $q-1$ singletons. Thus the minimum
normalised count over $q$ is $K/2$, attained by all singletons.
This gives $J\sim Kd\rho^2/4\sim b_0L$.

\paragraph{Proof of the explicit transition bounds.}
In the auxiliary experiment the marginal covariance on an edge is
$(1+v)I_{d^2}$. By maximum entropy and entropy subadditivity,
$g_{K,d}(v)\ge k[v-\log(1+v)]/2$. Conditional KL and convexity in
the law give $g_{K,d}(v)\le kv/2$. Substituting the lower bound
in Theorem~\ref{thm:criterion} gives the explicit sufficient
condition of Theorem~\ref{thm:explicit}.

For the upper bound, write $P_{\mathrm{al}}$ for the aligned, rotation-mixed
law and $P_0$ for independent databases. The total correlation
$D(P_{\mathrm{al}}\Vert P_0)$ is a sum of mutual informations between
view $j+1$ and the previous $j$ views. Revealing the previous rotations
can only increase each term, and the reduction above then bounds it by
$I(X;Y')$. Jensen's inequality bounds this mutual information by the
logarithm of the second moment, so its limit superior divided by $nL$
is at most $j^2\lambda/2$.

Also $Y'$ is independent of $O$ marginally, giving the identity
\[
I(X;Y')=-\frac{nd}{2}\log(1-a)-I(O;Y'\mid X).
\]
With probability tending to one, $X^\top X\succeq n(1-\delta_n)I$
for some $\delta_n\downarrow0$, by the Gaussian net bound since
$d=o(n)$. On this event, least squares followed by adding independent
Gaussian noise yields the experiment $\sqrt s\,O+G$, for
$s=na(1-\delta_n)/(1-a)$ and independent standard Gaussian $G$.
This bounds the conditional rotation information below by
$I(O;\sqrt s\,O+G)$ on that event. For this experiment, apply the
chain rule by columns and project each observation column onto the
orthogonal complement of the preceding signal columns. The remaining
prior is the uniform unit vector $V_r$ in dimension $r$, and
\begin{equation}
\label{eq:app-column-cost}
I(O;\sqrt s\,O+G)
\ \ge\ \sum_{r=1}^d
\left\{\frac r2\log(1+s/r)-s/r\right\}.
\end{equation}
Indeed, a $\chi_r$ variable $R_r$ independent of $V_r$ makes
$R_rV_r/\sqrt r$ Gaussian with covariance $I/r$. Coupling by the
same latent pair bounds the output KL from the matching Gaussian by
$\tfrac s2\E(1-R_r/\sqrt r)^2\le s/r$. The last bound uses
$|1-z|\le|1-z^2|$ for $z\ge0$ and $\operatorname{Var}(R_r^2)=2r$.
The KL is the entropy difference of the two outputs since their
covariances agree. Subtracting the noise entropy proves
\eqref{eq:app-column-cost}.

In the window $s/d\to jt$. The sum in \eqref{eq:app-column-cost}
divided by $d^2$ has limit $F(jt)/2$ by a Riemann sum and
$s\sum_{r\le d}1/r=o(d^2)$. The first term of $I(X;Y')/(nL)$
tends to $c^2 jt/2$. Taking the smaller bound on each view gives
$D(P_{\mathrm{al}}\Vert P_0)\le(B(c,\lambda)+o(1))nL$.
Equation~\eqref{eq:app-aligned-kl} below then bounds $\limsup A_n$.
The error bound follows from Theorem~\ref{thm:criterion} and
nonnegativity. Each term in $B$ is strictly increasing from zero to
infinity as a function of $\lambda$, since $0<F'(s)<1$ for $s>0$
and $F(s)=O(\log(1+s))$ as $s\to\infty$. Moreover
$B(c,\lambda)<K(K-1)c\sqrt\lambda/4$ for $\lambda>0$,
so its root exceeds $16/(K^2c^2)$.

\section{The joint rotation criterion: proof of Theorem~\ref{thm:criterion}}
\label{app:criterion}

\newtheorem{criterionlemma}{Lemma}[section]

Let $\Phi_d(r)$ be the auxiliary KL from independent Gaussian noise
for the vector of edge parameters $r\ge0$, with edge means
$\sqrt{dr_e}U_e$. All limits in this appendix are taken in the
window \eqref{eq:window} unless otherwise indicated.

Lemmas~\ref{lem:app-aux-convexity} and~\ref{lem:app-splitting-loss}
bound the information retained by a splitting pattern.
Lemma~\ref{lem:app-cross-coupling} transfers the cross-product scores
to a Gaussian experiment, where Lemma~\ref{lem:app-candidate-comparison}
bounds the probability that a candidate beats the true matching.
Lemma~\ref{lem:app-aligned-kl} uses the same coupling at the true
matching to identify the KL divergence needed for the converse.

\begin{criterionlemma}[Joint convexity of the auxiliary divergence]
\label{lem:app-aux-convexity}
For each $d$, $\Phi_d$ is jointly convex in $r$. Along the diagonal,
\begin{equation}
\label{eq:app-mmse-deriv}
g_{K,d}'(v)=\frac1{2d}\sum_e\E\|\E[U_e\mid Y]\|_F^2,
\qquad 0\le g_{K,d}'(v)\le k/2 .
\end{equation}
\end{criterionlemma}

\begin{proof}
Give each signal coordinate $S_i$ of $(\sqrt d\,U_e)_e$ its own
signal-to-noise ratio and denote the resulting divergence by $\Phi$.
Writing $m_i=\E[S_i\mid Y]$ and $C_{ij}=\operatorname{Cov}(S_i,S_j\mid Y)$,
one obtains
\[
\partial_i\Phi=\tfrac12\E m_i^2,\qquad
\partial_j\partial_i\Phi=\tfrac12\E C_{ij}^2 .
\]
To see this, increasing the ratio of coordinate $j$ by $h$ is
equivalent to adding $W=\sqrt h\,S_j+Z$ with independent standard
Gaussian $Z$, then orthogonally merging the two observations in that
coordinate. Given $Y$, the new likelihood ratio against standard
noise is $\E[\exp(\sqrt h\,wS_j-hS_j^2/2)\mid Y]$. Its conditional
KL is $h m_j^2/2+o(h)$. The posterior mean of $S_i$ becomes
$m_i+\sqrt h\,w C_{ij}+O_{L^2}(h)$ by expanding the posterior
numerator and denominator. At fixed $d$ the signal is bounded, say
$|S_j|\le M_d$, so for $0\le h\le1$ the conditional likelihood ratio
above is at least $e^{-M_d|w|-M_d^2/2}$. The remainders of the posterior
expansion carry this ratio in the denominator and are therefore
dominated by a polynomial times $e^{C_d(1+|w|)}$, which is integrable
under the Gaussian law. This justifies the expansion and the
differentiation under the integral. The expected
increase of the squared posterior mean is the expected square
of the increment, by the conditional expectation identity.
The entrywise square of the covariance matrix is positive
semidefinite by the Schur product theorem. Restricting to common
parameters on each edge gives joint convexity. Summing the coordinate
derivatives along the diagonal gives \eqref{eq:app-mmse-deriv},
using $\|U_e\|_F^2=d$. Continuity extends the bounds to the boundary.
\end{proof}

\begin{criterionlemma}[Information loss under a splitting pattern]
\label{lem:app-splitting-loss}
Let $\cP_i$ partition the views of object $i$ by their destination
tuples in a candidate matching. Write $Q=\sum_i(|\cP_i|-1)$ and let
$z_e$ be the fraction of true pairs of type $e$ kept by the candidate.
Then for every $v\ge0$,
\begin{equation}
\label{eq:app-split}
\Phi_d(vz)
\le\frac1n\sum_i\sum_{A\in\cP_i}d^2g_{|A|,d}(v)
\le\left(1-\frac Q{n(K-1)}\right)\Phi_d(v\one),
\end{equation}
where $g_{1,d}=0$.
\end{criterionlemma}

\begin{proof}
Let $f_l=d^2g_{l,d}(v)$. The sequence of increments
$f_l-f_{l-1}$ is nondecreasing. Indeed, the KL increment of adding
one edge equals its marginal KL plus its mutual information with
the previously included edges. To compare successive vertex
increments, add the edges to the new vertex in the same order on
the two old cliques, then add the extra edge on the larger clique.
Each shared increment is at least as large on the larger clique,
by data processing and exchangeability. Hence
$f_l\le(l-1)f_K/(K-1)$.
The vector $z$ is the average of the within-block
indicators of the true-object splitting partitions $\cP_i$. At a
single such indicator the KL is the sum of the clique KLs over
its blocks, since the blocks involve disjoint rotations.
Lemma~\ref{lem:app-aux-convexity} gives the first inequality,
and summing the clique bound gives the second.
\end{proof}

Use $\langle\cdot,\cdot\rangle_F$ for the Frobenius inner product
and define
\[
\ell_v(W,z)=\log\E_O\exp\left\{\sqrt{dv}
\sum_e\langle W_e,U_e\rangle_F-\frac{d^2v}{2}\sum_e z_e\right\}.
\]
For $W_e=\sqrt{z_e}Y_e$ this is the auxiliary log likelihood
ratio at parameters $vz$, including zero coordinates.
Under the auxiliary law at $t_nz$ its expectation is at most
$\Phi_d(t_nz)$, with equality at $v=t_n$. Its value is invariant
under vertexwise orthogonal changes of coordinates. A matrix
perturbation changes it by at most
$\sqrt{dv}\sum_e\|\Delta W_e\|_*$, with $\|\cdot\|_*$ the nuclear norm.

Remove the true rotations and reindex the true matching to the
identity. For a candidate $\tau$, split its products as
$C_e=X_a^\top P_e^0X_b/\sqrt n$ and
$D_e=X_a^\top P_e^1X_b/\sqrt n$, where $e=\{a,b\}$ with $a<b$.
The partial permutations $P_e^0,P_e^1$ select the retained diagonal
and new off-diagonal pairs, respectively. Both depend on $\tau$.

\begin{criterionlemma}[Uniform coupling of the cross-products]
\label{lem:app-cross-coupling}
There is a single event $\mathcal E$ of probability tending to one,
measurable in the original data and common to all candidates.
For each candidate $\tau$ fixed in advance, there is an extension of
the data probability space with probability measure $\Prob_\tau$.
On that extension, the matrices $(G_e^0,G_e^1)_e$ have independent
standard Gaussian entries, jointly over edges and masks for this
candidate. Define the ideal products
\[
C_e^\circ=z_e\sqrt{dt_n}I+\sqrt{z_e}G_e^0,\qquad
D_e^\circ=\sqrt{1-z_e}G_e^1
\]
on that extension. For each fixed $R_*>0$ there is an event
$\mathcal B_\tau$ with $\Prob_\tau(\mathcal B_\tau)\le e^{-R_*d^2}$.
On $\mathcal E\cap\mathcal B_\tau^c$, where $\mathcal E$ is read
from the data component of the extension,
\[
\sup_{0\le v\le\log L}
\max\left\{
|\ell_v(C,z)-\ell_v(C^\circ,z)|,\,
|\ell_v(C+D,\one)-\ell_v(C^\circ+D^\circ,\one)|
\right\}=o(d^2).
\]
The error bound is deterministic and uniform in $\tau$.
\end{criterionlemma}

\begin{proof}
Take $\mathcal E$ to be the event on which, for all view pairs
including equal indices and all partial permutations $P$,
\[
\|X_a^\top P X_b-\E(X_a^\top P X_b)\|_F\le C_{K,c}n\sqrt L .
\]
For fixed $P$, Gaussian fourth moments bound the variance of each
entry by $2n$, so the mean centred norm is at most $d\sqrt{2n}$.
Project each raw matrix in Frobenius distance onto the operator
norm ball of radius $4\sqrt n$. A sphere net bound gives probability
$1-e^{-\Omega(n)}$ that every matrix stays unchanged. The
centred norm as a function of the projected matrices has Gaussian
Lipschitz constant $O_K(\sqrt n)$ by the product difference
inequality and nonexpansiveness. Its mean changes by an exponentially
small amount by Cauchy--Schwarz and polynomial moment bounds.
Gaussian concentration and a union bound over $K^2(n+1)^n$
choices give $\mathcal E$ for a sufficiently large constant.

Fix $\tau$ before constructing the coupling and reveal views in
increasing order. At step $b$ collect the blocks
$(P_{ab}^j)^\top X_a/\sqrt n$, $a<b$, $j=0,1$, into a matrix $H$.
Given earlier views, $H^\top X_b$ has mean
$M=\theta H^\top\sum_{a<b}X_a$ and independent Gaussian noise
columns of covariance $S=\nu H^\top H$, with
$\theta=\rho/(1+(b-2)\rho)$ and $\nu=1-(b-1)\rho\theta$.
Let $T$ be block diagonal with blocks $z_{ab}I$ and
$(1-z_{ab})I$. Let $M_0$ have blocks
$z_{ab}\sqrt{dt_n}I$ and zero. On $\mathcal E$,
\[
\|S-T\|_F=O_K(\sqrt L),\qquad
\|M-M_0\|_F=O_K(\rho\sqrt{nL}),
\]
where the constants can depend on the fixed limiting window
parameters. To check the covariance, products of partial
permutations are partial permutations, the two masks on a given
edge are disjoint, and the mean of a cross-view block divided
by $n$ has Frobenius norm at most $\rho\sqrt d=O(\sqrt L)$.
The factor $\nu-1=O_K(\rho^2)$ is also within the bound.
For the mean use $\E(X_a^\top P X_b)=\rho\,\tr(P)I$ for
different views and $\tr(P)I$ for the same view, along with
$\theta(1+(b-2)\rho)=\rho$.

For this fixed $\tau$, use at each step $b$ a fresh standard
Gaussian matrix independent of the data and the earlier auxiliary
matrices. Apply the pseudoinverse of $S^{1/2}$ to $H^\top X_b-M$
and add the projection of the fresh matrix onto $\ker S$.
The resulting $Z_b$ satisfies $H^\top X_b-M=S^{1/2}Z_b$.
Conditional on the earlier views and the auxiliary matrices from
earlier steps for this candidate, the two contributions have
column covariances equal to the orthogonal projections onto
$\operatorname{ran} S$ and $\ker S$, respectively. They are
independent, so $Z_b$ has independent standard entries.
This conditional law is constant, making the $Z_b$ independent
across steps for this candidate. Their row blocks give the
$G_e^j$, and $T^{1/2}Z_b$ gives the ideal noise blocks.
These Gaussian laws and independence statements hold under
$\Prob_\tau$ before imposing $\mathcal E$ or the cutoff on $Z_b$.

In eigenbases of $S$ and $T$,
$\|S^{1/2}-T^{1/2}\|_F^2$ is a sum of
$(\sqrt{s_i}-\sqrt{t_j})^2$ weighted by the squared overlaps of
the eigenvectors. Using $(\sqrt s-\sqrt t)^2\le|s-t|$ and
Cauchy--Schwarz gives
$\|S^{1/2}-T^{1/2}\|_F^2\le\sqrt{2Kd}\|S-T\|_F$.
For every fixed $R_*>0$, choose the constant in
$\mathcal B_\tau=\{\max_b\|Z_b\|_F>C_{K,R_*}d\}$
so that the chi-squared tail bounds give
$\Prob_\tau(\mathcal B_\tau)\le e^{-R_*d^2}$.
On $\mathcal E\cap\mathcal B_\tau^c$, the noise difference in nuclear norm
is $O_{K,R_*}(d(dL)^{1/4})$ by the product inequality
$\|AB\|_*\le\|A\|_F\|B\|_F$. The mean difference costs
$O_K(\sqrt d\,\rho\sqrt{nL})$ in nuclear norm. Multiplied by
$\sqrt{d\log L}$, both are $o(d^2)$ in the window.
The same deterministic error bound applies to all candidates
because the data inequalities on $\mathcal E$ hold for every
partial permutation and the Gaussian norm cutoff is uniform.
Each candidate has its own $Z_b$, $G_e^j$ and exception
$\mathcal B_\tau$. If $A_\tau$ is an event in the original data,
its probability there equals $\Prob_\tau(A_\tau)$. Thus each
term $\Prob(\mathcal E\cap A_\tau)$ can be bounded on its own
extension, with $\mathcal B_\tau$ charged only to that term.
The union bound then sums these probabilities on the original
data space, so independence within each fixed candidate's
Gaussian construction suffices.
\end{proof}

Let $\mathcal V_n=[0,\log L]\cap L^{-1}\mathbb Z$ and put
$F_n=\Phi_d(t_n\one)$. For each candidate and $v\in\mathcal V_n$,
score the full cross-products by $\ell_v(C+D,\one)$. Let $S_\star$
be the maximum of this score over the grid at the true matching.

\begin{criterionlemma}[Per-candidate likelihood comparison]
\label{lem:app-candidate-comparison}
For each fixed $R_*>0$ there is a data event $\mathcal G\subseteq\mathcal E$
of probability tending to one, common to all candidates and grid points,
and a deterministic $a_n=o(d^2)$ such that for each fixed candidate
$\tau$ with splitting count $Q$,
\begin{equation}
\label{eq:app-candidate-bound}
\begin{aligned}
&\Prob\bigl(\mathcal G\cap
 \{\max_{v\in\mathcal V_n}\ell_v(C+D,\one)\ge S_\star\}\bigr)\\
&\hspace{2em}\le e^{-R_*d^2}
+|\mathcal V_n|\exp\left\{-\frac{F_nQ}{n(K-1)}+a_n\right\}.
\end{aligned}
\end{equation}
\end{criterionlemma}

\begin{proof}
We first impose two score bounds on $\mathcal E$. Require
$S_\star\ge F_n-o(d^2)$ and
$\ell_v(C,z)\le\Phi_d(t_nz)+o(d^2)$ simultaneously for every
realisable pattern and grid point, with deterministic error bounds.
For the first bound, the closest grid point has ideal expected
loss at most $kd^2(\sqrt v-\sqrt{t_n})^2/2=o(d^2)$ by
retaining the latent rotations in the model KL.
For the second, $C$ depends only on the pattern, so choose one
representative per pattern before observing the data. Apply
Lemma~\ref{lem:app-cross-coupling} to each representative and to
the true matching on their respective extensions. Ideal scores, as
functions of the standard Gaussian noise, are
$d\sqrt{k\log L}$-Lipschitz. For deviations
$d^2 L^{-1/4}$, Gaussian concentration has exponent of order
$d^2/(\sqrt L\log L)\gg n$. The ideal score law is unchanged
by mixing the true rotations because the score is invariant.
Consequently the expectation bounds apply. For each representative,
the probability that its data score violates the required bound
on $\mathcal E$ is at most its coupling exception probability plus
the ideal concentration bound, both taken without conditioning on
$\mathcal E$. The union bound over at most $B_K^n$ patterns and the
grid, together with the analogous true-score bound, shows that
the resulting event $\mathcal G$ has probability tending to one.
It is defined entirely by the data scores and $\mathcal E$, so the
same $\mathcal G$ applies to every candidate and grid point.

Now fix a candidate $\tau$ and use its own coupling. On
$\mathcal G\cap\mathcal B_\tau^c$, a grid point whose score reaches
$S_\star$ must satisfy
\[
\ell_v(C^\circ+D^\circ,\one)-\ell_v(C^\circ,z)
\ge \frac{F_n Q}{n(K-1)}-o(d^2)
\]
by Lemma~\ref{lem:app-splitting-loss}. Under $\Prob_\tau$,
$D^\circ$ is independent of $C^\circ$ for this candidate. Gaussian
integration over $D^\circ$ cancels the missing proportion $1-z_e$
of the normalising term on each edge inside the rotation integral.
Thus the exponential of the difference has conditional mean one
given $C^\circ$. Markov's inequality under $\Prob_\tau$ bounds the
chance of the displayed inequality. Sum the bounds over grid
points and add $\Prob_\tau(\mathcal B_\tau)$ once, since the
coupling bound holds over the whole grid. The event on the
left of \eqref{eq:app-candidate-bound} involves only data, so
its probability is the same under $\Prob_\tau$ and $\Prob$.
\end{proof}

\begin{criterionlemma}[KL approximation for the aligned law]
\label{lem:app-aligned-kl}
Let $P_{\mathrm{al}}$ be the aligned data law mixed over independent
Haar rotations and let $P_0$ be the product of the independent
standard Gaussian database laws. For $W$ the aligned cross-products,
\begin{equation}
\label{eq:app-aligned-kl}
D(P_{\mathrm{al}}\Vert P_0)=\E_{P_{\mathrm{al}}}\ell_{t_n}(W,\one)+o(d^2)
=\Phi_d(t_n\one)+o(d^2).
\end{equation}
\end{criterionlemma}

\begin{proof}
Conditional on the rotations, the aligned covariance of a
row is $I+\rho B$, where $B$ has zero diagonal blocks and
off-diagonal blocks $U_{ab}$ and their transposes.
Then $\|B\|_{\mathrm{op}}\le K-1$ and $\tr B^2=2kd$.
For $X$ the concatenated aligned data and $W$ the full
cross-products, the linear term in the conditional log
density ratio is $\sqrt{dt_n}\sum_e\langle W_e,U_e\rangle_F$.
The quadratic term is
\[
\frac{n\rho^2}4\tr B^2-\frac{\rho^2}2\tr(B^2 X^\top X)
=-\frac{kd^2t_n}2-\frac{\rho^2}2\tr\bigl(B^2(X^\top X-nI)\bigr).
\]
The expectation of the absolute value of the last term is
$o(d^2)$ uniformly over the rotations inside the mixture.
Indeed $\|B^2\|_F=O_K(\sqrt d)$ and Gaussian fourth moments give
$\E\|X^\top X-nI\|_F=O_K(\sqrt n\,d+n\rho\sqrt d)$.
The cubic remainder is bounded by
$C_K\rho^3(nd+\|X\|_F^2)$, also $o(d^2)$ in expectation.
The bounds on the two remainders are functions of $X$ alone and
hold for every rotation in the integral. They therefore bound the
error after taking the log of the rotation integral, giving the
first equality in \eqref{eq:app-aligned-kl}.
For the second, apply Lemma~\ref{lem:app-cross-coupling} to the true
matching, for which $z=\one$. Score invariance permits removal of
the true rotations before coupling, and the ideal expected score
is $\Phi_d(t_n\one)$. The absolute normalised scores
are bounded by a constant times $1+\sum_e\|W_e\|_F/d$
with $W$ replaced by the ideal products for the ideal score.
These bounds have uniformly bounded second moments by
Gaussian fourth moments of the data. Cauchy--Schwarz
handles the exceptional event.
\end{proof}

\begin{proof}[Proof of Theorem~\ref{thm:criterion}]
For achievability, maximise $\ell_v(C+D,\one)$ over all candidates
and the grid, with fixed tie breaking. This uses only the full
cross-products and the grid is independent of $\rho$. There are
at most $n^Q$ candidates per pattern, since the anchor block's
position is fixed for each object and each other block chooses a
destination. At least $\varepsilon n$ incorrect anchor tuples imply
$Q\ge\varepsilon n$. Since $F_n/(nL)=A_n$, the margin
$\liminf A_n>K-1$ makes the exponential term in
\eqref{eq:app-candidate-bound} beat $n^Q$ by $\exp\{-\Omega(nL)\}$,
absorbing $a_n=o(d^2)$, the grid size and the at most $B_K^n$ patterns.
Choose $R_*>(K-1)/c^2+1$ to sum the coupling exceptions over at most
$(n!)^{K-1}$ candidates. If $A_\tau$ is the data event that
candidate $\tau$ reaches the true score, the probability that
any candidate with at least $\varepsilon n$ incorrect anchor
tuples does so is bounded by
\[
\Prob(\mathcal G^c)+\sum_{\tau:\,Q\ge\varepsilon n}
\Prob(\mathcal G\cap A_\tau).
\]
The first term occurs once because
$\mathcal G$ is common to all candidates. The sum tends to zero by
Lemma~\ref{lem:app-candidate-comparison}, so the total probability
tends to zero. Invariance makes this bound uniform in the rotations.

For the converse, the reference $P_0$ is permutation invariant. The KL chain
rule bounds $I(\Pi;X_{\mathrm{shuffled}})$ by
$D(P_{\mathrm{al}}\Vert P_0)$ for the $K-1$ true relative permutations
$\Pi$. Given an estimated map, not necessarily a bijection, with $m$
erroneous positions, the true bijection is determined by the set of
these positions and by a bijection from it onto the $m$ values not
taken at the correct positions. There are at most
$\binom nm m!\le n^m$ candidates. Applying this count to each view yields
\[
(K-1)\log(n!)\le I(\Pi;X_{\mathrm{shuffled}})
+(K-1)\log(n+1)+n(K-1)\bar e_n L .
\]
Stirling's formula and Lemma~\ref{lem:app-aligned-kl} give the claimed
error bound. Simultaneous almost-exact recovery forces $\bar e_n\to0$
by boundedness, and thus requires $\liminf A_n\ge K-1$.
\end{proof}

\section{Endpoints: proof of Corollary~\ref{cor:endpoints}}
\label{app:endpoints}

As $c\downarrow0$ the root of the sufficient condition has
$t\to\infty$ and $t-\log(1+t)\sim t$, so
$\lambda_+(c)\sim16/(K^2c^2)$. The known-rotation bound below
$\lambda_B$, and $\lambda_B\le\lambda_+$ by
Theorem~\ref{thm:explicit}, squeeze the other root.

\paragraph{Tilted Haar means.}
For Haar $O$ tilted by $\exp(\tau)$ with
$\tau=\langle H,O\rangle_F$, write $\langle\cdot\rangle$
for tilted expectation and $u=\|H\|_{\mathrm{op}}$. Use
left derivatives $\partial_A$ for the skew matrices
$A=E_{ij}-E_{ji}$, $i<j$, and $\Delta=\sum_A\partial_A^2$.
Integration by parts gives
$\langle\Delta f+\sum_A(\partial_A\tau)\partial_A f\rangle=0$.
The identities $\sum_A A^2=-(d-1)I$ and
$\sum_A(\partial_A\tau)AO=H-OH^\top O=:D_H$
give
\[
(d-1)\langle O\rangle=H-\langle OH^\top O\rangle,\qquad
\|\langle O\rangle\|_{\mathrm{op}}\le2u/(d-1).
\]
Using $\sum_A ABA=B^\top-\tr(B)I$ for
$f=OH^\top O$ gives
\[
2(d-1)\langle OH^\top O\rangle
=2H-2\langle\tau O\rangle
+\langle D_HH^\top O+OH^\top D_H\rangle.
\]
Let $J_\tau=\sum_A(\partial_A\tau)^2=\langle H,D_H\rangle_F$,
so $0\le J_\tau\le2du^2$. Applying the same identity to
$f=\tau^2/2$ gives
$(d-1)\langle\tau^2\rangle=\langle(1+\tau)J_\tau\rangle$.
For $x=\sqrt{\langle\tau^2\rangle}$ and $d\ge2$ this implies
$x^2\le4u^2(1+x)$, hence $x\le2u+4u^2$.
The two drift terms have norms at most $2u^2$ each and
$\|\langle\tau O\rangle\|_{\mathrm{op}}\le x$. Substitution into
the formula for $\langle O\rangle$ yields
\begin{equation}
\label{eq:app-tilt}
\|\langle O\rangle-H/d\|_{\mathrm{op}}\le C(u+u^2)/d^2.
\end{equation}

\paragraph{Application to the auxiliary channel.}
Set $M_{ab}=\E[U_{ab}\mid Y]$ and orient edges by transposition
in the opposite direction. Given $Y$ and all rotations other
than $O_b$, the posterior of $U_{ab}$ is the tilt above at
$H=\sqrt{dv}\sum_{j\ne b}U_{aj}Y_{jb}$, with $U_{aa}=I$.
Write $B_Y=1+\max_e\|Y_e\|_{\mathrm{op}}/\sqrt d$. For
$0\le v\le1$, $u\le Kd\sqrt v B_Y$ and
$\E B_Y^4=O_K(1)$, by Gaussian operator norm tails
(a $1/4$ net in each of the two spheres suffices).
First average the crude tilted mean bound to get
$\|M_{aj}\|_{\mathrm{op}}\le C_K\sqrt v B_Y$ for $j\ne a$.
Next average \eqref{eq:app-tilt}. In $H/d$ the term $j=a$
is $\sqrt{v/d}\,Y_{ab}$, and the other terms contain $M_{aj}$.
Thus
\[
\|M_{ab}-\sqrt{v/d}\,Y_{ab}\|_{\mathrm{op}}
\le C_K(v B_Y^2+\sqrt v B_Y/d).
\]
Using $\|M\|_F\le\sqrt d\|M\|_{\mathrm{op}}$, Cauchy--Schwarz,
and $\E\|Y_{ab}\|_F^2=d^2(1+v)$ gives
$d^{-1}\E\|M_{ab}\|_F^2=v(1+v)+O_K(v^{3/2}+v/d)$.
Integrating \eqref{eq:app-mmse-deriv} gives \eqref{eq:smallv}.
For fixed $\lambda$ and sufficiently large fixed $c$, taking
$n\to\infty$ first now gives
$\limsup_n|A_n-k\lambda/4|\le C_K\lambda^{5/4}/\sqrt c$.
Since $k\lambda/4=K-1$ at $\lambda=8/K$, the two strict
claims follow from Theorem~\ref{thm:criterion}.

\section{Two views: proofs of Proposition~\ref{prop:gram} and Theorem~\ref{thm:curve}}
\label{app:curve}

\paragraph{Gram sufficiency.}
Two real $n\times d$ matrices with the same row Gram matrix
differ by a right orthogonal factor. Given the Gram matrices,
choose a measurable representative in each orbit and multiply
the representatives on the right by independent Haar matrices.
This gives the conditional law of the observations under every
value of the true permutations, since the original rotations
are independent Haar. It proves sufficiency and the converse
simulation statement. To compute moments, label the rows in
their true order. For an unordered pair $\{i,j\}$ of distinct
rows, $\E W_a(i,j)=0$ and $\E W_a(i,j)^2=1$ by independence of
the rows and marginal standardisation. For two different views,
the matched-entry covariance is
$d^{-1}\sum_{r,s}(\rho\,\one_{\{r=s\}})^2=\rho^2$.
Distinct unordered object pairs have zero covariance since
some row occurs once and is independent of the others.
The off-diagonal edge vector of one view is the image of
$\R^{nd}$ under a polynomial map into $\R^{\binom n2}$.
If $nd<\binom n2$, this image has Lebesgue measure zero,
by local Lipschitz continuity on bounded sets. The multiview
law is therefore singular against independent nondegenerate
Gaussian edge weights.

For the Gaussian graph-alignment model, these moments
identify the corresponding edge correlation as $r=\rho^2$,
so that $nr^2/L=\lambda$. The constant $8/K$ of
\citet{vassaux2025feasibility} is therefore expressed in the
same units as Corollary~\ref{cor:endpoints}. The singularity
calculation distinguishes the two observation laws at fixed $c$,
where $nd<\binom n2$ eventually.

\paragraph{The one-edge likelihood ratio.}
Let $P$ be the law of $Y=\sqrt{dv}\,U+G$ and let $Q$ be the
law of $G$. Write $\mu_Y$ for the empirical singular-value
law of $Y/\sqrt d$ and $\mu_Q$ for its counterpart under $Q$.
If $s_i$ are the singular values and $\mu=d^{-1}\sum_i\delta_{s_i}$,
orthogonal invariance and Gaussian translation give
\[
\psi_d(\mu)=d^{-2}\log(dP/dQ)
=-\frac v2+d^{-2}\log\E_O\exp\left(d\sqrt v\sum_i s_i O_{ii}\right).
\]
Sort the singular values and use $|O_{ii}|\le1$. Comparing
integrands at two sorted inputs yields
$|\psi_d(\mu)-\psi_d(\mu')|\le\sqrt v\,W_1(\mu,\mu')$.
Jensen's inequality and the same entry bound give
$-v/2\le\psi_d(\mu)\le-v/2+\sqrt v\int x\,d\mu$.
In particular, $\psi_d(\mu_Y)$ has a bounded second moment
under $P$ because $\E_P\int x^2\,d\mu_Y=1+v$.

\paragraph{The limiting laws and the null rate.}
Multiplication by $U^\top$ gives the singular values of
$\sqrt v I+G/\sqrt d$ under $P$. The real information-plus-noise
spectral limit \citep[Theorem~4.4]{guionnet2023asymptotics}
gives a limiting
squared singular-value law with Stieltjes transform $m$
(using $(x-\zeta)^{-1}$) satisfying
\[
m(\zeta)=\left[\frac v{1+m(\zeta)}-(1+m(\zeta))\zeta\right]^{-1}.
\]
For its symmetrisation, let $G_v$ denote the Cauchy transform
(using $(z-x)^{-1}$) of $\eta_v=\Ber_{\sqrt v}\boxp\SC_1$.
Semicircle subordination gives $G_v(z)=\omega/(\omega^2-v)$
with $\omega=z-G_v(z)$. The Stieltjes transform of the
square of $\eta_v$ is $-G_v(\sqrt\zeta)/\sqrt\zeta$. It
satisfies the displayed equation, hence is the spectral
limit by uniqueness in the class of Stieltjes transforms
of probability measures on $[0,\infty)$ \citep{dozier2007empirical}. Equivalently,
the rectangular convolution of the symmetrised spectra
is the ordinary free convolution at aspect ratio one
\citep{benaych2009rectangular,guionnet2023asymptotics}.
Thus $\nu_v=\cL(|X|)$ for $X\sim\eta_v$ is the limiting
singular-value law. The empirical second moment is
$d^{-2}\|\sqrt{dv}I+G\|_F^2\to1+v$ in probability by Gaussian
second moments, and $1+v$ is the second moment of $\eta_v$.
Together with weak convergence this gives $W_1$ convergence
in probability.

The Gaussian singular-value Jacobian gives the null joint
density on $[0,\infty)^d$ proportional to
$\prod_{i<j}|s_i^2-s_j^2|\prod_i e^{-ds_i^2/2}$.
In squared coordinates the factor $\lambda^{-1/2}d\lambda$
becomes $2\,ds$. The large deviation principle of
\citet[Theorem~3.1]{eichelsbacher2008large}, which holds in the weak
topology with a good rate function, applies with
$d$ particles, Vandermonde power one, coordinate exponent
two and one-body weight $e^{-s^2/2}$. This weight is positive
with locally Lipschitz logarithm and Gaussian tails.
If $\bar\nu$ symmetrises $\nu$ then
$\iint\log|x^2-y^2|\,d\nu(x)d\nu(y)=2\Sigma(\bar\nu)$
by averaging over the two signs. Thus the rate equals
$H(\bar\nu)=\frac12\int x^2d\bar\nu-\Sigma(\bar\nu)$ up to an
additive constant. A rate function has infimum zero, so the rate is
$H-\inf H$; we use this normalisation and not the constant in the
statement of the cited theorem. The GOE equilibrium minimises $H$ at
$\SC_1$ with value $3/4$ \citep{benarous1997large}. This gives the
null rate $R_0=H-3/4$ of Section~\ref{sec:curve}. The endpoint LDP
of \citet[Theorem~1.2 and Corollary~1.4]{guionnet2023asymptotics}, in
the square real case $m=n=d$, $\beta=1$, $\alpha_n\equiv0$ of that
paper, also applies to the deterministic means $\sqrt v I$ and $0$.
Their symmetrised initial laws are atomic, with second moments
identically $v$ and $0$. Their corresponding endpoint rates
at $\eta_v$ are zero under $P$ by typicality and $R_0(\nu_v)$
under $Q$ by uniqueness of the LDP rate.

\paragraph{From spectral balls to relative entropy.}
Let $B_\varepsilon$ be the open $W_1$ ball about $\nu_v$.
For fixed $\varepsilon>0$, $P(\mu_Y\in B_\varepsilon)\to1$.
Under $Q$, the $W_1$-closed ball is weakly closed by lower
semicontinuity, so the upper bound of the large deviation
principle applies to it. It is in fact weakly compact, since first
moments are bounded on it.
For the lower bound, the weak and $W_1$ topologies agree
on $\{\nu:\int x^2d\nu\le M\}$ by uniform integrability of
the first moments. Choose a weak neighbourhood of $\nu_v$
contained, on this set, in $B_\varepsilon$. The complement
of the moment bound under $Q$ has probability at most
$\exp\{-d^2(M/4-\log(2)/2)\}$ by a chi-squared tail bound
on $\|G\|_F^2$. Choose $M$ with this exponent strictly larger
than $R_0(\nu_v)$, which is finite by the bounded, compactly
supported semicircle-smoothed density. The weak lower bound
on the neighbourhood survives subtracting this tail.
After taking $d\to\infty$ and then $\varepsilon\downarrow0$,
the upper and lower limits of $d^{-2}\log Q(\mu_Q\in B_\varepsilon)$
both give $-R_0(\nu_v)$.

For every fixed $\varepsilon>0$ and all sufficiently large $d$,
$a_{d,\varepsilon}=d^{-2}\log[P(\mu_Y\in B_\varepsilon)/
Q(\mu_Q\in B_\varepsilon)]$ lies between the infimum and the
supremum of $\psi_d$ on the empirical laws in the ball,
by integrating $e^{d^2\psi_d}$ there. The oscillation
is at most $2\sqrt v\,\varepsilon$ and $a_{d,\varepsilon}$
is uniformly bounded at fixed radius by the first moment
bound on the ball. Cauchy--Schwarz and the second moment
bound therefore give
\[
|g_{2,d}(v)-a_{d,\varepsilon}|
\le 2\sqrt v\,\varepsilon
+O_{v,\varepsilon}\!\left(P(\mu_Y\notin B_\varepsilon)^{1/2}\right).
\]
The two limits give $g_{2,d}(v)\to R_0(\nu_v)=g_2(v)$ by
symmetrisation and $\int x^2d\eta_v=1+v$. The bound
\eqref{eq:app-mmse-deriv} gives equicontinuity, so convergence
is uniform on compact sets. The limit is convex with
$g_2(0)=0$, positive at all $v>0$ and unbounded by
\eqref{eq:elementary}. Convexity implies strict increase,
since for $0\le a<b$ one has $g_2(a)\le(a/b)g_2(b)$.
Now $A_n\to c^2g_2(\sqrt\lambda/c)$, so
Theorem~\ref{thm:criterion} gives \eqref{eq:curve} and
both strict threshold statements.

\paragraph{Comparison of roots.}
Theorem~\ref{thm:explicit} gives $\lambda_B\le\lambda^*$.
At second moment $1+v$ the semicircle maximises logarithmic
energy uniquely by rescaling the GOE equilibrium inequality.
The fourth free cumulant of $\eta_v$ is $-v^2$, so this
maximiser differs from $\eta_v$ for $v>0$. Therefore
$g_2(v)>\frac12[v-\log(1+v)]$ for $v>0$. It follows that
$\lambda^*<\lambda_+$.
We will also use the bounds
\begin{equation}
\label{eq:app-g2-upper}
g_2(v)\le\min\left\{\frac{v^2}2,\frac{v-F(v)}2\right\}.
\end{equation}
These follow from $\limsup A_n\le B(c,\lambda)$ at $K=2$
and $\lambda=c^2v^2$ together with the two-view limit.

\paragraph{Endpoint expansions.}
The subordination relation gives
\begin{equation}
\label{eq:app-cubic}
\omega^3-z\omega^2+(1-v)\omega+vz=0 .
\end{equation}
The semicircle subordination formula \citep{biane1997convolution}
gives $p_v(x)=\operatorname{Im}\omega(x+i0)/\pi$ for the density
of $\eta_v$, with $0\le p_v\le1/\pi$.
For a real $x$ with positive density the chosen root is the
nonreal root with positive imaginary part and the third root
$\omega_1$ is real. Since the roots sum to $x$,
$2\operatorname{Re}G_v(x+i0)=x+\omega_1(x,v)$.
The free heat-flow identity and the one-variable free Fisher
information formulas \citep{voiculescu1993entropy} give
\[
\begin{aligned}
\frac{d}{ds}\Sigma(\mu\boxp\SC_s)&=\tfrac12\Phi^*(\mu\boxp\SC_s),\\
\Phi^*(\eta_v)&=\frac{4\pi^2}{3}\int p_v^3
=\int (x+\omega_1(x,v))^2\,d\eta_v(x).
\end{aligned}
\]
Writing $\eta_v$ as the $\sqrt v$ dilation of
$\Ber_1\boxp\SC_{1/v}$ and using the scaling of energy and
Fisher information gives
\begin{equation}
\label{eq:app-free-derivative}
g_2'(v)=\frac12\left(1-\frac{1-\Phi^*(\eta_v)}{v}\right),\qquad v>0.
\end{equation}
The positive part of the largest imaginary part among the
cubic roots equals $\pi p_v$ on the real line. Indeed the
upper half-plane root extends continuously to the boundary,
and whenever the cubic at $x$ has a nonreal root of positive
imaginary part, that root continues to the upper half-plane
for nearby $z$ with $\operatorname{Im}z>0$ and hence is the
physical branch. This also gives continuity for the integrals
on compact positive $v$ intervals.

For small $v$, the real root extending $0$ is simple at
$v=0$ uniformly on $|x|\le 3$. The implicit function theorem
gives, on this interval,
\[
\omega_1=-xv+(x^3-x)v^2+(-x+4x^3-2x^5)v^3
+(-x+10x^3-15x^5+5x^7)v^4+O(v^5).
\]
The support stays in this interval for sufficiently small $v$.
The second, fourth and sixth moments of $\eta_v$, by the
free moment-cumulant formula, are $1+v$, $2+4v+v^2$ and
$5+15v+9v^2+v^3$. The eighth moment is $14+O(v)$.
Squaring $x+\omega_1$ and integrating yields
$\Phi^*(\eta_v)=1-v+v^2-v^3+2v^4+O(v^5)$.
Integrating \eqref{eq:app-free-derivative} gives
\begin{equation}
\label{eq:app-small-g2}
g_2(v)=v^2/4-v^3/6+v^4/4+O(v^5).
\end{equation}

For large $v$, $\eta_v$ has two equally weighted components
in $\pm\sqrt v+[-2,2]$, by symmetry and the operator norm
bound of the semicircular perturbation. In the positive
component write $x=\sqrt v+\xi$, $\omega=\sqrt v+w$ and
$\epsilon=v^{-1/2}$. Then \eqref{eq:app-cubic} becomes
\[
\epsilon w^3+(2-\epsilon\xi)w^2+(\epsilon-2\xi)w+1=0.
\]
The two bounded roots tend to the roots of
$2w^2-2\xi w+1=0$ and the remaining root is real and
diverges. This follows by continuity of the roots on
bounded disks containing the quadratic roots. Consequently
the recentered conditional density of the positive component
tends pointwise to $\pi^{-1}\sqrt{(2-\xi^2)_+}$, the density of
$\SC_{1/2}$. The uniform density bound gives convergence of
its logarithmic energy by dominated convergence. The
interaction contribution between positive and negative
components uses $\log|x-y|=\log(2\sqrt v)+O(v^{-1/2})$
uniformly there. Since
$\Sigma(\SC_s)=\frac12\log s-\frac14$, we obtain
\[
\Sigma(\eta_v)=\tfrac14\log v+\tfrac14\log 2-\tfrac18+o(1),\qquad
g_2(v)=v/2-\tfrac14\log v-\tfrac14\log 2-\tfrac18+o(1).
\]
Let $M=1/c^2$ and $v^*=g_2^{-1}(M)$. As $M\downarrow0$,
\eqref{eq:app-small-g2} gives
$v^*=2\sqrt M+\frac43M-\frac{16}9M^{3/2}+O(M^2)$
by substitution. As $M\to\infty$, the large-$v$ expansion
gives $v^*=2M+\frac12\log(4M)+\frac14+o(1)$.
Squaring and multiplying by $c^2$ gives \eqref{eq:asymptotics}.

\paragraph{A global quadratic bound.}
\begin{lemma}
\label{lem:quadratic}
For every $v>0$, $g_2(v)<v^2/4$. Consequently $\lambda^*(c)>4$ for every
$c\in(0,\infty)$.
\end{lemma}

\begin{proof}
Fix $v>0$ and a real $x>0$ at which $p_v(x)>0$. The cubic
\eqref{eq:app-cubic} at $z=x$ then has exactly one real root
$\omega_1=\omega_1(x,v)$. Its left side equals $-\sqrt v<0$ at
$\omega=-\sqrt v$ and $vx>0$ at $\omega=0$, so
$\omega_1\in(-\sqrt v,0)$. Put $r(x)=-\omega_1(x,v)\in(0,\sqrt v)$.
Substituting $\omega=-r$ in \eqref{eq:app-cubic} and solving for
$x$ gives
\begin{equation}
\label{eq:app-xr}
x\,r(x)=\frac{r(x)^2}{v-r(x)^2}-r(x)^2 .
\end{equation}
By the symmetry of $\eta_v$, $\omega_1(-x,v)=-\omega_1(x,v)$, so
\eqref{eq:app-xr} holds $\eta_v$-almost everywhere with $r$ odd and
$r^2<v$.

Next we show that $\int x\,(x+\omega_1)\,d\eta_v=1$. Recall that
$x+\omega_1(x,v)=2\operatorname{Re}G_v(x+i0)$, where
$G_v(z)=\int(z-y)^{-1}d\eta_v(y)$. For $\varepsilon>0$, Fubini's theorem
and the symmetry of the roles of $x$ and $y$ give
\[
2\int x\operatorname{Re}G_v(x+i\varepsilon)\,d\eta_v(x)
=\iint\frac{(x-y)^2}{(x-y)^2+\varepsilon^2}\,d\eta_v(x)\,d\eta_v(y).
\]
The right side tends to $1$ as $\varepsilon\downarrow0$ by bounded
convergence, since $\eta_v$ has no atoms. For the left side, write
$\omega=z-G_v(z)$ for $z\in\mathbb C^+$, so that
$G_v=\frac12\sum_\pm(\omega\mp\sqrt v)^{-1}$ and
$\operatorname{Im}z=\operatorname{Im}\omega\,
\bigl(1-\frac12\sum_\pm|\omega\mp\sqrt v|^{-2}\bigr)$. Since
$\operatorname{Im}\omega>0$, the last factor is positive, and the
Cauchy--Schwarz inequality gives
$|G_v(z)|^2\le\frac12\sum_\pm|\omega\mp\sqrt v|^{-2}<1$. Thus
$|x\operatorname{Re}G_v(x+i\varepsilon)|\le|x|$, which is integrable,
and $G_v(x+i\varepsilon)\to G_v(x+i0)$ by the continuity of the
boundary values. Dominated convergence gives the claim.
Since $\int x^2\,d\eta_v=1+v$, this is $\int x\,r\,d\eta_v=v$. Let
$m=\int r^2\,d\eta_v\in(0,v)$. The map $u\mapsto u/(v-u)$ is convex on
$[0,v)$, so integrating \eqref{eq:app-xr} and applying Jensen's
inequality gives
\[
v=\int\frac{r^2}{v-r^2}\,d\eta_v-m\ \ge\ \frac{m}{v-m}-m .
\]
Hence $(v+m)(v-m)\ge m$, that is $m+m^2\le v^2$, and so $m<v^2$.
Moreover
$\Phi^*(\eta_v)=\int(x+\omega_1)^2\,d\eta_v=(1+v)-2v+m=1-v+m$, and
\eqref{eq:app-free-derivative} becomes $g_2'(v)=m/(2v)<v/2$. Since
$g_2$ is continuous with $g_2(0)=0$, integration gives $g_2(v)<v^2/4$.
Finally $\lambda^*(c)=c^2t^2$ with $g_2(t)=1/c^2<t^2/4$, so
$\lambda^*(c)>4$.
\end{proof}

\section{More views: proofs of Theorem~\ref{thm:multi}, Corollary~\ref{cor:window} and Proposition~\ref{prop:third}}
\label{app:multi}

\paragraph{Edge, chain and star bounds.}
Relative entropy to a product law is the sum of the marginal
KL divergences plus the total correlation. This gives the edge
bound in \eqref{eq:multi}. Use
$d^2g_{K,d}(v)=kd^2v/2-I((O_a)_a;Y)$ to derive the other two
finite-dimensional bounds. Given $m$ known neighbours of a rotation,
the corresponding $m$ edges can be transformed by the known
orthogonal factors to independent noisy copies of that rotation.
Their standardised sum is the two-view experiment at $mv$, while
orthogonal contrasts are independent pure noise. The rotation
information in these edges is $d^2[mv/2-g_{2,d}(mv)]$.
In the information chain rule for the rotations, retaining
only the edges to earlier vertices bounds each conditional
term below by this expression with $m=a-1$. For the other
direction, the first chain term vanishes because $O_1$ is
independent of all relative rotations. In each remaining term
one can reveal the later rotations to increase the conditional
information, using independence of the rotations. Given all
other rotations, the nonincident edges supply only independent
noise around known signals, and the conditional information is
the same expression with $m=K-1$. Subtraction gives the chain
upper bound and the star lower bound in \eqref{eq:multi}.

\paragraph{Spectral bound.}
Stack the $O_a^\top$ into a $Kd$-by-$d$ matrix $V$ and augment
the edge observations by independent diagonal GOE blocks.
The resulting real symmetric matrix is
$M=\sqrt{dv}(VV^\top-I)+W$ under the signal law and $W$ under
the null, where $W$ has standard Gaussian entries above the
diagonal and variance two on the diagonal. Adding the blocks
does not change the KL. Set $N=Kd$ and consider the spectrum
of $M/\sqrt N$. The eigenvalues of the deterministic part
conditional on $V$ are $\sqrt{vK}(1-1/K)$ with multiplicity
$d$ and $-\sqrt{vK}/K$ with multiplicity $(K-1)d$, since
$V^\top V=KI$. By GOE invariance the spectral law depends
only on these eigenvalues. The semicircle deformation limit
for a bounded deterministic diagonal matrix
\citep{pastur1972spectrum} gives convergence in probability
of the empirical law to $\mu_v$. Under the null the GOE
spectral measure satisfies a large deviation principle in the weak
topology with speed $N^2$ and good rate function $I_{\mathrm{GOE}}$
\citep{benarous1997large}. Apply data processing to membership
of a closed ball about $\mu_v$ for a metric of weak convergence. If its probabilities
under the two laws are $p_N,q_N$, the binary divergence is
at least $p_N\log(1/q_N)-\log 2$. Here $p_N\to1$. Taking the
large-$N$ upper bound for $q_N$ and then shrinking the ball
gives $\liminf_d g_{K,d}(v)\ge K^2 I_{\mathrm{GOE}}(\mu_v)$.

\paragraph{Threshold bounds.}
Take the pointwise limits of the two-view quantities in
\eqref{eq:multi}. Define the sufficient root by the infimum
of positive $t$ where the maximum of the three limiting
lower bounds exceeds $(K-1)/c^2$. For any strictly larger
$t$, choose a point below $t$ with strict excess. Monotonicity
of $g_{K,d}$ and $t_n\to t$ transfer that excess to $A_n$,
without needing monotonicity of each lower bound.
The chain upper bound passes to the limit along $t_n$ by
compact uniform convergence of $g_{2,d}$. Its limiting
curve is continuous and strictly increasing from zero to
infinity and defines $\lnec$. Apply Theorem~\ref{thm:criterion}
on both sides to prove Theorem~\ref{thm:multi}.

\paragraph{Shape of the window.}
The bound \eqref{eq:app-g2-upper} puts $\lambda_B$ below
$\lnec$. For $t\ge0$, $g_2'\le1/2$ gives
\[
\sum_{j=1}^{K-1}\{g_2((K-1)t)-g_2(jt)\}
\le (K-1)(K-2)t/4 .
\]
Thus the star curve is at most the chain curve. The star
curve is convex, is nonpositive near zero, and diverges at
infinity, so it has a unique root at level $(K-1)/c^2$.
This root in $\lambda$ bounds both $\lnec$ and $\lsuf$ above.
Also $\lambda_B\le\lsuf$, by the sufficient and impossible
regions in Theorems~\ref{thm:explicit} and~\ref{thm:multi}.
For small $c$, the roots of $B$ and the star curve have
$t\to\infty$. At the $B$ root the second entry of each minimum
is active, since $\lambda=c^2t^2$, and
$F(jt)=\frac12\log t+O_K(1)$.
For the star root use the large-$v$ expansion of $g_2$.
In both cases the root equation gives
$t=4/(Kc^2)+\log(t)/K+O_K(1)$. Hence both roots in
$\lambda$ equal $16/(K^2c^2)+(16/K^2)\log(1/c)+O_K(1)$.
The intervening roots then have the same expansion.

For large $c$, \eqref{eq:app-small-g2} gives
$\lnec\to4(K-1)/\sum_{j=1}^{K-1}j^2=24/[K(2K-1)]$.
The edge bound gives $\limsup_{c\to\infty}\lsuf(c)\le8/K$.
For each fixed $\lambda<8/K$, Corollary~\ref{cor:endpoints}
excludes recovery for all sufficiently large fixed $c$.
Since $\lambda>\lsuf(c)$ suffices, the lower limit of
$\lsuf(c)$ is at least $8/K$. The same corollary gives the
iterated threshold constant.

For part (iii), Lemma~\ref{lem:quadratic} gives, for every $c$ and
$t=\sqrt\lambda/c$,
\[
c^2\sum_{j=1}^{K-1}g_2(jt)<\frac{\lambda}{4}\sum_{j=1}^{K-1}j^2
=\lambda\,\frac{K(K-1)(2K-1)}{24},
\]
which is at most $K-1$ when $\lambda\le24/[K(2K-1)]$. The chain curve is
continuous and strictly increasing, so such a $\lambda$ is strictly
below $\lnec(c)$, and Theorem~\ref{thm:multi} excludes almost-exact
recovery under Haar rotations. The same lemma shows that the root of
the edge bound exceeds $8/K$ at every finite $c$.

For part (iv), combine the star bound in \eqref{eq:multi} with
\eqref{eq:elementary} at $K=2$. With $s=(K-1)v$, for every $d$,
\[
g_{K,d}(v)\ \ge\ (K-1)\Bigl\{\frac{s-\log(1+s)}2-\frac{(K-2)s}{4(K-1)}\Bigr\}
=(K-1)\Bigl\{\frac{Ks}{4(K-1)}-\frac{\log(1+s)}2\Bigr\}.
\]
At $s=4$ the right side is $(K-1)a_K$. Let $\lambda\ge16c^2/(K-1)^2$,
so that $t=\sqrt\lambda/c\ge4/(K-1)$. Since $g_{K,d}$ is nondecreasing,
$t_n\to t$ and the right side is continuous in $s$,
$\liminf_nA_n\ge c^2(K-1)a_K>K-1$, and Theorem~\ref{thm:criterion}
gives almost-exact recovery. No limit in $d$ and no numerical
evaluation is used.

For part (v), fix $K\ge4$, put $\lambda_0=8/K$ and take
$0<a<\frac{2(K-3)}3\lambda_0^{3/2}$. For $v\in[0,1]$ and every $d$,
Proposition~\ref{prop:third}(a) and $v-\log(1+v)\ge v^2/2-v^3/3$ give
\begin{equation}
\label{eq:app-third-lower}
g_{K,d}(v)\ \ge\ \frac{kv^2}4+\frac{k(K-3)}6\,v^3-C_Kv^4,
\qquad C_K=\binom K3\frac{K+1}2 ,
\end{equation}
because $[1-2v-(K-2)v^2]/(1+v)=1-[3v+(K-2)v^2]/(1+v)$ and
$[3+(K-2)v]/(1+v)\le K+1$. Let $c_\star$ be a fixed value of $c$ and
$\lambda_\star=\lambda_0-a/c_\star$, with $c_\star$ so large that
$\lambda_\star>0$ and $t=\sqrt{\lambda_\star}/c_\star<1$. Since
$t_n\to t$, \eqref{eq:app-third-lower} at $v=t_n$ and
$d^2/(nL)\to c_\star^2$ give
\begin{align*}
\liminf_nA_n&\ \ge\ \frac{k\lambda_\star}4
+\frac{k(K-3)\lambda_\star^{3/2}}{6c_\star}
-\frac{C_K\lambda_\star^2}{c_\star^2}\\
&=K-1+\frac1{c_\star}\Bigl\{-\frac{ka}4
+\frac{k(K-3)\lambda_0^{3/2}}6\Bigr\}+O_K(c_\star^{-2}),
\end{align*}
where we used $k\lambda_0/4=K-1$ and
$\lambda_\star^{3/2}=\lambda_0^{3/2}+O_K(c_\star^{-1})$. The brace is
positive by the choice of $a$. Hence $\liminf_nA_n>K-1$ for every
sufficiently large $c_\star$, and Theorem~\ref{thm:criterion} gives
almost-exact recovery at $(c_\star,\lambda_\star)$. Fix one such pair
and call it $(c_0,\lambda)$; then $\lambda<8/K$. For this $\lambda$,
Corollary~\ref{cor:endpoints} excludes recovery under Haar rotations
for all sufficiently large fixed $c$. For small $c$, the upper bound
$g_{K,d}(v)\le kv/2$ of \eqref{eq:elementary} gives
$\limsup_nA_n\le kc\sqrt\lambda/2<K-1$ whenever
$c<4/(K\sqrt\lambda)$, and the converse of
Theorem~\ref{thm:criterion} applies. No limit in $d$ and no numerical
evaluation is used.

For $K\ge8$, part (iv) gives explicit instances of (v). The conditions
$c^2a_K>1$ and $16c^2/(K-1)^2<8/K$ hold together
exactly when $1/a_K<c^2<(K-1)^2/(2K)$. This interval is nonempty if
and only if $\alpha_0(K-1)^2>K+1$ with $\alpha_0=1-\tfrac12\log5$. Since
$\sum_{j=0}^5(13/8)^j/j!=19839493/3932160>5$, we have $\log5<13/8$
and $\alpha_0>3/16$. At $K=8$ this gives $49\alpha_0>147/16>9$. From $K$ to $K+1$
the difference $\alpha_0(K-1)^2-(K+1)$ increases by $\alpha_0(2K-1)-1>0$ for
$K\ge8$, so the inequality holds for every $K\ge8$.
For $c_0$ in the interval and $\lambda=16c_0^2/(K-1)^2<8/K$, recovery
is possible at $(c_0,\lambda)$ by part (iv), and the two ends are
excluded as above.

For the first statement of part (vi), the star bound with $s=(K-1)t$ equals
$(K-1)\{g_2(s)-(K-2)s/[4(K-1)]\}$, which is at least
$(K-1)(g_2(s)-s/4)$. At $c=1.52$ and $s=s_0=\sqrt{46}/1.52$, that is
at $\lambda=46/(K-1)^2$, the certified inequality
$g_2(s_0)-s_0/4>1/1.52^2$ of Appendix~\ref{app:numerics} makes the star
bound strictly exceed $(K-1)/c^2$. The lower bounds are continuous,
so the excess persists slightly below $s_0$, and by the definition of
$\lsuf$ and the monotonicity of the finite-dimensional information,
almost-exact recovery is possible for every $\lambda>46/(K-1)^2$.

For the second statement of part (vi), take the pairs $(c_0,\lambda)$
in the statement. In each case
$c_0^2\{g_2(s)-(K-2)s/[4(K-1)]\}>1$ at
$s=(K-1)\sqrt\lambda/c_0$ by Table~\ref{tab:app-certificates}, so the
star bound strictly exceeds $(K-1)/c_0^2$ and recovery is possible at
$(c_0,\lambda)$ as above. Since $\lambda<8/K$, the two ends are
excluded as in part (v).

\paragraph{A third-order lower bound in every dimension.}
We prove Proposition~\ref{prop:third}(a). Fix an order of the $k$ edges
and assign each triangle of views to the last of its three edges. For
an edge $e=(a,b)$ let $J_e$ be the set of third vertices of the
triangles assigned to $e$, and $m_e=|J_e|$. Then
$\sum_em_e=\binom K3$ and $m_e\le K-2$. With the convention
$Y_{ba}=Y_{ab}^\top$ and $U_{ba}=U_{ab}^\top$, set
\[
B_e=\frac1{\sqrt d}\sum_{j\in J_e}Y_{aj}Y_{jb},
\]
which is a function of edges earlier than $e$. Let $q$ be the density
of $(Y_e)_e$ under which, given the earlier edges, the entries of $Y_e$
are independent Gaussian with mean $v^{3/2}B_e$ and variance $1+v$.
Each conditional kernel integrates to one, so integrating the edges in
reverse order shows that $q$ is a probability density. Let $P$ be the
law of $(Y_e)_e$ in \eqref{eq:aux} under Haar rotations and $Q$ the law
of $(G_e)_e$. The function $\log(q/Q)$ is a polynomial, hence
$P$-integrable, and
\[
d^2g_{K,d}(v)=D(P\Vert Q)=D(P\Vert q)+\E_P\log\frac qQ
\ \ge\ \E_P\log\frac qQ .
\]
The logarithm is a sum over edges of
\[
-\frac{d^2}2\log(1+v)+\frac{\|Y_e\|_F^2}2
-\frac{\|Y_e\|_F^2}{2(1+v)}
+\frac{2v^{3/2}\langle Y_e,B_e\rangle_F-v^3\|B_e\|_F^2}{2(1+v)} .
\]
Since $\E_P\|Y_e\|_F^2=d^2(1+v)$, the first three terms have
expectation $d^2[v-\log(1+v)]/2$. For the last term condition on the
rotations. The noise matrices on distinct edges are independent and
centred, $\E[Y_{ab}\mid O]=\sqrt{dv}\,U_{ab}$, and
$U_{aj}U_{jb}=U_{ab}$. Hence $\E[Y_{aj}Y_{jb}\mid O]=dv\,U_{ab}$ and,
as $\|U_{ab}\|_F^2=d$,
\[
\E_P\langle Y_e,B_e\rangle_F=m_e\,d^2v^{3/2}.
\]
For one path, $\E[Y_{aj}^\top Y_{aj}\mid O]=d(1+v)I_d
=\E[Y_{jb}Y_{jb}^\top\mid O]$ and the two edges are conditionally
independent, so $\E\|Y_{aj}Y_{jb}\|_F^2=d^3(1+v)^2$. For $j\ne l$ in
$J_e$ the four edges are distinct, so
$\E[\langle Y_{aj}Y_{jb},Y_{al}Y_{lb}\rangle_F\mid O]
=\|dv\,U_{ab}\|_F^2=d^3v^2$. Therefore
\[
\E_P\|B_e\|_F^2=d^2\bigl[m_e(1+v)^2+m_e(m_e-1)v^2\bigr],
\]
and the expectation of the last term is
\[
d^2\,\frac{m_ev^3\,[2-(1+v)^2-(m_e-1)v^2]}{2(1+v)}
=d^2\,\frac{m_ev^3\,[1-2v-m_ev^2]}{2(1+v)} .
\]
Summing over edges, using $\sum_em_e=\binom K3$ and
$\sum_em_e^2\le(K-2)\binom K3$, and dividing by $d^2$ gives part (a).

\paragraph{Third order at fixed dimension.}
For part (b), set $S=(\sqrt d\,U_e)_e$ as an $N_0=kd^2$ dimensional vector.
It has zero mean, covariance $I$, and deterministic squared
norm $N_0$. Write $s=\sqrt v$ and let $Z$ be standard Gaussian
in this dimension. Under the null the likelihood ratio has
the expansion
$L_s(Z)=\E_S e^{sS\cdot Z-s^2\|S\|^2/2}
=1+\sum_{m\ge2}s^m h_m(Z)$,
where $h_m$ lies in the degree-$m$ Hermite subspace. In
particular $h_2=(\|Z\|^2-N_0)/2$, and
$\E h_3^2=\|\E S^{\otimes3}\|_F^2/3!$.
At fixed $d,K$ one may differentiate $\E[L_s\log L_s]$
through order eight near zero. The signal is bounded and
$L_s\ge e^{-s^2N_0/2}$ by Jensen, so derivatives are
dominated by a polynomial times an exponential linear in
$\|Z\|$. The expectation is even in $s$ by symmetry of $Z$.
Since $\E(L_s-1)=0$, the expansion of $(1+x)\log(1+x)$
and Hermite orthogonality give the terms through $v^3$ as
\[
\frac{v^2}{2}\E h_2^2+
v^3\left(\tfrac12 \E h_3^2-\tfrac16 \E h_2^3\right).
\]
Here $\E h_2^2=N_0/2$ and $\E h_2^3=N_0$. For the
third tensor, independent sign flips of vertex rotations
force every vertex degree in the three edge indices to
be even. Thus only triangles contribute. On each ordered
triangle the entry moment is $d^{-1/2}$ when the two
coordinate indices at each common vertex agree and is
zero otherwise, by the Haar second moment
$\E[O_{ij}O_{kl}]=\one_{\{i=k,j=l\}}/d$.
There are $d^3$ consistent index triples, so
$\|\E S^{\otimes3}\|_F^2=6\binom K3 d^2$.
Dividing the expansion by $d^2$ gives the cubic
coefficient $\binom K3/2-k/6=k(K-3)/6$ and the
$O_d(v^4)$ remainder for fixed $K$.

\section{Numerical evaluation}
\label{app:numerics}

For a two-point law $p\delta_a+(1-p)\delta_b$ convolved
with $\SC_1$, solve the cubic obtained from
\[
z=\omega+\frac{p}{\omega-a}+\frac{1-p}{\omega-b}.
\]
On a real grid the density is the largest nonnegative
imaginary part of the roots divided by $\pi$. Figure~\ref{fig:curve}
uses a tabulation of \eqref{eq:app-free-derivative}, with
the density evaluated on a uniform grid and the derivative
integrated on a logarithmic signal grid by the trapezoidal
rule. The small-$v$ expansion starts the integration at
$v=0.02$. A second evaluation applies the log-energy formula
directly on a uniform grid of cells of width $h$. It replaces
the diagonal value of the singular log kernel by
$\log h-3/2$, the average of $\log|x-y|$ for two uniform
points in the same cell, and subtracts the same-grid
semicircle energy before adding $v/2$. The spectral bound
uses the direct log-energy evaluation with the two atoms
of $\mu_v$ before convolution.

\begin{figure}[t]
\centering
\includegraphics[width=0.6\textwidth]{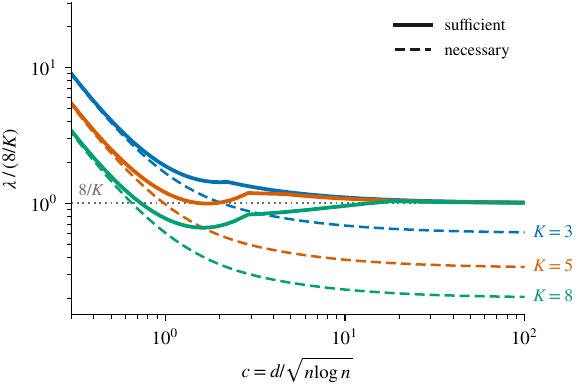}
\caption{The sufficient threshold $\lsuf$ (solid) and the necessary threshold
$\lnec$ (dashed) of Theorem~\ref{thm:multi} for $K=3,5,8$, divided by $8/K$.
For $K=5$ and $K=8$ the sufficient threshold falls below $8/K$ at intermediate
$c$. Double precision.}
\label{fig:multi}
\end{figure}

For the plot, search for the first strict crossing of the
target level on a logarithmic $t$ grid and interpolate between
its bracketing sites. Use level $1/c^2$ with $g_2$ for $K=2$
and $(K-1)/c^2$ with the three-bound maximum or the chain
curve for $K\ge3$. The plots are computed for 241 logarithmically
spaced $c$ values in $[0.1,100]$. Figure~\ref{fig:curve}(c) shows
$K=8$ and Figure~\ref{fig:multi} shows $K=3,5,8$, with both roots
divided by $8/K$. At the level $0.8$ marked in
Figure~\ref{fig:curve}(c), on this grid $\lnec>0.8\cdot8/K$ for
$c\le0.77$ and $\lsuf<0.8\cdot8/K$ for $0.97\le c\le2.74$. On this
grid the smallest $\lsuf$ is $1.589$ near $c=1.73$ for $K=5$ and
$0.659$ near $c=1.63$ for $K=8$.
The wider numerical sweep uses double-precision root
evaluation. Table~\ref{tab:app-thresholds} gives values before
this normalisation.

\begin{table}[htbp]
\centering
\caption{Numerical threshold values. The multiview columns give
$\lnec$ and $\lsuf$ in that order.}
\label{tab:app-thresholds}
\begin{tabular}{rrrrrr}
\toprule
& $K=2$ & \multicolumn{2}{c}{$K=3$} & \multicolumn{2}{c}{$K=10$}\\
$c$ & $\lambda^*$ & $\lnec$ & $\lsuf$ & $\lnec$ & $\lsuf$\\
\midrule
0.1 & 413.12 & 183.56 & 183.87 & 16.510 & 16.573\\
1   & 10.226 & 4.4555 & 5.0195 & 0.38526 & 0.49878\\
2   & 6.422  & 2.7069 & 3.8114 & 0.22466 & 0.44482\\
5   & 4.963  & 2.0297 & 3.1957 & 0.16360 & 0.60234\\
\bottomrule
\end{tabular}
\end{table}

\paragraph{The exact-recovery curve.}
The curve $\lambda_E$ in Figure~\ref{fig:curve}(b) solves
$c^2t\,g_2'(t)=2$ on the same grid of $c$, with $g_2'=\frac12(1-\mathrm{mmse})$
from the table used for $g_2$ (script \texttt{add\_exact\_curve.py}). The
inequality $t\,g_2'(t)<2g_2(t)$ quoted in Section~\ref{sec:curve} was checked
in double precision at $900$ logarithmically spaced points of $[0.02,4000]$;
the ratio $t\,g_2'(t)/(2g_2(t))$ equals $0.996$, $0.854$, $0.576$ and $0.502$
at $t=0.02$, $1$, $10$ and $1000$. This is a numerical observation and not a
proof. On the grid $\lambda_E/\lambda^*$ equals $3.88$, $1.97$ and $1.005$
at $c=0.1$, $1$ and $100$.

\paragraph{Interval certificates.}
The strict inequalities used in Corollary~\ref{cor:window}(vi)
are certified by interval arithmetic. Let $v>1$, so that the support
of $\eta_v$ has a gap at the origin, and parametrise its positive
component by $u=\operatorname{Re}\omega$ along the boundary values
$\omega=u+ib$ of the subordination function. The imaginary part of
$x=\omega+\omega/(\omega^2-v)$ vanishes on this curve. With
$A=\tfrac12\bigl(1+\sqrt{1+16vu^2}\bigr)$ this gives
\[
b^2=A-u^2-v,\qquad x=2u\Bigl(1-\frac vA\Bigr),\qquad |\omega^2-v|^2=A,
\]
for $u$ between $u_\pm=\sqrt{v+(1\pm\sqrt{1+8v})/2}$, and the density
at $x$ is $b/\pi$. Let $G=\omega/(\omega^2-v)$, so that $z=\omega+G$.
The function $\tfrac12\log(\omega^2-v)+\tfrac12G^2$ of $z$ has
derivative $G$ and equals $\log z+o(1)$ at infinity, so its real part
is the logarithmic potential of $\eta_v$. On the support
$G=(x-u)-ib$, and the potential is
$U=\tfrac14\log A+\tfrac12[(x-u)^2-b^2]$. By symmetry,
\[
\Sigma(\eta_v)=\frac2\pi\int_{u_-}^{u_+}U\,b\,\frac{dx}{du}\,du .
\]
The script \texttt{x6\_threshold\_star\_interval.py} uses the interval
type of the \texttt{mpmath} library at $35$ decimal digits. It
substitutes $u=u_-+(u_+-u_-)z$, divides $z\in[0,1]$ into $8192$ cells,
encloses the whole integrand on each cell, and sums the enclosures
times the common width $(u_+-u_-)/8192$. It first writes $b^2$ as
$(u-u_-)(u_+-u)(u+u_-)(u+u_+)/(A+u^2+v-1)$, which is exact and keeps
the enclosure nonnegative at the endpoints. Each decimal input is
given as a string and enclosed in an outward-rounded interval; for
instance the interval for $1.52$ contains $38/25$. The endpoints
reported below are rounded outward.

At $c=38/25$ and $s_0=\sqrt{46}/c$ the enclosures are
\[
g_2(s_0)-\frac{s_0}4\in[0.43590151,\,0.43654035],\qquad
\frac1{c^2}\in[0.43282548,\,0.43282549],
\]
and the difference lies in $[0.00307603,\,0.00371486]$.
Table~\ref{tab:app-certificates} lists the enclosures of
$c^2\{g_2(s)-(K-2)s/[4(K-1)]\}-1$ at $s=(K-1)\sqrt\lambda/c$ for the
points used in Corollary~\ref{cor:window}(vi) and two further values of
$K$. Double-precision quadrature gives $0.436220$ for the first
quantity, inside its enclosure.

\begin{table}[htbp]
\centering
\caption{Interval enclosures of the relative excess of the star bound
over the level $(K-1)/c^2$.}
\label{tab:app-certificates}
\begin{tabular}{rrrl}
\toprule
$K$ & $c$ & $\lambda$ & enclosure\\
\midrule
5 & 1.72 & 1.595 & $[0.00294286,\,0.00469260]$\\
6 & 1.66 & 1.25 & $[0.09858244,\,0.10025708]$\\
7 & 1.64 & 1 & $[0.17136952,\,0.17302952]$\\
10 & 1.6 & 0.45 & $[0.04740725,\,0.04899613]$\\
20 & 1.54 & 0.13 & $[0.16626828,\,0.16778256]$\\
\bottomrule
\end{tabular}
\end{table}

\clearpage
\section{Low-degree tests: proof of Proposition~\ref{prop:lowdeg}}
\label{app:lowdeg}

Write one view as $X\in\R^{n\times d}$ and let the group
$\Gamma=S_n\times O(d)$ act on it by $X\mapsto\Pi XO$. Both $P$ and
$Q_0$ are invariant under the action of $\Gamma^K$ on the $K$ views.
Averaging a polynomial over $\Gamma^K$ does not change its expectation
under $P$, does not increase its norm in $L^2(Q_0)$, and preserves the
degree in each view. The supremum defining $\mathrm{Adv}_{\le D}$ may
therefore be restricted to invariant polynomials, and for any basis
$(\phi_\beta)$ of the invariant polynomials of degree at most $D$ that
is orthonormal in $L^2(Q_0)$, the Cauchy--Schwarz inequality gives
\begin{equation}
\label{eq:app-adv}
\mathrm{Adv}_{\le D}^2=\sum_\beta(\E_P\phi_\beta)^2 .
\end{equation}
Let $\mathcal H_\ell$ be the Hermite subspace of order $\ell$ of one
standard Gaussian view, and $\mathcal H_\ell^\Gamma$ its invariant
part. The action of $\Gamma$ preserves the Gaussian measure and each
$\mathcal H_\ell$, so products $\prod_af_a(X_a)$ with $f_a$ in an
orthonormal basis of $\mathcal H_{\ell_a}^\Gamma$ and
$\sum_a\ell_a\le D$ form such a basis. The constant function
contributes $1$ to \eqref{eq:app-adv}.

\paragraph{Step 1: dimensions.}
For even $\ell\ge2$, $\dim\mathcal H_\ell^\Gamma\le\ell^{3\ell/2}$,
and $\mathcal H_\ell^\Gamma=\{0\}$ for odd $\ell$. Indeed, taking the
homogeneous part of top degree is a $\Gamma$-equivariant isomorphism of
$\mathcal H_\ell$ onto the homogeneous polynomials of degree $\ell$,
that is onto the symmetric tensors of order $\ell$ over
$(\R^n\otimes\R^d)^*$. After a reordering of the factors, the invariant
tensors lie in
\[
\bigl((\R^n)^{*\otimes\ell}\bigr)^{S_n}\otimes
\bigl((\R^d)^{*\otimes\ell}\bigr)^{O(d)} .
\]
The first factor is spanned by the indicators of the orbits of $S_n$ on
index tuples. An orbit is determined by the pattern of equalities among
the $\ell$ indices, so there are at most as many as set partitions of
an $\ell$-element set, which is at most $\ell^\ell$. By the first
fundamental theorem for the orthogonal group
\citep{weyl1939classical}, the second factor is spanned by the
contractions along perfect matchings of the $\ell$ indices. There are
$(\ell-1)!!\le\ell^{\ell/2}$ of them for even $\ell$ and none for odd
$\ell$.

\paragraph{Step 2: one basis function.}
Under $P$ one may write
$X_a=\Pi_a(\sqrt\rho\,S+\sqrt{1-\rho}\,Z_a)O_a$, where
$S,Z_1,\dots,Z_K$ are independent standard Gaussian matrices,
independent of the uniform permutations $\Pi_a$ and the Haar rotations
$O_a$. For invariant $f_a$ the permutations and rotations drop out.
Given $S$ the matrices $Z_a$ are independent, and Mehler's formula
gives $\E[f(\sqrt\rho\,S+\sqrt{1-\rho}\,Z)\mid S]=\rho^{\ell/2}f(S)$
for $f\in\mathcal H_\ell$. Hence, with $j=\sum_a\ell_a$,
\[
\E_P\prod_af_a(X_a)=\rho^{j/2}\,\E\prod_af_a(S).
\]
Call a view active if $\ell_a>0$ and let $r$ be the number of active
views. If $r=1$ the expectation vanishes. If $r\ge2$, H\"older's
inequality and Gaussian hypercontractivity, in the form
$\|f\|_r\le(r-1)^{\ell/2}\|f\|_2$ for $f\in\mathcal H_\ell$
\citep{janson1997gaussian}, give
$|\E\prod_af_a(S)|\le(r-1)^{j/2}$. A basis function of total order $j$
thus contributes at most $\rho^j(r-1)^j\le(\rho j)^j$ to
\eqref{eq:app-adv}.

\paragraph{Step 3: counting.}
By Step 1 the order of every active view is even and at least two, so
$j$ is even, $j\ge4$ and $2\le r\le j/2$. For given $j$ and $r$ there
are $\binom Kr\le K^{j/2}$ sets of active views, at most $2^{j-1}$
ways to distribute the orders, and for each distribution at most
$\prod_a\ell_a^{3\ell_a/2}\le j^{3j/2}$ basis functions. Summing over
the at most $j/2\le2^{j-1}$ values of $r$, the basis functions of total
order $j$ contribute at most
\[
4^jK^{j/2}j^{3j/2}(\rho j)^j=\bigl(4\rho\sqrt K\,j^{5/2}\bigr)^j
\]
to \eqref{eq:app-adv}. Summing over even $j$ from $4$ to $D$ proves the
proposition.

\paragraph{Consequences.}
Let $f$ have degree at most $D$ and write $u=4\rho\sqrt KD^{5/2}$.
Averaging over $\Gamma^K$ leaves $\E_Pf-\E_{Q_0}f$ unchanged and does
not increase the variance under $Q_0$, so $f$ may be taken invariant.
Expanding $f-\E_{Q_0}f$ in the invariant orthonormal basis and using
\eqref{eq:app-adv} without the constant term,
\[
|\E_Pf-\E_{Q_0}f|\le(\mathrm{Adv}_{\le D}^2-1)^{1/2}
\operatorname{Var}_{Q_0}(f)^{1/2}
\le\frac{u^2}{(1-u^2)^{1/2}}\operatorname{Var}_{Q_0}(f)^{1/2}
\]
when $u<1$. In the window $\rho^2\sim\sqrt{\lambda L/n}$, so for fixed
$K$ the right side is $o(\operatorname{Var}_{Q_0}(f)^{1/2})$ as soon as
$D=o((n/L)^{1/10})$. For $\rho>0$ the first nonzero level can be
computed exactly. For $n\ge2$ the space $\mathcal H_2^\Gamma$ is
two-dimensional, with orthonormal basis
$(\|\bar X\|_F^2-d)/\sqrt{2d}$ and
$(\|X-\bar X\|_F^2-(n-1)d)/\sqrt{2(n-1)d}$, where every row of
$\bar X$ is the average of the rows of $X$. Step 2 gives the matrix $\rho^2I_2$ of planted
expectations for each pair of views, so
$\mathrm{Adv}_{\le4}^2-1=2\binom K2\rho^4$. For two views the model is
that of \citet{li2025shuffled} with square orthogonal matrix and noise
level $\sigma=\sqrt{1-\rho^2}/\rho$, whose Theorem~2.2 covers
$D=o(\sigma)$.

%% file: app_exact.tex
\clearpage
\section{Exact recovery with two views: proof of Theorem~\ref{thm:exact-window}}
\label{app:exact}

We use the window \eqref{eq:window} with $K=2$. Write $O_0$ for
the true relative rotation and reindex the true correspondence to
the identity. Conditional on $O_0$, the rows obey
$X_{2,i}=\rho X_{1,i}O_0+\sqrt{1-\rho^2}Z_i$, with independent
standard Gaussian rows $X_{1,i},Z_i$. Put
\[
s=\frac{\rho^2}{1-\rho^2},\qquad \tau=c^2t,\qquad
q(v)=2g_2'(v),\qquad
\theta=\tfrac12\tau q(t)=c^2t g_2'(t).
\]
In particular $sd/L\to\tau$. Theorem~\ref{thm:curve} and the
derivative formula in Appendix~\ref{app:curve} give the differentiable
limit used below. Convexity, $g_2(0)=0$, and the positive lower bound
in \eqref{eq:elementary} imply $q(v)>0$ for $v>0$.

\paragraph{The curve $\lambda_E$.}
The function $g_2$ is convex and differentiable, so $g_2'$ is
continuous and nondecreasing, and $v\mapsto vg_2'(v)$ is continuous,
strictly increasing on $[0,\infty)$ and vanishes at zero. It is
unbounded because $vg_2'(v)\ge g_2(v)$. Hence $c^2tg_2'(t)=2$ has a
unique root $t_E$, and $\lambda<\lambda_E(c)=c^2t_E^2$ is equivalent
to $\theta<2$. Since $g_2(v)\le v/2$ by \eqref{eq:elementary} and
$g_2$ is convex, $g_2'\le1/2$. Thus $\theta\le c^2t/2$, so
$t_E\ge4/c^2$ and $\lambda_E(c)\ge16/c^2$. It remains to prove the
following: if $\theta<2$, then with probability tending to one a
transposition strictly improves the Haar-marginal likelihood of the
true correspondence, and the probability of exact recovery tends to
zero for every estimator under Haar rotations, even with known $\rho$.

\subsection{Posterior overlaps for aligned rows}

\begin{lemma}[Posterior mean and overlap]
\label{lem:y1-overlaps}
Suppose the training data consist of $N$ aligned rows with
$N/n\to\alpha\in(0,1]$. Let $M$ be the posterior mean of $O_0$,
$q_d=\|M\|_F^2/d$, and $r_d=\langle M,O_0\rangle_F/d$.
Then $q_d,r_d\to q(\alpha t)$ in probability. For each fixed
$\varepsilon>0$ there are $C_\varepsilon,b_\varepsilon>0$ such that
\[
\Prob(|r_d-q_d|>\varepsilon)
\le C_\varepsilon(e^{-b_\varepsilon d^2}+e^{-b_\varepsilon N}).
\]
\end{lemma}

\begin{proof}
Write $D_*=d^2$ and $S_*=\sqrt d\,O_0$. We first consider the
isotropic channel $Y_v=\sqrt v S_*+G$, with $G$ standard Gaussian.
Write $m$ and $C$ for the posterior mean and the entrywise
covariance matrix of $S_*$, after vectorisation for $C$.
On the same $S_*,G$ for all $v$, define
\[
F(v)=D_*^{-1}\log\E_S\exp\left\{
\sqrt v\langle G,S\rangle_F+v\langle S_*,S\rangle_F-vD_*/2
\right\},
\]
where $S$ has the prior law of $S_*$. Its expectation is $g_{2,d}(v)$.
Haar invariance keeps the conditional expectation given $S_*$ constant,
and the Lipschitz constant in $G$ is $\sqrt{v/D_*}$. On compact positive
intervals, $F''$ has a deterministic lower bound when
$\|G\|_F\le2\sqrt{D_*}$. Indeed the second derivative of the exponent
divided by $D_*$ is bounded below there, and the additional posterior
variance is nonnegative. Gaussian concentration at three points and
left and right difference quotients for $F$ plus a fixed quadratic
function give $F'(v_d)\to g_2'(v_*)$ whenever $v_d\to v_*>0$.
The bound $|F'(v_d)|\le 3/2+\|G\|_F/(2\sqrt{v_dD_*})$ gives
convergence in $L^2$. With $r_d=\langle m,S_*\rangle_F/D_*$
and $q_d=\|m\|_F^2/D_*$, differentiation gives
\[
F'=r_d-\tfrac12+\frac{\langle G,m\rangle_F}{2\sqrt vD_*}
=\tfrac12r_d-\tfrac12+\frac{\langle Y_v,m\rangle_F}{2\sqrt vD_*}.
\]
The second expression yields $r_d-q_d=2(F'-\E[F'\mid Y_v])$,
which tends to zero in $L^2$.

The coordinate derivative identities used for
\eqref{eq:app-mmse-deriv} give
$g_{2,d}''(v)=\E\tr(C^2)/(2D_*)$.
Choose $v_d\in[v_*,v_*+1/d]$ with $g_{2,d}''(v_d)\le d/2$,
using $0\le g_{2,d}'\le 1/2$. Twice applying Gaussian integration
by parts conditional on $S_*$, with
$\nabla_G m=\sqrt v C$ in vectorised coordinates, gives
\[
\E\big(\langle G,m\rangle_F-\sqrt v\tr C\big)^2
=\E\|m\|_F^2+v\,\E\tr(C^2).
\]
Dividing by $D_*^2$ at $v_d$ gives $o(1)$. Since
$\tr C=D_*-\|m\|_F^2$, the first expression for $F'$ shows
$F'=r_d-q_d/2+o_{L^2}(1)$ at these parameters. This gives
$q_d,r_d\to q(v_*)$. For any other sequence tending to $v_*$,
couple the weaker channel to the stronger by adding an independent
Gaussian observation. The expected squared distance of posterior means
divided by $D_*$ is the difference of their expected overlaps,
which are $2g'_{2,d}$ at the two parameters. This difference tends
to zero by convexity and differentiability of the limiting $g_2$.
Both overlaps thus have the same limit along any such sequence.

For the regression, let $A=X_{1,T}^{\top}X_{1,T}$, with $T$ the
training rows. Conditional on the design, a sufficient Gaussian
statistic is $A^{-1/2}X_{1,T}^{\top}X_{2,T}/\sqrt{1-\rho^2}$.
It has the law of $Y_v=\sqrt v B S_*+G$, where
$B=(A/N)^{1/2}$ and $v=Ns/d\to\alpha t$. With probability tending
to one, $(1-\delta_n)I\preceq B^2\preceq(1+\delta_n)I$ for a
deterministic $\delta_n\downarrow0$. This channel is between the
isotropic channels at $v(1-\delta_n)$ and $v(1+\delta_n)$ in the
order of Gaussian degradation. In fact, a channel with coefficient
$C_1$ is obtained from a channel with square invertible coefficient
$C_2$ by left multiplying by $C_1 C_2^{-1}$ and adding independent
Gaussian noise when $C_1^\top C_1\preceq C_2^\top C_2$.
The squared posterior mean difference between either endpoint and
the regression channel is bounded in expectation by the difference
between the endpoints, by the conditional expectation identity.
This proves the overlap convergence for the regression.

For the exponential bound, fix the design and repeat the difference
quotient argument for
\[
F_B(v)=D_*^{-1}\log\E_S\exp\left\{
\sqrt v\langle G,BS\rangle_F+v\langle BS_*,BS\rangle_F
-vD_*a_B/2\right\}.
\]
Here $a_B=\tr(B^2)/d$, and all prior signals satisfy
$\|BS\|_F^2=D_* a_B$.
The conditional mean given $S_*$ is constant by right invariance,
and the Gaussian Lipschitz constant is $\sqrt{va_B/D_*}$.
For $\|B^2-I\|_{\rm op}\le\delta$, the mean lies between
$g_{2,d}(v(1-\delta))$ and $g_{2,d}(v(1+\delta))$ by the same
degradation, which also preserves the zero-signal reference law.
Given a fixed derivative tolerance $h>0$, choose a small fixed
difference quotient spacing using differentiability at $\alpha t$.
Then take $\delta$ smaller so that the mean brackets at the three
points preserve the tolerance. The lower bound on $F_B''$ on
$\{\|G\|_F\le2\sqrt{D_*}\}$ is uniform over these designs.
Gaussian concentration thus bounds
$\Prob(|F_B'(v)-g'_2(\alpha t)|>h\mid B)$ by $C e^{-bD_*}$,
uniformly on the design event for large $n$.

Set $r_B=\langle BS_*,Bm\rangle_F/D_*$ and
$q_B=\|Bm\|_F^2/D_*$ for $m=\sqrt d M$. Differentiation gives
$r_B-q_B=2(F_B'-\E[F_B'\mid Y_v,B])$.
The derivative has uniformly bounded conditional second moment.
For its conditional expectation, truncate the deviation from
$g'_2(\alpha t)$ at $h$. The expected part beyond $h$ is
exponentially small by Cauchy--Schwarz, and Markov bounds the
probability that its conditional mean exceeds $h$. Finally
$|r_B-r_d|+|q_B-q_d|\le2\delta$. Taking $h,\delta$ sufficiently
small and using the Gaussian design tail $C e^{-bN}$ at fixed
$\delta$ proves the result.
\end{proof}

\subsection{The likelihood ratio for a fixed transposition}

Fix $i,j$ and let $\mathcal T$ contain the other $n-2$ aligned rows
and the standardised sum of rows $i,j$ in both views. With column
vectors for the differences, set
\[
x=(X_{1,i}-X_{1,j})^\top/\sqrt2,\qquad
w=(X_{2,i}-X_{2,j})^\top/\sqrt{2(1-\rho^2)}.
\]
Conditional on $O_0$, the orthogonal sum and difference transform
gives independent paired observations. In particular $\mathcal T$
has the law of $n-1$ aligned rows and $x$ is independent of
$(\mathcal T,O_0)$. Given $\mathcal T,x$, use $\pi=\cL(O_0\mid\mathcal T)$,
$M=\E[O_0\mid\mathcal T]$, $V=O^\top x$ for $O\sim\pi$,
$\mu=M^\top x$, and $a=\sqrt s\,\mu$. If $\varphi$ denotes the
standard Gaussian density and also its measure, the predictive
densities under the truth and the transposition are
$p_\pm(w)=\E_\pi\varphi(w\mp\sqrt s\,V)$.
The sum row is common to the two likelihoods, and the
$\|V\|^2=\|x\|^2$ terms cancel. The true log likelihood minus
the transposed log likelihood is exactly
\begin{equation}
\label{eq:y1-rank-one}
\Delta(w)=\log\E_\pi e^{\sqrt s\,w\cdot V}
-\log\E_\pi e^{-\sqrt s\,w\cdot V}.
\end{equation}

Two estimates will be used for this predictive experiment.
First, averaging a posterior draw and the data is equivalent to
averaging the true rotation and the data. Conditional on
$(\mathcal T,O_0)$, $\langle O_0^\top x-\mu,\mu\rangle$
is a Gaussian quadratic form with trace $d(r_d-q_d)$,
operator norm at most $2$ and Frobenius norm at most $2\sqrt d$
for its symmetric matrix. Lemma~\ref{lem:y1-overlaps} and the
quadratic-form tail bound give
\begin{equation}
\label{eq:y1-projection-fixed}
\E_{\mathcal T,x}\pi\{|\langle V-\mu,\mu\rangle|>\varepsilon d\}
\le C_\varepsilon e^{-b_\varepsilon d}
\quad\text{for each fixed }\varepsilon>0.
\end{equation}
By Markov and a diagonal choice, there are deterministic
$\varepsilon_n\downarrow0$ and $B_n/(\rho d+L)\to\infty$
such that, with probability tending to one in $(\mathcal T,x)$,
\begin{equation}
\label{eq:y1-projection-tail}
\delta=\pi\{|\langle V-\mu,\mu\rangle|>\varepsilon_n d\}\le e^{-B_n},
\qquad \|x\|^2\le2d .
\end{equation}

Second, the prediction has small mean-centred KL:
\begin{equation}
\label{eq:y1-pred-kl}
\E_{\mathcal T,x}D(p_+\Vert N(a,I))=o(L).
\end{equation}
To see this, for fixed $\mathcal T,x$, let
$m_u=\E[V\mid\mathcal T,x,\sqrt u V+Z]$ for independent standard
Gaussian $Z$. The Gaussian information--MMSE identity gives
\[
D(p_+\Vert N(a,I))
=\tfrac12\int_0^s\E[\|m_u-\mu\|^2\mid\mathcal T,x]\,du
\le\tfrac s2\E[\|m_s-\mu\|^2\mid\mathcal T,x].
\]
Here the integral follows by subtracting the conditional mutual
information from $s\E[\|V-\mu\|^2\mid\mathcal T,x]/2$, and its
integrand is nondecreasing by Gaussian degradation. At $u=s$
the difference row restores $n$ exchangeable training pairs.
If $M_{\mathrm{all}}$ is their posterior mean, then
$m_s=M_{\mathrm{all}}^\top x$. Exchangeability gives
\[
\E\|m_s\|^2=n^{-1}\E\|X_{1,\mathrm{all}}M_{\mathrm{all}}\|_F^2
=\E\|M_{\mathrm{all}}\|_F^2+o(d)=dq(t)+o(d).
\]
The second equality uses $L^1$ operator-norm convergence of the
Gaussian sample covariance and $\|M_{\mathrm{all}}\|_{\rm op}\le1$.
The last follows from Lemma~\ref{lem:y1-overlaps}. Likewise
$\E\|\mu\|^2=dq(t)+o(d)$ since $x$ is independent of the training
data. Orthogonality of nested conditional means gives
$\E\|m_s-\mu\|^2=o(d)$. Since $sd=O(L)$, this proves
\eqref{eq:y1-pred-kl}.

\paragraph{The Gaussian midpoint and the lower tail.}
On the event in \eqref{eq:y1-projection-tail}, truncate $\pi$ to
the good projection set. Denote the truncated predictive densities
by $p_\pm^g$, the truncated distribution of $\sqrt s(V-\mu)+Z$
by $R_g$, and its log density ratio to $\varphi$ by $f$.
The mixture entropy identity bounds
$(1-\delta)D(R_g\Vert\varphi)$ by
$D(p_+\Vert N(a,I))+\log 2=o_{\Prob}(L)$.
The Lipschitz constant of $f$ is at most $2\sqrt s\|x\|=O(\sqrt L)$.
Gaussian concentration and the entropy variational bound give
\[
0\le-\E_\varphi f\le
\operatorname{Lip}(f)\sqrt{2D(R_g\Vert\varphi)}=o_{\Prob}(L).
\]
Consequently $f(w),f(-w)=o_{\Prob}(L)$ under an independent
$w\sim\varphi$, with the conditional conclusions holding in
probability over $\mathcal T,x$. For every $z,k$ the truncation gives
\begin{equation}
\label{eq:y1-shift}
|f(z+ka)-f(z)|\le |k|s\varepsilon_n d .
\end{equation}
Since
$\log(p_\pm^g(w)/\varphi(w))=\pm a\cdot w-\|a\|^2/2+f(\pm w-a)$,
the preceding bounds control both residual terms. On
$\|w\|=O(\sqrt d)$ the discarded component of the density ratio
is at most $e^{-B_n+O(\rho d)}$, so its addition leaves
\begin{equation}
\label{eq:y1-midpoint}
\log(p_\pm(w)/\varphi(w))
=\pm a\cdot w-\|a\|^2/2+o_{\Prob}(L)
\qquad(w\sim\varphi).
\end{equation}
In particular $\Delta(w)-2a\cdot w=o_{\Prob}(L)$ in this midpoint
experiment. The same conclusion holds at $w\sim N(-\gamma a,I)$
for fixed $\gamma$, by \eqref{eq:y1-shift}. Also
$\|a\|^2/(2L)\to\theta$ in probability, by concentration of
$x^\top MM^\top x$ and Lemma~\ref{lem:y1-overlaps}.

Let $\mathcal H=\int\sqrt{p_+p_-}$. Equation~\eqref{eq:y1-midpoint}
gives its lower bound at exponent $-\theta L+o_{\Prob}(L)$.
By Cauchy--Schwarz, reflection $p_-(-w)=p_+(w)$ and Gaussian
integration give the matching upper bound
\begin{equation}
\label{eq:y1-half-upper}
\mathcal H\le
\sqrt{\E_{p_+}e^{-a\cdot w}\,\E_{p_-}e^{a\cdot w}}
=e^{-\|a\|^2/2}\E_\pi e^{-s\langle V-\mu,\mu\rangle}
\le e^{-\|a\|^2/2+o_{\Prob}(L)} .
\end{equation}
The last step uses \eqref{eq:y1-projection-tail} and
$|\langle V-\mu,\mu\rangle|\le2\|x\|^2$.
In the midpoint experiment $\Delta$ is odd and has no atom at
zero for $a\ne0$. Indeed $p_+-p_-$ is real analytic and the
distinct predictive means make it nonzero as a function.
On midpoint sets of probability tending to $1/2$, we therefore
have $\Delta<0$ while both $|\Delta|$ and
$|\Delta-2a\cdot w|$ are $o(L)$. These sets carry mass
$e^{-o(L)}$ under the normalised density $\sqrt{p_+p_-}/\mathcal H$
by \eqref{eq:y1-midpoint}, where typical environments and sets
can be chosen by taking tolerances to zero sufficiently slowly.
Returning to $p_+$ multiplies by $\mathcal H e^{\Delta/2}$.
Since $\Prob_{p_+}(\Delta<0)\le\mathcal H$, this proves
\[
L^{-1}\log\Prob_{p_+}(\Delta<0)\to-\theta,\qquad
L^{-1}\log\mathcal H\to-\theta
\]
in probability over $\mathcal T,x$. The first limit still holds
if the event also requires $-\varepsilon L\le\Delta$ and
$|\Delta-2a\cdot w|\le\varepsilon L$ for fixed $\varepsilon>0$.
For a fixed $\gamma>0$ the shifted Gaussian midpoint
$Q_{-\gamma}=N(-\gamma a,I)$ gives
$2a\cdot w=-4\gamma\theta L+o_{\Prob}(L)$ and, by
\eqref{eq:y1-midpoint} under this shift,
\[
\log\frac{p_+(w)}{dQ_{-\gamma}/dw}
=(1+\gamma)a\cdot w-\tfrac12(1-\gamma^2)\|a\|^2+o_{\Prob}(L)
=-(1+\gamma)^2\theta L+o_{\Prob}(L).
\]
Thus under $p_+$ both scores are at most $-2\gamma\theta L$
with conditional probability at least
$e^{-(1+\gamma)^2\theta L-o_{\Prob}(L)}$, still allowing the
requirement $|\Delta-2a\cdot w|\le\varepsilon L$.

\subsection{A transposition that improves the full likelihood}

\begin{proof}[Proof of Theorem~\ref{thm:exact-window}]
Fix in advance a deterministic block of $m=\lfloor n^{1-\eta}\rfloor$ rows, with
$0<\eta<1-\theta/2$. Let $T_0$ be the aligned data outside the
block, $M_0=\E[O_0\mid T_0]$, and $\mathcal F=\sigma(T_0,O_0)$.
For each pair in the block, let $a_0=\sqrt s M_0^\top x$ and
$E_{ij}=\{2a_0\cdot w\le-bL\}$ for a small fixed $b>0$.
Write $p_0=\Prob(E_{ij}\mid\mathcal F)$ and
$\mathcal N=\binom m2 p_0$.
Set $q_0=\|M_0\|_F^2/d$ and $r_0=\langle M_0,O_0\rangle_F/d$.
By Lemma~\ref{lem:y1-overlaps} these converge to $q(t)$.
Take a common $\mathcal F$-measurable event $G_0$ of probability
tending to one on which both deviations tend to zero uniformly.

\paragraph{Counting negative linear scores.}
Conditional on $\mathcal F,x$, $a_0\cdot w$ is Gaussian with mean
$s x^\top M_0O_0^\top x$ and variance $s x^\top M_0M_0^\top x$.
Let $C_x$ require that each quadratic form before multiplication
by $s$, divided by $d$, is within $d^{-1/4}$ of its normalised
trace. Gaussian quadratic-form tails give
$\Prob(C_x^c\mid\mathcal F)\le C e^{-c_1\sqrt d}$ uniformly.
On $G_0\cap C_x$, the normalised cutoff in the negative tail is
\[
h(x)=\frac{bL/2+s x^\top M_0O_0^\top x}{\|a_0\|}.
\]
This differs by $O(\sqrt Ld^{-1/4})$ from
$h_*=(bL/2+sd r_0)/\sqrt{sd q_0}$, and both are
$\Theta(\sqrt L)$. Write $\overline\Phi(h)=\Prob(N(0,1)>h)$ for the
standard Gaussian upper tail. The bound on its logarithmic derivative
gives the relative estimate
\begin{equation}
\label{eq:y1-linear-tail}
\Prob(E_{ij}\mid\mathcal F,x)=(1+o(1))\overline\Phi(h_*)
=(1+o(1))p_0\qquad\text{on }G_0\cap C_x .
\end{equation}
For the second equality integrate over $x$, using the exponentially
small probability of $C_x^c$. On $G_0$ this yields
\[
p_0=n^{-J_b+o(1)},\qquad
J_b=\frac{(b/2+\tau q(t))^2}{2\tau q(t)}.
\]

For overlapping pairs, consider $T_{ij}=a_0\cdot w$ with
the appropriate two-row contrast. For bounded $u$, integration
of the Gaussian noise in $w$ and the quadratic-form determinant
formula give
\[
\log\E[e^{uT_{ij}}\mid\mathcal F]
=sd(ur_0+\tfrac12 u^2 q_0)+O(ds^2).
\]
The quadratic-form coefficient has operator norm $O(s)$ and
squared Frobenius norm $O(ds^2)$, so the error is uniform.
For two pairs sharing a row, diagonalise the corresponding
three-row path Laplacian. The two surviving contrasts are
independent and have weights $1/2,3/2$ in the sum of the
two half-scores. Apply the moment formula at these weights
times $-r_0/q_0$ to bound the probability both half-scores
are nonpositive by $n^{-3\theta/2+o(1)}$ on $G_0$.
Disjoint linear pairs are independent conditional on $\mathcal F$.
If $N_0$ counts events $E_{ij}$ in the block, it follows that
\[
\frac{\operatorname{Var}(N_0\mid\mathcal F)}{\mathcal N^2}
\le C\left(\frac{1}{m^2p_0}+
       \frac{n^{-3\theta/2+o(1)}}{mp_0^2}\right).
\]
As $b\downarrow0$, $J_b\to\theta$. The choice of $\eta$ permits
fixed $b>0$ with $J_b<2(1-\eta)$ and $2J_b-3\theta/2<1-\eta$.
Thus on $G_0$ the mean grows as a positive power of $n$, the
variance ratio tends to zero, and $N_0/\mathcal N\to1$ in probability.

\paragraph{Transferring a negative score to the full likelihood.}
Fix a pair in the block and use its enlarged training data
$\mathcal T$. Because $T_0\subset\mathcal T$,
\[
\E\|M-M_0\|_F^2
=\E\|M\|_F^2-\E\|M_0\|_F^2=o(d)
\]
by Lemma~\ref{lem:y1-overlaps}. Independence of $x$ gives
$\|a-a_0\|=o_{\Prob}(\sqrt L)$. Let
$\mathcal A=\sigma(\mathcal T,O_0,x)$. Under the true experiment
$w=\sqrt s O_0^\top x+Z$ with $Z$ standard Gaussian conditional
on $\mathcal A$.

First evaluate $f$ under the ordinary true noise. By Gaussian
concentration, for each fixed $\epsilon>0$ the bound
$\varphi(|f|>\epsilon L)\le2e^{-c_2\epsilon^2L}$ holds on typical
environments. Given $\mathcal T,x$, the law of $w-a$ is the
full posterior residual law, whose KL from $\varphi$ is
$D(p_+\Vert N(a,I))=o_{\Prob}(L)$. Its reflection has the same KL.
The binary entropy bound
$R(A)\log(1/\varphi(A))\le D(R\Vert\varphi)+\log2$
applied to these laws therefore gives
\[
f(w-a)=o_{\Prob}(L),\qquad f(-w+a)=o_{\Prob}(L)
\]
under the ordinary true experiment.

On $G_0\cap C_x$, condition on $\mathcal A$ and decompose
$Z=Z_\perp+eU$, $e=a_0/\|a_0\|$, with $U\sim N(0,1)$ independent
of $Z_\perp$. Replace $U$ by an independent $U'$ drawn from its
law conditional on $U\le-h(x)$. Then
$w'=w+e(U'-U)$ has the conditional law of $w$ given
$\mathcal A,E_{ij}$. Gaussian tail ratios give
$U'=O_{\Prob}(\sqrt L)$ uniformly on the good events, so
$w'-w=k a_0$ with $k=O_{\Prob}(1)$. Use \eqref{eq:y1-shift}
for shifts along $a$ and the $O(\sqrt L)$ Lipschitz bound
for shifts along $a_0-a$. This yields
$f(w'-a),f(-w'-a)=o_{\Prob}(L)$ under the coupling, where the
environment $\mathcal A$ is sampled under its original law.
The discarded posterior mass remains negligible since
$\|w'\|=O_{\Prob}(\sqrt d)$. It follows that
$\Delta(w')=2a\cdot w'+o_{\Prob}(L)$.
The difference $(a-a_0)\cdot w'$ is also $o_{\Prob}(L)$.
For the signal and the shift $ka_0$, use their
$O_{\Prob}(\sqrt L)$ norms and $\|a-a_0\|=o_{\Prob}(\sqrt L)$.
For the ordinary noise $Z$, condition on $\mathcal A$ and
use variance $\|a-a_0\|^2$. Since $2a_0\cdot w'\le-bL$, we get
\[
\E\!\left[\one_{G_0\cap C_x}
\Prob(\Delta\ge0\mid\mathcal A,E_{ij})\right]=o(1).
\]

\paragraph{Excluding the unsuccessful comparisons.}
Let $B_0$ count pairs satisfying $E_{ij}$ and $\Delta_{ij}\ge0$.
The conditional probability of $E_{ij}$ given $\mathcal A$ is
the same as given $\mathcal F,x$. On $G_0\cap C_x$ its ratio
to $p_0$ tends to one uniformly by \eqref{eq:y1-linear-tail}.
Outside $C_x$ its contribution to the ratio in expectation is
bounded by $\Prob(C_x^c\mid\mathcal F)/p_0$, which tends to zero
uniformly on $G_0$. By block exchangeability,
\[
\E\!\left[\one_{G_0}\frac{B_0}{\mathcal N}\right]
=\E\!\left[\one_{G_0}
\frac{\Prob(E_{ij},\Delta_{ij}\ge0\mid\mathcal F)}{p_0}\right]=o(1).
\]
Markov's inequality gives $B_0=o_{\Prob}(\mathcal N)$
on $G_0$. Since $N_0/\mathcal N\to1$, with probability tending
to one a transposition satisfies $\Delta_{ij}<0$.
Equation~\eqref{eq:y1-rank-one} is the likelihood comparison
using all the observations. Relabelling the true correspondence
leaves the probability of this event unchanged. The uniform prior
on correspondences makes the Haar-marginal MAP rule optimal for
exact success, so its failure implies the claimed converse.
\end{proof}

\subsection{Local optimality above the curve: proof of Proposition~\ref{prop:local}}
\label{app:local}

Let $\theta>2$, that is $\lambda>\lambda_E(c)$, and fix $\epsilon>0$
with $\epsilon<q(t)/5$ and $c^2t\,(q(t)-8\epsilon)/2>2$. For a pair of
rows $i,j$ keep the notation of the fixed-transposition analysis:
$\mathcal T_{ij}$ is the aligned data of the other rows together with
the common sum component of the pair, $\pi_{ij}$ the posterior law of
$O_0$ given $\mathcal T_{ij}$, $M_{ij}$ its mean, $x$ the standardised
difference of the pair in the first view, $\mu=M_{ij}^\top x$,
$a=\sqrt s\,\mu$, and $\Delta_{ij}$ the logarithm of the ratio of the
Haar-marginal likelihoods of the true correspondence and of its
transposition $(i\,j)$, computed with the true $\rho$.

\paragraph{Posterior means of all pairs.}
Split the rows into $R$ deterministic blocks of nearly equal size, with
$R$ a large constant. For two blocks, possibly equal, let $\mathcal B$ be
the aligned data outside them, $M_{\mathcal B}=\E[O_0\mid\mathcal B]$
and $q_{\mathcal B}=\|M_{\mathcal B}\|_F^2/d$.
Lemma~\ref{lem:y1-overlaps} applies with $\alpha=1-1/R$ or $1-2/R$.
Since $q$ is continuous, for $R$ large all of the finitely many
$q_{\mathcal B}$ are at least $q(t)-\epsilon$ with probability tending
to one. Fix a pair $i,j$ and let $\mathcal B$ correspond to its blocks,
so that $\mathcal B\subset\mathcal T_{ij}$. Put
$R_{\mathcal B}=\langle O_0,M_{\mathcal B}\rangle_F/d$. Then
$|R_{\mathcal B}|\le1$ and
$\E[R_{\mathcal B}\mid\mathcal T_{ij}]=\langle M_{ij},M_{\mathcal B}\rangle_F/d$.
By the tail bound of Lemma~\ref{lem:y1-overlaps} and Markov's
inequality, the event
$\Prob(|R_{\mathcal B}-q_{\mathcal B}|>\epsilon\mid\mathcal T_{ij})>\epsilon/2$
has probability $e^{-\Omega_\epsilon(n)}$, which allows a union bound
over all pairs. Off this event
$\langle M_{ij},M_{\mathcal B}\rangle_F/d\ge q_{\mathcal B}-2\epsilon$,
and the Cauchy--Schwarz inequality gives
\[
\frac{\|M_{ij}\|_F^2}{d}\ \ge\ \frac{(q_{\mathcal B}-2\epsilon)^2}{q_{\mathcal B}}
\ \ge\ q(t)-5\epsilon
\]
simultaneously for all pairs, with probability tending to one. The
blocks are used only in the proof.

\paragraph{From the norm to the likelihood.}
For each pair, $x$ is independent of $\mathcal T_{ij}$. Condition on
$\mathcal T_{ij}$ satisfying $\|M_{ij}\|_F^2\ge d\,(q(t)-5\epsilon)$,
which by the previous paragraph holds for all pairs with probability
tending to one. Then tail bounds for the Gaussian quadratic form
$x^\top M_{ij}M_{ij}^\top x$, whose matrix has operator norm at most
one and trace $\|M_{ij}\|_F^2$, give
$\|a\|^2\ge sd\,(q(t)-6\epsilon)$ and
$\|x\|^2\le2d$ outside an event of probability $e^{-\Omega_\epsilon(d)}$.
By \eqref{eq:y1-projection-fixed} and Markov's inequality, outside an
event of probability $e^{-\Omega_\epsilon(d)}$ the posterior mass
$\pi_{ij}\{|\langle V-\mu,\mu\rangle|>\epsilon d\}$ is at most
$e^{-b_\epsilon d/2}$. These events are determined by
$(\mathcal T_{ij},x)$, and their complements hold for all pairs
simultaneously with probability tending to one. On the complements,
$\Prob(\Delta_{ij}\le0\mid\mathcal T_{ij},x)\le\mathcal H$ and the
first two relations of \eqref{eq:y1-half-upper} give
\[
\Prob(\Delta_{ij}\le0\mid\mathcal T_{ij},x)
\le e^{-\|a\|^2/2}\,\E_{\pi_{ij}}e^{-s\langle V-\mu,\mu\rangle}
\le\exp\{-sd\,(q(t)-8\epsilon)/2+o(1)\},
\]
because $|\langle V-\mu,\mu\rangle|\le2\|x\|^2\le4d$ and $sd=O(L)$, so
the exceptional posterior mass contributes $e^{O(L)-b_\epsilon d/2}=o(1)$.
Since $sd/L\to c^2t$, the right side is $o(n^{-2})$ by the choice of
$\epsilon$. First integrate this conditional bound over
$(\mathcal T_{ij},x)$ in the good events, then take a union bound over
the $\binom n2$ pairs, and finally add the probability that a good
event fails for some pair, which tends to zero by the bounds above.
With probability tending to one, $\Delta_{ij}>0$ for every pair. This
proves the proposition.

%% file: app_general.tex
\clearpage
\section{Two views with a bounded canonical-correlation spectrum: proof of Theorem~\ref{thm:general-spectrum}}
\label{app:general-spectrum}

Use the shuffled Gaussian model of Section~\ref{sec:model} with $K=2$ and
both dimensions equal to $d$. In population-centred, symmetrically whitened
coordinates the cross-covariance is $C=\rho U D_d V^\top$, where $D_d$ is
nonnegative diagonal. The window \eqref{eq:window} and boundedness of $D_d$
give $\kappa_n=\|C\|_{\mathrm{op}}=O(\sqrt{d/n})=o(1)$, so the row
covariance is eventually positive definite. Write $e_n$ for the fraction of
errors in $\sigma_{12}$ and $\bar e_n=\E e_n$. For the converse, $U,V$ are
independent Haar matrices drawn once for the entire data set, independently
of the shuffles and of the Gaussian randomness used to sample the rows.

\subsection{Changes to the one-edge rotation criterion}

Set $A=\sqrt{t_n}D_d$, so $\|A\|_{\mathrm{op}}=O(1)$. For a nonnegative
diagonal $B$, let $S_B=\sqrt d\,H_1 B H_2^\top$ with independent Haar
$H_1,H_2$. With $G$ an independent standard Gaussian matrix, write
\[
Q_d=\cL(G),\qquad P_{B,r}=\cL(\sqrt r\,S_B+G),\qquad
\Phi_B(r)=D(P_{B,r}\Vert Q_d),\qquad F_n=\Phi_A(1).
\]
The one-edge score of Appendix~\ref{app:criterion} becomes
\begin{equation}
\label{eq:y2-score}
\ell_B(W,z)=\log\E\exp\{\langle W,S_B\rangle_F-zd\|B\|_F^2/2\}.
\end{equation}
For $z>0$, $\ell_B(\sqrt z\,Y,z)$ is the log likelihood ratio of $P_{B,z}$
against $Q_d$ at $Y$, and $\ell_B(0,0)=0$. The score is invariant under
left and right orthogonal transformations of $W$. Comparing the exponents
in \eqref{eq:y2-score} gives
\begin{equation}
\label{eq:y2-score-lipschitz}
|\ell_B(W,z)-\ell_B(W',z)|\le\sqrt d\min\{\|B\|_{\mathrm{op}}\|W-W'\|_*,
\|B\|_F\|W-W'\|_F\}.
\end{equation}
The bounded-signal proof of Lemma~\ref{lem:app-aux-convexity}, applied to
$S_B$ with a common ratio $r$ across coordinates, gives convexity,
$\Phi_B(0)=0$, and $0\le\Phi_B'(r)\le d\|B\|_F^2/2$ by the posterior-mean
bound. The derivative at zero is from the right. In place of the general
splitting bound (Lemma~\ref{lem:app-splitting-loss}), the one-edge chord
bound is $\Phi_A(z)\le zF_n$. The retained ideal product
$C_P^\circ=z\sqrt d A+\sqrt z G^0$ has expected score
$\Phi_A(z)-D(P_{A,z}\Vert P_{B,z})$: as in Appendix~\ref{app:criterion},
Haar mixing of its mean leaves the score law unchanged.

\paragraph{Coupling with non-scalar regression noise.}
Reindex the true matching to the identity and rotate the two views by
$U,V$ for the analysis. In these coordinates the regression of
Appendix~\ref{app:exact} is replaced by
\[
X_2=X_1 C_0+Z R_C,\qquad C_0=\rho D_d,\qquad
R_C=(I-C_0^\top C_0)^{1/2},
\]
with $X_1,Z$ independent standard Gaussian matrices. For a candidate
permutation matrix $P=P^0+P^1$ use the retained and off-diagonal masks of
Lemma~\ref{lem:app-cross-coupling}; let $q=n-\tr P$, $z=1-q/n$, and
$W_P=X_1^\top P X_2/\sqrt n=C_P+D_P$, with $C_P$ the retained product.
Take the same common event $\mathcal E$ for all partial cross-products:
the fourth-moment and projection bounds there use only standard Gaussian
marginals, entry variances at most $2n$, and bounded joint covariance norm,
all of which still hold.

For a fixed candidate let $H=[(P^0)^\top X_1,(P^1)^\top X_1]/\sqrt n$,
$S=H^\top H$ and $T=\operatorname{diag}(zI,(1-z)I)$. In the stacked product
$H^\top X_2$, the conditional mean is $M=H^\top X_1 C_0$ and the target
mean is $M_0=[z\sqrt d A;0]$ (vertical concatenation). The disjoint masks
give $\E S=T$, and $\E M=M_0$ by the traces of the two masks. Thus on
$\mathcal E$, $\|S-T\|_F=O(\sqrt L)$ and
$\|M-M_0\|_F=O(\kappa_n\sqrt{nL})$.
Apply the pseudoinverse and kernel completion of
Lemma~\ref{lem:app-cross-coupling} to write $H^\top Z=S^{1/2}Z_2$,
where $Z_2=[G^0;G^1]$ is standard Gaussian, including when $S$ is singular.
The coupled ideal products are $C_P^\circ$ above and
$D_P^\circ=\sqrt{1-z}G^1$. The actual minus ideal noise is now
\[
(S^{1/2}-T^{1/2})Z_2 R_C+T^{1/2}Z_2(R_C-I).
\]
On the candidate-specific cutoff $\|Z_2\|_F=O_{R_*}(d)$ (exception
probability at most $e^{-R_*d^2}$), the square-root estimate of
Lemma~\ref{lem:app-cross-coupling} bounds the first term in nuclear norm by
$O_{R_*}(d(dL)^{1/4})$, since $\|R_C\|_{\mathrm{op}}\le1$. The second
is $O_{R_*}(d^{3/2}\kappa_n^2)$ since
$\|R_C-I\|_{\mathrm{op}}\le\kappa_n^2$. Including the mean error, the
score errors in the retained and full products, divided by $d^2$, are
bounded uniformly over $\|B\|_{\mathrm{op}}\le M_n=\sqrt{\log L}$ by
\[
O_{R_*}\!\left(M_n\left[(L/d)^{1/4}+\kappa_n^2+\kappa_n\sqrt{nL}/d\right]\right)=o(1)
\]
by \eqref{eq:y2-score-lipschitz}. The Gaussian blocks are independent
under the candidate's extended law before imposing either good event.

\paragraph{A spectrum grid.}
Replace the scalar grid of Lemma~\ref{lem:app-candidate-comparison} by
$\mathcal D_n$, the nonincreasing diagonals with entries in
$[0,M_n]\cap L^{-1}\mathbb Z$. Its log cardinality is $O(d\log L)=o(n)$.
Sort $A$ and round down coordinatewise to $B_*\in\mathcal D_n$ for large
$n$. Retaining the same latent Haar factors in the two Gaussian mixtures
bounds the loss in ideal expected true score by
$d\|A-B_*\|_F^2/2\le d^2/(2L^2)$. There are at most $2^n$ retained
masks, and the Gaussian Lipschitz constant is at most $dM_n$ by
\eqref{eq:y2-score-lipschitz}. These bounds allow the same concentration
and union bound as in Lemma~\ref{lem:app-candidate-comparison}, with
deviation $d^2L^{-1/4}$. The Gaussian cancellation there uses the
normalisation $zd\|B\|_F^2/2$ and gives the same conditional mean one.
Thus the replacement for \eqref{eq:app-candidate-bound} is
\[
\Prob(\mathcal G\cap\{S_P\ge S_\star-\delta_n\})
\le e^{-R_*d^2}+|\mathcal D_n|\exp\{-qF_n/n+a_n\},
\]
where $S_P=\max_{B\in\mathcal D_n}\ell_B(W_P,1)$, $S_\star=S_I$,
and $\mathcal G$ is the common score event of probability tending to
one. A deterministic tolerance $0\le\delta_n=o(d^2)$ adds only
$\delta_n$ to the deterministic error $a_n=o(d^2)$. The counting
argument in Appendix~\ref{app:criterion} with $K=2$ yields
almost-exact recovery if $\liminf F_n/(nL)>1$ for any decoder satisfying
$S_P\ge S_\star-\delta_n$ on a common event of probability tending to one.
Reindexing and score invariance make the bound uniform in the true directions.

\paragraph{Aligned divergence.}
In the expansion of Lemma~\ref{lem:app-aligned-kl}, replace the
off-diagonal block $\rho U_{12}$ by $C$ and its norm bound by $\kappa_n$.
The trace of the squared covariance perturbation is $2\|C\|_F^2$,
so the quadratic constant is $-d\|A\|_F^2/2$ and the linear term is
$\sqrt d\langle W,UAV^\top\rangle_F$. The same uniform remainder
bounds, with $\rho$ replaced by $\kappa_n$, are $o(d^2)$ in expectation.
The coupling at $P=I$ gives the second equality of
\eqref{eq:app-aligned-kl} with ideal expected score $F_n$; the second
moment bound there still holds since $\|\sqrt n C\|_F=O(d)$ and
each cross-product entry has variance at most two. This yields
$D(P_{\mathrm{al}}\Vert P_0)=F_n+o(d^2)$. The permutation entropy bound
of Appendix~\ref{app:criterion} gives $\bar e_n\ge 1-F_n/(nL)-o(1)$,
also for randomised estimators given the marginal parameters, $\rho$
and $D_d$.

\subsection{Sample centring and whitening}

The decoder centres each observed view, whitens it using its own sample
covariance (with divisor $n$), and maximises the full score over candidates
and $\mathcal D_n$, with fixed tie breaking. It returns a fixed permutation
if a sample covariance is singular. The Gaussian marginals give full rank
almost surely once $n>d+1$.

To compare scores, let $X_a$ denote the population-standardised data,
$X_{a,c}$ their centred versions, $\bar x_a$ their row means, and
$S_a=X_{a,c}^\top X_{a,c}/n$. The centred cross-product is
$W_{c,P}=W_P-\sqrt n\,\bar x_1^\top\bar x_2$ for every permutation $P$.
If $M_a$ is the positive definite square root of the population marginal
covariance, the whitened observed matrix equals
\begin{equation}
\label{eq:y2-whitening}
X_{a,c}M_a(M_aS_aM_a)^{-1/2}=X_{a,c}S_a^{-1/2}Q_a,\qquad
Q_a=S_a^{1/2}M_a(M_aS_aM_a)^{-1/2}\in O(d).
\end{equation}
Thus the observed score equals the score at
$\widehat W_P=S_1^{-1/2}W_{c,P}S_2^{-1/2}$ by orthogonal invariance.

Gaussian mean and Wishart concentration (using a fixed-precision sphere
net for the covariance) give $\|\bar x_a\|=O(\sqrt{d/n})$ and
$\|S_a-I\|_{\mathrm{op}}=O(\sqrt{d/n})$ on a common event of probability
tending to one. Intersect it with $\mathcal E$, on which
$\sup_P\|W_P\|_F=O(d)$, using $\sqrt n\|C\|_F=O(d)$ and
$\sqrt{nL}=O(d)$. On this intersection the centring error is $O(d/\sqrt n)$
in Frobenius norm, and $\|S_a^{-1/2}-I\|_{\mathrm{op}}=O(\sqrt{d/n})$.
Expanding the two whitening factors and applying
\eqref{eq:y2-score-lipschitz} bounds every score change by a deterministic
$b_n=O(d^2M_n(\sqrt{d/n}+1/\sqrt n))=o(d^2)$. The sample-whitened
winner therefore satisfies $S_P\ge S_\star-2b_n$. The preceding
comparison applies with $\delta_n=2b_n$, charging the common event's
failure probability only once. By \eqref{eq:y2-whitening}, the bound is
uniform over marginal means and positive definite covariances, without
any condition-number restriction.

\subsection{The general spectral limit}

Consider a deterministic nonnegative diagonal sequence $B_d$ with
$\sup_d\|B_d\|_{\mathrm{op}}\le M$ and weak empirical limit $\zeta$.
Write $\widetilde\zeta$ for its sign symmetrisation,
$\eta=\widetilde\zeta\boxp\SC_1$, and $\xi=(|\cdot|)_\#\eta$. We show
\begin{equation}
\label{eq:y2-kl-limit}
\lim_{d\to\infty}d^{-2}D(P_{B_d,1}\Vert Q_d)
=\frac12\int x^2\,d\zeta(x)-\Sigma(\eta)-\frac14.
\end{equation}

\paragraph{The planted spectrum.}
Conditionally on the Haar factors, rotating the output back gives the
singular values of $B_d+G/\sqrt d$. The real square information-plus-noise
spectral limit \citep[Theorem~4.4]{guionnet2023asymptotics} applies, with
aspect ratio and noise scale both one. In the Stieltjes convention
$m(\omega)=\int(x-\omega)^{-1}\,d\theta(x)$, the equation for the
limiting squared singular-value law $\theta$ is
\[
m(\omega)=\int\frac{d\zeta(b)}{b^2/(1+m(\omega))-(1+m(\omega))\omega}.
\]
In the semicircle subordination calculation of Appendix~\ref{app:curve},
replace the single value $v$ by $b^2$ integrated against $\zeta$: with
$u=z-G_\eta(z)$, one has $G_\eta(z)=\int u/(u^2-b^2)\,d\zeta(b)$.
For $z=\sqrt\omega$ in the first quadrant, $m(\omega)=-G_\eta(z)/z$
then solves the equation with $u=z(1+m(\omega))$. The square of $\eta$
is supported on $[0,\infty)$, so its transform has
$\operatorname{Im}m>0$ and $\operatorname{Im}(\omega m)\ge0$; uniqueness
on this branch \citep[Theorem~4.1]{dozier2007empirical} identifies the
singular-value limit as $\xi$.

The spectral limit allows atomic input laws. Finite logarithmic energy
of the input is a hypothesis of the separate spherical-integral limit
\citep[Theorem~1.1]{guionnet2023asymptotics}; that limit is not used here.

In the second-moment calculation of Appendix~\ref{app:curve}, the
deterministic contribution is now $d^{-1}\|B_d\|_F^2\to\int x^2d\zeta$,
and the Gaussian cross term has variance $4d^{-3}\|B_d\|_F^2=O(d^{-2})$.
The empirical second moment tends to $1+\int x^2d\zeta$ in probability,
which is also the second moment of $\eta$ by free variance additivity.
As there, this upgrades weak convergence to $W_1$ convergence in
probability. Semicircle smoothing gives a density bounded by $1/\pi$
\citep{biane1997convolution}, and $\eta$ has compact support since both
summands do. Hence $\Sigma(\eta)$ is finite.

\paragraph{Transfer to relative entropy.}
The normalised log likelihood $\psi_d=d^{-2}\ell_{B_d}(W,1)$ depends only
on the empirical singular-value law $\mu_W$ of $W/\sqrt d$. The sorted
diagonal representatives in Appendix~\ref{app:curve}, together with
\eqref{eq:y2-score-lipschitz}, give $M$ as the $W_1$ Lipschitz constant.
In its Jensen and first-moment bounds replace $v$ by $\|B_d\|_F^2/d$
in the constant term and $\sqrt v$ by $M$ in the linear term. The
planted expected second moment is $1+d^{-1}\|B_d\|_F^2$, so the same
argument bounds $\E_{P_{B_d,1}}\psi_d^2$ uniformly.

The null law is unchanged. Use the good rate $R_0(\mu)=H(\bar\mu)-3/4$
from Appendix~\ref{app:curve}, where $\bar\mu$ is the sign symmetrisation
and $H(\bar\mu)=\tfrac12\int x^2d\bar\mu-\Sigma(\bar\mu)$. The constant
is fixed by $\inf R_0=0$ and $\inf H=H(\SC_1)=3/4$. With centre $\xi$
and Lipschitz constant $M$, the spectral-ball argument of that appendix
applies directly: the planted mass tends to one, $R_0(\xi)<\infty$,
and the normalised likelihood has bounded second moment. It gives the
limit $R_0(\xi)$, which is \eqref{eq:y2-kl-limit} since $\bar\xi=\eta$.

\paragraph{The recovery curve.}
Taking $B_d=\sqrt{t_n}D_d$ in \eqref{eq:y2-kl-limit} gives
$F_n/d^2\to g_\nu(t)$, hence $F_n/(nL)\to c^2g_\nu(t)$. Taking
$B_d=\sqrt v D_d$ for fixed $v\ge0$ gives $d^{-2}\Phi_{D_d}(v)\to
g_\nu(v)$, uniformly on compact sets by the bounded derivative above.
With $m_{2,d}=\|D_d\|_F^2/d\to m_2$, the two Haar factors give the
vectorised signal covariance $m_{2,d}I$. Applying the entropy bounds of
\eqref{eq:elementary} with this covariance yields in the limit
\[
\tfrac12[vm_2-\log(1+vm_2)]\le g_\nu(v)\le vm_2/2.
\]
As in Appendix~\ref{app:curve}, convexity and the positive lower bound
give strict increase and unboundedness when $m_2>0$, and $g_\nu(0)=0$.
If $m_2=0$, the function vanishes identically. Thus for $m_2>0$ the
threshold in the window parameter is
$\lambda^*(c)=c^2[g_\nu^{-1}(1/c^2)]^2$, since $\lambda=c^2t^2$.
The argument leaves the equality case open.

\subsection{Special cases and the boundedness assumption}

\paragraph{Equal canonical correlations.}
When $\nu=\delta_1$, $g_\nu=g_2$ in \eqref{eq:g2}. If $D_d=I_d$
at every dimension, $H_1H_2^\top$ is itself Haar and
$d^{-2}\Phi_{I_d}(v)=g_{2,d}(v)$ exactly.

\paragraph{Known paired singular vectors.}
Suppose the corresponding columns of $U,V$ are given in the population
symmetric-whitening coordinates. Use the deterministic signal
$S_B=\sqrt d\,UBV^\top$ in \eqref{eq:y2-score} and keep the original
column labels in the grid. Its log size is unchanged in order. In the
coupling coordinates the ideal translation divergence is
$\Phi_A(z)=zd\|A\|_F^2/2$, so the chord bound is an equality. The
grid loss is now the Gaussian translation KL itself. The remaining
candidate comparison uses the same Lipschitz bound and cancellation,
giving achievability when $c^2tm_2/2>1$ with population whitening.

For sample whitening, the factors $Q_a$ in \eqref{eq:y2-whitening}
now affect the score. Suppress the view index and set $E_0=S^{1/2}-I$.
Take the right polar decomposition $(I+uE_0)M=Q(u)H(u)$ for $0\le u\le1$,
so $Q(0)=I$ and $Q(1)=Q_a$. With $\Omega=Q^\top\dot Q$ and
$K(u)=Q^\top E_0(I+uE_0)^{-1}Q$, differentiation and antisymmetrisation
give $\Omega H+H\Omega=K(u)H-HK(u)$. In an eigenbasis of $H$ this
multiplies each $K(u)_{ij}$ by $(h_j-h_i)/(h_i+h_j)$, of modulus at
most one. Thus $\|\dot Q(u)\|_F\le 2\|E_0\|_F$ on the common whitening
event, uniformly in $M$. Integration gives $\|Q_a-I\|_F=O(d/\sqrt n)$.
For $T_a=S_a^{-1/2}Q_a$, the same bound holds for $\|T_a-I\|_F$, with
$\|T_a\|_{\mathrm{op}}=O(1)$. Moving the two factors from the observed
product $T_1^\top W_{c,P}T_2$ to the score coefficient changes
$UBV^\top$ by $O(M_nd/\sqrt n)$ in Frobenius norm. With the centring
error, this gives the same order $b_n$ of score tolerance as before.

Conversely, even with $C$ and the marginals known, the aligned divergence
is $-\tfrac n2\log\det(I-C^\top C)=d^2t_n m_{2,d}/2+o(d^2)$, by
boundedness of $D_d$ and $\rho=o(1)$. The entropy bound of
Appendix~\ref{app:criterion} gives
$\liminf\bar e_n\ge[1-c^2tm_2/2]_+$ for any deterministic directions.

\paragraph{A strong spike.}
Without the uniform bound on $D_d$, the weak limit alone can fail to
determine recovery. Keep the same window and compare zero correlations
with a single canonical correlation $r_n<1$ tending to one. Both
scaled empirical spectra converge weakly to $\delta_0$, since the
spike at $r_n/\rho$ has mass $1/d$. In the zero model the expected
correct fraction is $1/n$ by independence of the true permutation.

For the spike, at fixed large $n$ start at $r=1$ in canonical
coordinates and centre both views. In $\mathcal J=\one^\perp$ the
true column spaces share a nondegenerate Gaussian column $x$; all
other columns are independent Gaussians in $\mathcal J$. For $P\ne I$,
$P|_{\mathcal J}$ is not scalar: $+I$ would give $P=I$, and $-I$
would give $\tr P=2-n<0$. Thus $x,Px$ are linearly independent almost
surely, since the real eigenspaces are proper. The other columns in
the two permuted spaces extend these to rank $2d$ almost surely
because $n-1\ge2d$. There are only finitely many candidates at fixed
$n$, so the smallest principal angle is zero at the truth and
positive at every incorrect candidate, simultaneously.

Replace the shared column in the second view by
$rx+\sqrt{1-r^2}z$ for an independent Gaussian $z$ in $\mathcal J$.
Full column rank at $r=1$ gives continuity of the column-space
projections and hence of the angles as $r\uparrow1$. The minimum-angle
decoder is therefore correct with probability tending to one at fixed
$n$. Choose deterministic $r_n\in(1-1/n,1)$ with success probability
at least $1-1/n$. These models have positive definite row covariance,
and the centred column spaces are unchanged by invertible right
transformations, so the decoder requires no marginal parameters or
directions.